%% file: FGMKdVnum1208.tex
\documentclass[11pt]{article}
\usepackage[a4paper,margin=25mm]{geometry}
\usepackage{amsmath,amssymb,amsbsy}
\usepackage{amsthm}
\usepackage[all]{xy}
\usepackage{xcolor}
\usepackage{url}

\usepackage{graphicx} 
\usepackage{float} 

\newtheorem{definition}{Definition}[section]

\newtheorem{theorem}[definition]{Theorem}
\newtheorem{proposition}[definition]{Proposition}

\newtheorem{remark}[definition]{Remark}
\newtheorem{lemma}[definition]{Lemma}

\newtheorem{problem}[definition]{Problem}

\input{define.tex}
\numberwithin{equation}{section}

\newcommand{\epsg}{\epsilon_g}
\definecolor{mydeeppurple}{RGB}{90, 0, 150}

\begin{document}

\title{A numerical evaluation of real hyperelliptic solutions of the focusing gauged modified KdV equation}
\author{Shigeki Matsutani}
\date{\today}
\maketitle

\begin{abstract}
The real hyperelliptic solutions of the focusing gauged modified Korteweg-de Vries (FGMKdV) equation describe plane curves whose curvature obeys the focusing MKdV equation, and they are related to the shapes of supercoiled DNA.
In our previous paper [Commun.\ Nonlinear Sci.\ Numer.\ Simul.\ 138 (2024) 108259], the hyperelliptic solutions were evaluated by integrating the Weierstrass-Baker-Dubrovin (WBD) equation for the coordinates $x$ of the points on the Riemann sphere; there the points have to turn back at the branch points by a rule outside the differential equation, which prevents the use of high-order schemes such as the Runge-Kutta method.
In this paper, we regard the orbit not as that of $x$ but as that of the points $(x,y)$ of the hyperelliptic curve, and, in the angle expression $(\varphi,K)$ of the curve, we obtain the coupled WBD equation, a system of ordinary differential equations in which the square root and its sign do not appear and the turning at the branch points occurs automatically.
We show that its solution gives the global real solutions of the FGMKdV equation of genus three and five, and that the Runge-Kutta method gives the closed curves with much higher accuracy than the Euler-type quadrature.
When two points meet on the same arc, the orbit is continued as a complex conjugate pair, and the solution stays real as a revision of the treatment of the meeting points in the previous work [Math.\ Phys.\ Anal.\ Geom.\ 27 (2024) 19].
We demonstrate closed curves of genus three and five, including those with meeting points, and compare them with the shapes of DNA.
\end{abstract}

\section{Introduction}\label{sec:intro}

Various algebro-geometric solutions of integrable systems have been presented, and the structure of the solutions has been studied extensively.
By developing them and clarifying the structure of the solutions more concretely, the foundations for the applications to geometry and to various physical phenomena have been laid, e.g., by D. Mumford \cite{Mum81, Mum84}, by S. Tanaka and E. Date \cite{TD79}, by E. D. Belokolos, A. I. Bobenko, V. Z. Enolskii, A. R. Its and V. B. Matveev \cite{BBEIM94}, by F. Gesztesy, H. Holden, J. Michor and G. Teschl \cite{GH03, GHMT08}, and by V. M. Buchstaber, V. Z. Enolskii and D. V. Leykin \cite{BEL97, BEL12, BEL20} together with J. C. Eilbeck \cite{EEL00}.

Based on them, the numerical evaluation of the algebro-geometric solutions has also been investigated.
The book edited by A. I. Bobenko and C. Klein \cite{BK11} gives a coherent presentation of the computational approaches to Riemann surfaces.
B. Deconinck and M. van Hoeij developed algorithms for the Riemann matrices of plane algebraic curves, which are implemented in the Maple package algcurves \cite{DvH01, DP11}, and the Riemann theta functions are computed with a controlled accuracy \cite{DHB04}.
J. Frauendiener and C. Klein computed the periods of hyperelliptic curves by spectral methods and the Gauss quadrature, and gave the solutions of the Korteweg-de Vries (KdV) and the Kadomtsev-Petviashvili equations \cite{FK04, FK06, FK11, FK15}; with C. Kalla, those of the nonlinear Schr\"odinger equation were also given \cite{KK12}.
There, the integrals are transformed so that the computation works also close to the solitonic limit, i.e., for curves close to degenerate ones, where the branch points almost coincide \cite{FK11}; such nearly degenerate curves also appear in this paper (Subsection \ref{ssec:modelBC}).
Their basis is the numerical treatment of the theta series: the series is replaced by a finite sum over a lattice, and for a curve of genus $g$, the value at a single point requires the sum of $(2N+1)^g$ terms with a cut-off $N$ \cite{FK11}, which is not necessarily promising for higher genus.
Further, J. Bernatska gave the reality conditions and the exact quasi-periodic solutions of the KdV equation \cite{Bern24} and of the sine(sinh)-Gordon equations \cite{Ber26a} in terms of the multiply periodic $\wp$-functions, and proposed numerical tools for the $\wp$-functions on plane algebraic curves, including the computation of the periods of the first and the second kinds \cite{Ber26b}.

On the other hand, in \cite{CNSNS24}, the author proposed a completely different approach by applying the classical method of Weierstrass and Baker \cite{Wei54, Baker03}, and applied it to the KdV equation and to the modified KdV (MKdV) equation, which is the main subject of this paper.
It integrates the relation between the differential $du$ of the Abelian integral and the differentials of the coordinates of the points of $S^gX$.
A problem of the method in \cite{CNSNS24} is that, even for hyperelliptic curves, the treatment of the branch points of the Riemann surface has a numerical difficulty, and it is hard to improve the accuracy of the quadrature.
Here we assume that the affine part of the hyperelliptic curve $X$ is expressed by $y^2=f(x)$ in $\CC^2$.
Since the method computes only the coordinate $x$ of the point $(x,y)$ of the hyperelliptic curve, i.e., the point of the Riemann sphere, whereas the orbit of the differential equation moves on the closed Riemann surface, $x$ has to turn back at the branch points: the sign of the square root $y$ has to be chosen at every step, and the turning has to be decided by a rule outside the differential equation.
In the review of \cite{CNSNS24}, the use of the Runge-Kutta method \cite[Section 11.8]{QSS00} was suggested.
However, because of the turning, we had to answer that numerical schemes for ordinary differential equations other than the Euler-type one \cite[Section 11.2]{QSS00} were difficult to apply: the flow is interrupted at every turning, whereas the Runge-Kutta method uses the flow at several intermediate stages in each step.

Developing the viewpoint of \cite{CNSNS24}, Zhou, Yu and Wang applied it to the Jaulent-Miodek equation \cite{ZYW26}, where they mentioned the relation between the classical equation of Weierstrass and Baker and the Dubrovin equation \cite{D}.
Following this, we call the corresponding Dubrovin-type equation the Weierstrass-Baker-Dubrovin (WBD) equation in this paper.
Using the properties of the Jaulent-Miodek equation, they applied the Runge-Kutta method and realized a quadrature of high accuracy: for genus two, the classical Runge-Kutta method was applied to the Dubrovin equations with a desingularized local parameter on each real interval, where the two points move on different intervals and do not meet.
However, it is difficult to apply their method to the KdV and MKdV equations.
Hence, in order to respond to the suggestion in the review process of \cite{CNSNS24}, this paper addresses the high accuracy and the stability of the computation of the WBD equation.

\bigskip

Here we describe the physical background of the MKdV equation, which is the main object of this paper, and the motivation of this study, which shows how the high accuracy of the computation affects the understanding of the physical phenomena.

We have been studying a generalization of the elastica, that is, the plane curve $Z: S^1 \hookrightarrow \CC=\RR^2$ whose curvature $\kappa$ obeys the focusing modified Korteweg-de Vries (FMKdV) equation \cite{GoldsteinPetrich1, Mat97, MP16},
\begin{equation}
\partial_{t}\kappa +\frac{3}{2}\kappa^2 \partial_s \kappa +\partial_{s}^3 \kappa=0, \quad
\partial_{t}\phi +\frac{1}{2}(\partial_s \phi)^3 +\partial_{s}^3 \phi=0,
\label{eq:MKdV}
\end{equation}
where $s$ is the arclength and $\phi := \log \partial_s Z/\ii$ is the tangential angle of the curve ($\kappa = \partial_s \phi$).
The elastica whose curvature obeys the static MKdV equation, i.e., $\partial_t\kappa=c\,\partial_s\kappa$ with a constant $c$ in (\ref{eq:MKdV}), is the ground state of the Bernoulli-Euler energy $\cE=\displaystyle{\int \frac{1}{2} \kappa^2(s) ds}$ \cite{Eu1744}, and the solutions of (\ref{eq:MKdV}) describe a class of its excited states, the equi-energy states, which are related to the shape of supercoiled DNA \cite{Mat97, M24a}.
(These studies were inspired by Wadati and Tsuru's pioneering investigation of the shape of DNA \cite{WT}.)

In our investigations of supercoiled DNA as excited states of elastica, we have searched for hyperelliptic solutions of (\ref{eq:MKdV}) associated with hyperelliptic curves of higher genus.
We found solutions of the focusing gauged MKdV (FGMKdV) equation as differential identities of the $\al_a$ functions (\ref{eq:al}), and compared their shapes with the shapes of DNA \cite{M24a, Ma24b, Ma25b, Ma26}.
(The gauge term arises when we extract the real part of the focusing MKdV equation over $\CC$.)
To compare with the various shapes obtained from observed DNA, curves of genus $g\ge 5$ are needed, and it is necessary to handle the moduli parameters of the curves in a straightforward manner.
Handling the parameters of the curve is far simpler than handling the parameters of the Jacobian, i.e., of the Riemann theta function.

For the real solutions of the focusing MKdV equation, the finite branch points other than $b_0$ lie on the unit circle with the center $b_0$, and the points of $S^gX$ move on the circle; hence we use the angle expression $(\ee^{\ii\varphi},K)$ of the hyperelliptic curve instead of $(x,y)$ \cite{Ma26}.

To determine the shapes of the curves numerically in \cite{Ma24b, Ma25b, Ma26}, we used the method of \cite{CNSNS24}.
The quantities to be computed are the angles $\varphi_j$ of the points of $S^gX$ on the real subspace, whose sum gives the tangential angle $\psi=2\displaystyle{\sum_{j=1}^g\varphi_j}$ of the curve, and they are obtained by solving the WBD equation, a kind of ordinary differential equation.

In this paper, we regard the problem not as that of $x$ only but as that of the orbit in the $(x,y)$ space, i.e., we compute the solution of an ordinary differential equation in a higher-dimensional space, and we find that the computation is possible without the turning.
This makes the Runge-Kutta method, which was the issue in \cite{CNSNS24}, available.
As described in Section \ref{ssec:orbit}, we use the angle expression of the hyperelliptic curve and give the quadrature for $(\varphi,K)$, which improves the accuracy of the method in \cite{CNSNS24}; as shown in Figure \ref{fg:precision}, the Runge-Kutta method gives a computation of higher accuracy than the Euler method.

The quadrature with the turning as in \cite{CNSNS24} was applied in \cite{Ma24b, Ma25b, Ma26}.
Through the comparison with the present method, some differences in the computations of \cite{Ma24b, Ma25b, Ma26} were found, and we will comment on them in this paper.
In the computations of \cite{Ma25b, Ma26}, due to the timing of the turning, the results computed as examples are piecewise solutions of the FGMKdV equation, i.e. obeying the FGMKdV equation except some points (Appendix \ref{app:corr}),
although no such difference has been found in \cite{CNSNS24}.

For the initial states treated in \cite{Ma24b}, two points meet (collide) on the orbit, as described in Section \ref{sec:th2}, and a singularity arises there, which has to be avoided.
In \cite{Ma24b}, an Ansatz was adopted to avoid the singularity.
Behind it, in order to guarantee the reality of $\psi$ in (\ref{eq:psi}), the reality of each $\varphi_i$ was imposed in \cite{Ma24b, Ma25b, Ma26}.
The Ansatz was adopted within this assumption, but it had little mathematical ground; hence the computations in \cite{Ma24b} also provided piecewise solutions of the FGMKdV equation, not global one \cite{Ma25b, Ma26}.
The new quadrature in this paper does not require the reality of each $\varphi_i$, and it leads to a quadrature that avoids the singularity in a complex-analytically consistent way without the Ansatz; we give some comments on Remark \ref{rmk:MPAG63}.

The contents are as follows.
Section \ref{sec:th1} recalls the real hyperelliptic solutions of the FGMKdV equation of genus three and five.
Theorem \ref{4th:MKdVloop} gives the MKdV equation over $\CC$ as a differential identity on $S^gX$, whose real and imaginary parts give the FGMKdV equations (\ref{1eq:gaugedMKdV2});
Lemma \ref{4lm:dudphig} gives the inverse of the matrix $\cL$ of Lemma \ref{4lm:dudphi}, which leads to the WBD equation;
Theorem \ref{th:4.2} reduces (\ref{4eq:loopMKdV2}) to the coupled FGMKdV equations in the real coordinates;
Theorem \ref{4th:reality_gga} gives the global real solutions as the orbits in $S^g\tH_\RR$, and Remark \ref{rmk:lift} shows that their computation as the lift of the orbits in $S^g\cA_X$ requires the turning at the branch points.
In Section \ref{sec:th1}, Subsections \ref{ssec:corresp} and \ref{ssec:FGMKdV} give the derivation of the solutions from the correspondence between the Jacobian and $S^g\hX$ \cite{Ma26}; the readers who are not interested in the derivation may skip them, except for the important definitions, and go to Section \ref{ssec:orbit}, where the solutions are stated in terms of the real matrix $\cW$ and the orbits are considered.
Section \ref{ssec:orbit} gives the novel quadrature: Lemma \ref{lm:WBaker} gives the coupled WBD (CWBD) equation for $(\varphi,K)$, and Theorem \ref{th:W} shows that its solution gives the global solution of the FGMKdV equation without the turning at the branch points; the high-precision computation by the Runge-Kutta method and the numerical results for closed curves without meeting points follow (Subsections \ref{ssec:hp} and \ref{sec:res1}).
Section \ref{sec:th2} treats the meeting of two points on the same arc: Problem \ref{pb:meet} states the problem, Lemma \ref{lm:meet} shows that the meeting point is a fold of the real orbit, and Proposition \ref{pr:pair} gives the continuation of the orbit as a complex conjugate pair, which keeps $\psi$ real; the numerical results follow.
Section \ref{sec:disc} is devoted to discussion, including the comparison of the computed curves with the shapes of DNA.

\section{Real hyperelliptic solutions of the FGMKdV equation}\label{sec:th1}

Hereafter we assume that $g$ is odd; in particular, $g=3,5$.

\subsection{The hyperelliptic curve and the MKdV equation}\label{ssec:curveMKdV}

Let us consider the hyperelliptic curve $X$ of genus $g$,
\begin{equation}
X:\ y^2=(-1)^g(x-b_0)(x-b_1)(x-b_2)\cdots(x-b_{2g}),
\label{eq:X}
\end{equation}
where $b_i$ are mutually distinct points in $\CC$; their values are specified after Definition \ref{def:hX} in Subsection \ref{ssec:angle}.
Let $\lambda_{2g}:=-\sum_{i=0}^{2g} b_i$ and $S^k X$ be the $k$-th symmetric product of the curve $X$ \cite{ACGH85}. 
Further, we introduce the abelian covering $\tX$ of $X$, i.e., the abelianization of the space of paths on $X$ from $\infty$ modulo the homotopy equivalence \cite{Baker98, Wei54, M25, Ma26} \cite[\S16]{BT82}.
Letting $\gamma_{P, \infty}$ denote a path from $\infty$ to $P$, we have the projection $\kappa_X: \tX \to X$, ($\gamma_{P, \infty} \mapsto P$).

$S^k \tX$ also means the $k$-th symmetric product of the space $\tX$. 
The Abelian integral $\tv:=\displaystyle{\begin{pmatrix} \tv_1\\ \vdots \\ \tv_g\end{pmatrix}} : S^g  \tX \to \CC^g$ is defined by
\begin{equation}
\tv_i(\gamma_1, \ldots, \gamma_g)=\sum_{j=1}^g
 \tv_i(\gamma_j), \quad
\tv_i(\gamma_{(x,y), \infty}) = \int_{\gamma_{(x,y), \infty}} \nuI{i},\quad
\nuI{i} = \frac{x^{i-1}d x}{2y}.
\label{4eq:firstdiff}
\end{equation}
The Jacobian $J_X:=\CC^g/\Gamma_X$ is given by the lattice $\Gamma_X$ generated by the period matrix for the standard homology basis of $X$, and $\kappa_J: \CC^g \to J_X$ is the projection.
Due to the Abel-Jacobi theorem \cite{FarkasKra, ACGH85}, we also have the bi-rational map $v$ from $S^g X$ to $J_X$ by letting $v:=\tv$ modulo $\Gamma_X$.
We refer to $v$ as the Abel-Jacobi map.
Following Weierstrass \cite{Wei54}, we use the al function of the branch point $b_0$,
\begin{equation}
\al_0(u):=\gamma_0\sqrt{(b_0-x_1)(b_0-x_2)\cdots(b_0-x_g)}, \qquad
u=v((x_1,y_1),\ldots,(x_g,y_g)),
\label{eq:al}
\end{equation}
with a constant $\gamma_0$; it is a single-valued function on $\CC^g$ \cite{Ma26}.

Then we have the following relation for the MKdV equation \cite{Mat02c}, \cite[Theorem 2.3]{Ma26}.
\begin{theorem}\label{4th:MKdVloop} {\textrm{\cite{Mat02c}}}
For $((x_1,y_1),\cdots, (x_g,y_g)) \in S^g X$, the fixed branch point $(b_0, 0)$, and $u:= v( (x_1,y_1),$ $\cdots,(x_g,y_g))$,
$$
\displaystyle{
   \psi(u) :=-\ii \log (b_0-x_1)(b_0-x_2)\cdots(b_0-x_g)
}
$$
satisfies the MKdV equation over $\CC$,
\begin{equation}
(\partial_{u_{g-1}}-\frac{1}{2}
(\lambda_{2g}+3b_0)
          \partial_{u_{g}})\psi
           +\frac{1}{8}
\left(\partial_{u_g} \psi\right)^3
 +\frac{1}{4}\partial_{u_g}^3 \psi=0,
\label{4eq:loopMKdV2}
\end{equation}
where $\partial_{u_i}:= \partial/\partial u_i$ as a differential identity in $S^g X$ and $\CC^g$.

By letting  $a$-th component $u_a$ of $u \in \CC^g$ be decomposed to its real and imaginary parts, $u_a = u_{a\,\rr} + \ii u_{a\, \ri}$, $\partial_{u_a}=\frac{1}{2}(\partial_{u_a\,\rr}-\ii \partial_{u_a\,\ri})$, $(a=1, \ldots, g)$, and $\psi=\psi_\rr + \ii \psi_\ri$ of the real valued functions  $\psi_\rr$ and $\psi_\ri$, we have the coupled relation,
\begin{equation}
\begin{split}
&(\partial_{u_{g-1}\, \rr}-
A^+(u)\partial_{u_g\, \rr})\psi_\rr
           +\frac{1}{8}
\left(\partial_{u_g\, \rr} \psi_\rr\right)^3
+\frac{1}{4}\partial_{u_g\, \rr}^3 \psi_\rr=0,\\
&(-\partial_{u_{g-1}\, \ri}+A^-(u)\partial_{u_g\, \ri})\psi_\rr
           +\frac{1}{8}
\left(\partial_{u_g\, \ri} \psi_\rr\right)^3
+\frac{1}{4}\partial_{u_g\, \ri}^3 \psi_\rr=0,
\label{1eq:gaugedMKdV2}
\end{split}
\end{equation}
where $A^+(u)=(\lambda_{2g}+3b_{0}+\frac{3}{4}(\partial_{u_{g}\, \rr}\psi_\ri)^2)/2$ and $A^-(u)=(\lambda_{2g}+3b_{0}-\frac{3}{4}(\partial_{u_{g}\, \rr}\psi_\rr)^2)/2$.
(See Appendix \ref{app:corr} for the form of the second equation.)

\end{theorem}

We refer to (\ref{1eq:gaugedMKdV2}) as the focusing gauged MKdV (FGMKdV) equations. 
Here we take both cases $(u_{g\,\rr},u_{g-1\,\rr}) \in \RR^2$ and $\ii(u_{g\,\ri},u_{g-1\,\ri})$ in $\ii\RR^2$ in (\ref{1eq:gaugedMKdV2}).
\cite{MP22} gave that to obtain the real solution of the FMKdV equation (\ref{eq:MKdV}) is to find the situation that the following conditions are satisfied for the solutions of (\ref{1eq:gaugedMKdV2}):
\begin{enumerate}

\item[CI] $\prod_{i=1}^g |x_i - b_a|=$ a constant $(> 0)$,

\item[CII] $d u_{g\,\ri}=d u_{g-1\, \ri}=0$ or $d u_{g\,\rr}=d u_{g-1\, \rr}=0$, and

\item[CIII] $A^\pm(u)$ is a real constant:
if $A^\pm(u)=$ constant, (\ref{1eq:gaugedMKdV2}) is reduced to (\ref{eq:MKdV}), i.e., $\psi_\rr=\phi$. 
\end{enumerate}


\subsection{The curve $\hX$ in the angle expression and its related Jacobian}\label{ssec:angle}

In order to extract the real solutions of the focusing MKdV equation from (\ref{4eq:loopMKdV2}), we have studied the real hyperelliptic solutions in a series of works \cite{Ma24b, Ma25b, Ma26}, which leads to Theorems \ref{th:4.2} and \ref{th:W} below.

In order to obtain the theorem, we set up the hyperelliptic curve $X$ and construct the double covering $\hX$ of $X$ such that we have a natural commutative diagram,
\begin{equation}
\xymatrix{ 
 \tX \ar[dr]^{\kappa_X}\ar[r]^-{\kappa_\hX}& \hX \ar[d]^-{\varpi_\hX} \\
  & X.
}\label{2eq:al_hyp_kappas}
\end{equation}

Since we are concerned with the real solutions of the FGMKdV equation, we express $\hX$ in the angle $\varphi$ \cite[Lemma 3.4]{Ma26}.

\begin{definition}\label{def:hX}
{\rm{
For $k_1>k_2>\cdots>k_g>0$ with $k_i\neq1$, the curve $\hX$ is given by
\begin{equation}
K^2=f_\mathrm{ang}(\varphi),\qquad
f_\mathrm{ang}(\varphi):=\frac{(1-k_1^2 \sin^2 \varphi)(1-k_2^2 \sin^2 \varphi)\cdots
(1-k_g^2 \sin^2 \varphi)}{k_1^2k_2^2\cdots k_g^2},
\label{4eq:HEcurve_phi}
\end{equation}
where $(\ee^{\ii\varphi}, K)$ are its coordinates.
}}
\end{definition}

Unless otherwise stated, we assume $k_g>1$; the case $k_g<1$ is considered in Remark \ref{rmk:kless1} and Subsection \ref{sec:res2}.

\begin{figure}[H]
\begin{center}
\includegraphics[width=0.42\hsize]{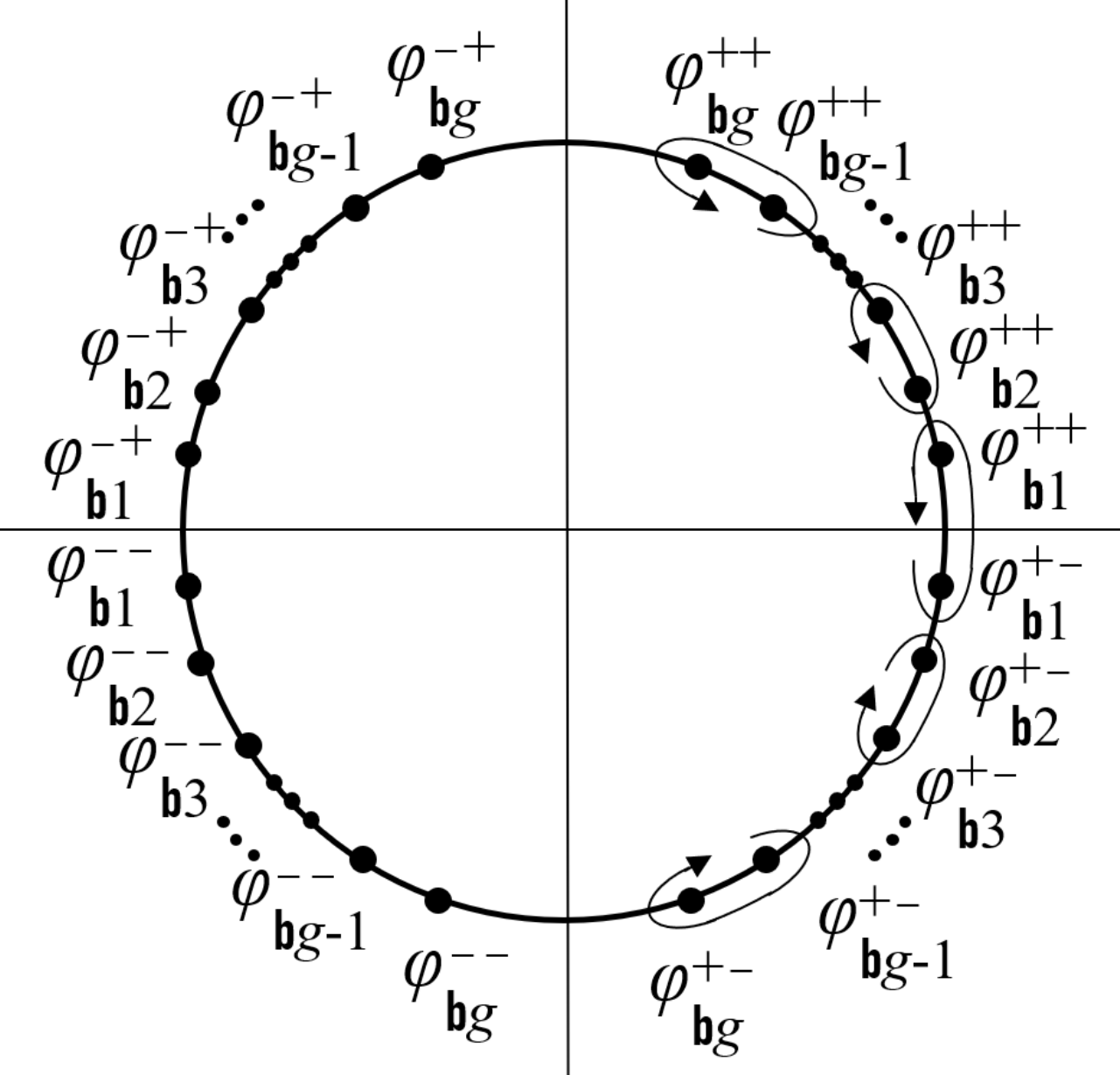}
\end{center}
\caption{
$\cA_X \subset S^1$:
$k_1> k_2 > \cdots > k_g>1.0$
 for odd $g$.
}\label{fg:Fig01}
\end{figure}

\begin{figure}[H]
\begin{center}
\begin{tabular}{cc}
\includegraphics[width=0.42\hsize]{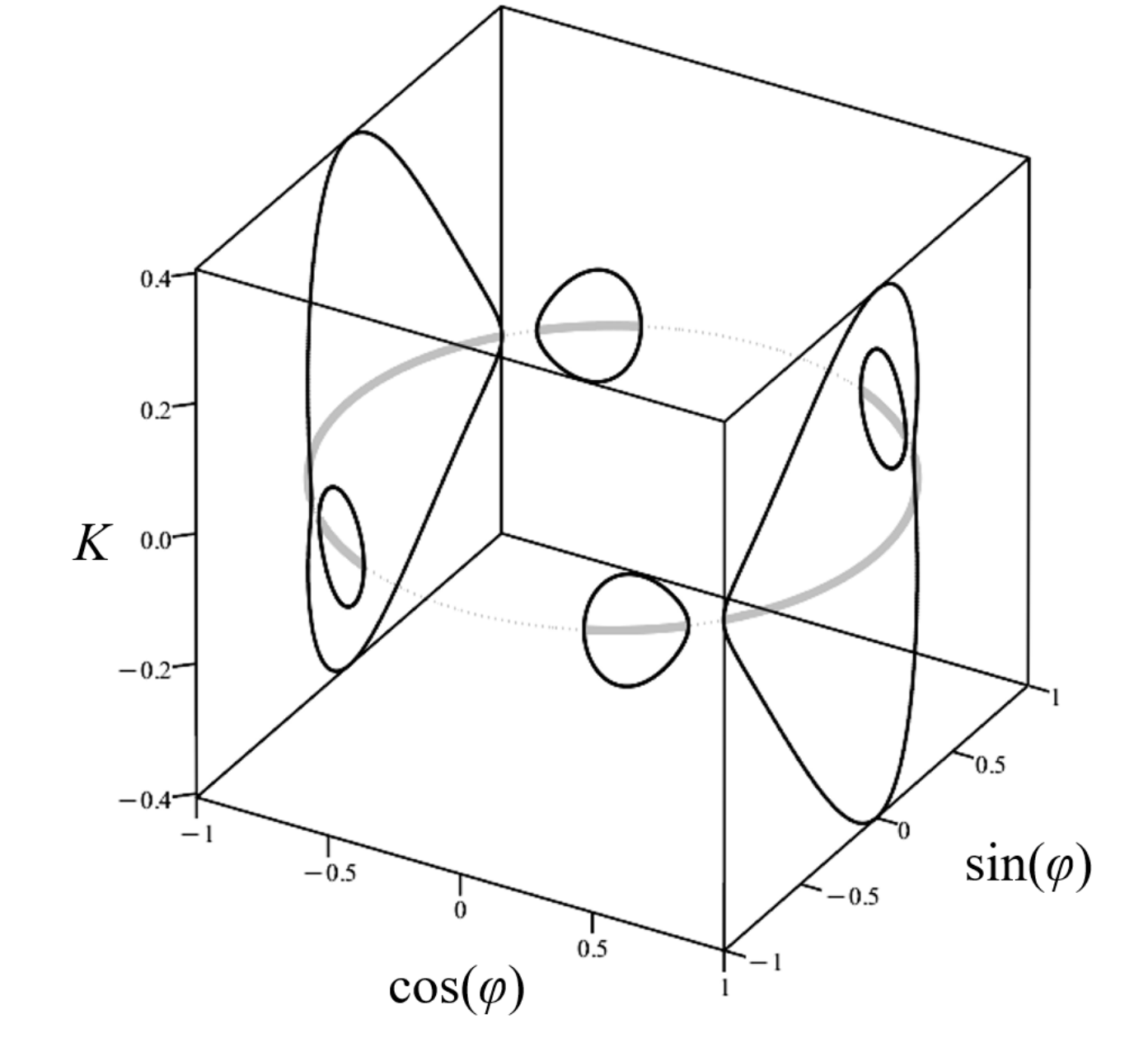} & \includegraphics[width=0.42\hsize]{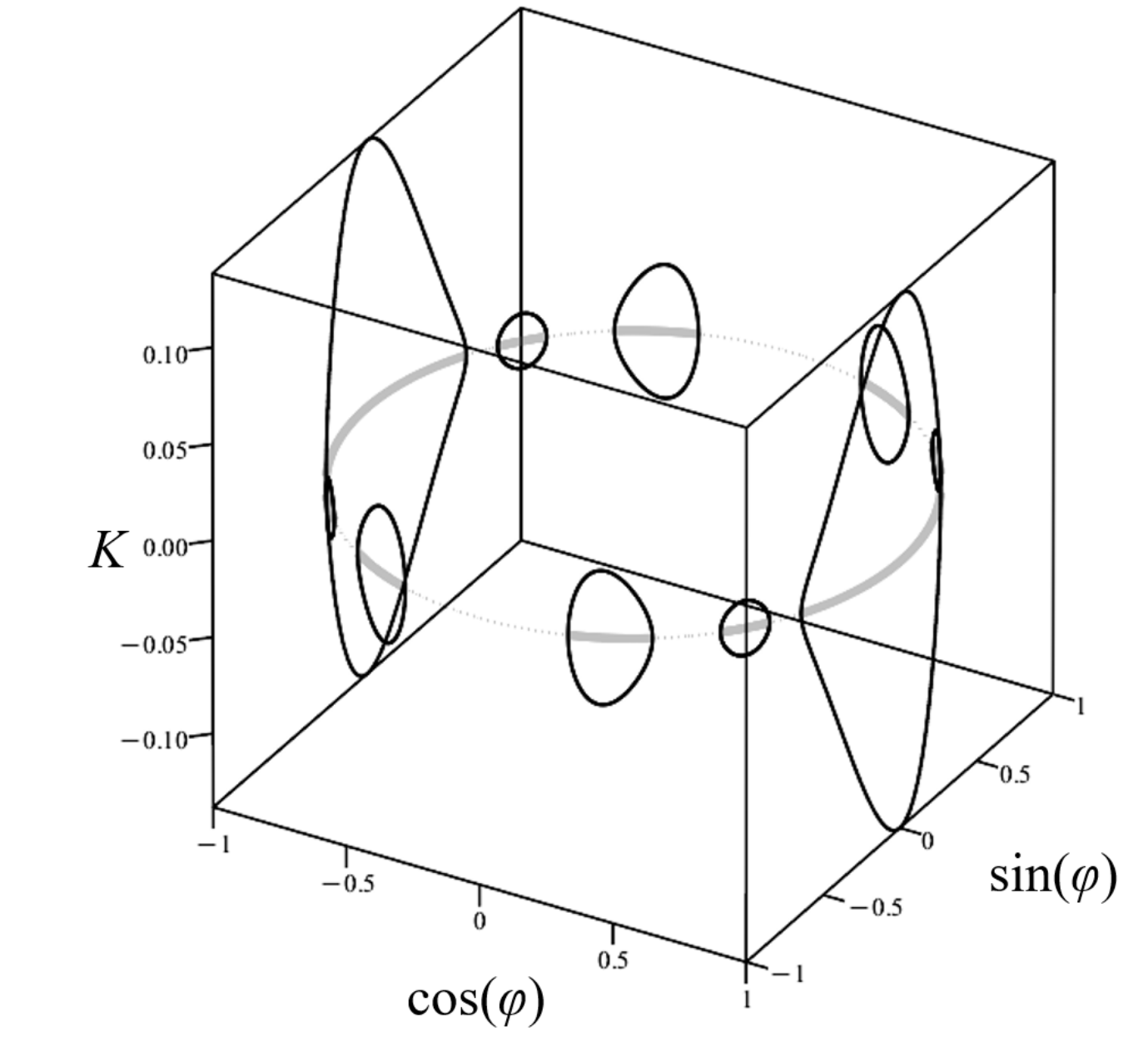}\\
(a) & (b)
\end{tabular}
\end{center}
\caption{The real part of the double covering $\hX$ of $X$: (a) $g=3$, (b) $g=5$.
The real part shown here is $H_\RR$ in Definition \ref{Asmp2}, which lies over the arcs $\cA_X$ by the projection $\varpi_H$ in (\ref{2eq:H_hyp_kappas}).
The axes are $(\cos\varphi,\sin\varphi,K)$, and the moduli are (a) $(k_1,k_2,k_3)=(1.6,1.4,1.1)$ and (b) $(k_1,\ldots,k_5)=(2.2,1.8,1.45,1.2,1.05)$.
}\label{fg:hX}
\end{figure}

The curve $X$ associated with $\hX$ is given as follows.
Let
\begin{equation}
\varphi_{\fb,i}^{++}:=\arcsin\frac{1}{k_i}, \quad\mbox{i.e.,}\quad k_i=\frac{1}{\sin\varphi_{\fb,i}^{++}}, \qquad (i=1,2,\ldots,g),
\label{eq:phib}
\end{equation}
so that $0<\varphi_{\fb,1}^{++}<\varphi_{\fb,2}^{++}<\cdots<\varphi_{\fb,g}^{++}<\pi/2$.
The branch points of $X$ in (\ref{eq:X}) are $b_0\in\RR$ and
$$
b_{2i-1}-b_0=\ee^{2\ii\varphi_{\fb,i}^{++}}, \quad
b_{2i}-b_0=\ee^{-2\ii\varphi_{\fb,i}^{++}}=\overline{b_{2i-1}-b_0}, \quad (i=1,2,\ldots,g),
$$
i.e., the other finite branch points lie on the unit circle with the center $b_0$ \cite[Assumption 3.1]{Ma26}; $b_0$ only gives a translation of $X$; we set $b_0=-1$ in Lemma \ref{4lm:dudphi} and below.
Then $\hX$ is the double covering of $X$ associated with $\al_0$, i.e., the curve on which $\sqrt{b_0-x}$ is single-valued \cite{Ma26};
$\ee^{2\ii \varphi}=x-b_0$ and $f_{\mathrm{ang}}$ in (\ref{4eq:HEcurve_phi}) corresponds to the right hand side of (\ref{eq:X}) so that this choice of the branch points gives the reality of (\ref{4eq:HEcurve_phi}) (Figures \ref{fg:Fig01} and \ref{fg:hX}).

\begin{remark}\label{rmk:kless1}
{\rm{
If $k_i<1$ for some $i$, the factor $1-k_i^2\sin^2\varphi$ is positive for real $\varphi$, and it gives no branch point on the unit circle.
The corresponding branch points of $X$ lie on the real axis, $b_{2i-1}-b_0=-\ee^{-2\,\mathrm{arccosh}(1/k_i)}$ and $b_{2i}-b_0=-\ee^{2\,\mathrm{arccosh}(1/k_i)}$, which are mapped to each other by the reflection in the unit circle; they are given by $\sin\varphi=1/k_i$ with $\varphi=\pi/2\pm\ii\,\mathrm{arccosh}(1/k_i)$.
In this case, the arcs below are defined only by the branch points on the unit circle, i.e., by $k_i>1$.
The examples of \cite{Ma24b} computed in Subsection \ref{sec:res2} have $k_3<1$ for $g=3$.
}}
\end{remark}

For simplicity, let us consider the unit circle in $\CC$ with $4g$ points $\ee^{\ii\varphi_{\fb,i}^{\pm\pm}}$ $(i=1,2,\ldots,g)$ as illustrated in Figure \ref{fg:Fig01}, where $\varphi_{\fb,i}^{++}$ are those in (\ref{eq:phib}), $\varphi_{\fb,i}^{+-}:=-\varphi_{\fb,i}^{++}$ and $\varphi_{\fb,i}^{-\pm}:=\pi\mp\varphi_{\fb,i}^{++}$ \cite{Ma26}.
Further, we rename them and define several sets.
\begin{definition}
{\rm{
$\varphi_{\fb}^{[1\pm]}:=\varphi_{\fb,1}^{+\pm}$,
$$
\varphi_{\fb}^{[\ell+]}:=\varphi_{\fb, 2\ell-1}^{++}, \
\varphi_{\fb}^{[\ell-]}:=\varphi_{\fb, 2\ell-2}^{++}, \ (\ell =  2, 3,
\cdots, (g+1)/2),
$$
$$
\varphi_{\fb}^{[(\ell+(g-1)/2+)]}:=\varphi_{\fb, 2\ell-2}^{+-}, \
\varphi_{\fb}^{[(\ell+(g-1)/2-)]}:=\varphi_{\fb, 2\ell-1}^{+-}, \
(\ell =  2, 3, \cdots, (g+1)/2),
$$
\begin{equation}
\cA_X^\circ:= \{ \ee^{\ii\varphi} \ |\ \varphi \in \cA_X^{\varphi}\}, \qquad
\cA_X^{\varphi}:=\bigcup_{\ell=1}^{g}
[\varphi_{\fb}^{[\ell-]}, \varphi_{\fb}^{[\ell+]}].
\label{eq:cAXodd}
\end{equation}
We also define $\cA_X:=\cA_X^\circ \cup
[\overline{\ii \cA_X^\circ}]\ii^{-1}$.
}}
\end{definition}

The curve $\hX$ in $(\ee^{\ii\varphi}, K)$ is of genus $2g-1$, and it is characterized by the curve $X$ of genus $g$.
Figure \ref{fg:hX} shows the real part of $\hX$, i.e., the points $(\ee^{\ii\varphi}, K)$ with real $K$, for $g=3$ and $g=5$.
It consists of ovals over the arcs of $\cA_X$; on each oval, $K=\pm\sqrt{f_\mathrm{ang}(\varphi)}$ and $K$ changes its sign at the two branch points at the ends of the arc.

\begin{definition}\label{Asmp2}
{\rm{
Hereafter, we assume that $\varphi\in [-\pi, \pi)=\RR/(2\pi \ZZ)-\pi$ as a local parameter of the covering $\RR$ of $S^1:=\{\ee^{\ii \varphi}\}$ and consider $H:=\hvarpi_x^{-1}S^1$.
$H$ is parameterized by $(\ee^{\ii \varphi}, K)$ and $(\varphi, K)$.
We introduce the sets
$$
H_\RR :=\{ (\ee^{\ii \varphi}, K)\in H \ |\ K \in \RR\},
\quad
H_\RR^\varphi :=\{ (\varphi, K) \ |\ \varphi \in [-\pi, \pi), (\ee^{\ii \varphi}, K)\in H_\RR \},
$$
so that we have natural immersion $\iota_H$ and projection $\varpi_H$:
\begin{equation}
\xymatrix{
 H_\RR \ar[dr]^{\varpi_H}\ar[r]^-{\iota_H}& \hX \ar[d]^-{\varpi_\hX|_H} \\
  & {\ \ \ \  \cA_X\subset S^1}.
}\label{2eq:H_hyp_kappas}
\end{equation}
We refer to these loops in $H_\RR$ as ovals following real algebraic geometry \cite{Vir08} (see Figure \ref{fg:hX}).

Further, we define their covering spaces
$$
\tH :=\kappa_{\hX}^{-1} H, \quad
\tH_\RR :=\kappa_{\hX}^{-1} H_\RR, \quad
\tH_\RR^\varphi,
$$
and their $g$-th symmetric products
$$
S^g H, \quad S^g H_\RR, \quad
S^g H_\RR^\varphi, \quad
S^g \tH, \quad S^g \tH_\RR, \quad
S^g \tH_\RR^\varphi.
$$
Here we also define the map,
\begin{equation}
\Phi: \tX \supset \tH_\RR \to [-\pi, \pi), \quad\left( \gamma \mapsto
\varphi_\gamma=\frac{1}{\ii}\log (\hvarpi_x\hkappa_\hX\gamma)\right).
\label{eq:trans_Phi}
\end{equation}
Moreover, we define $[S^g \tH_\RR]^0:=$
 $(\varpi_H\circ\kappa_\hX)^{-1}\prod_{a=1}^g [\varphi_\fb^{[a-]}, \varphi_\fb^{[a+]}]$, where
$\prod_{a=1}^g [\varphi_\fb^{[a-]}, \varphi_\fb^{[a+]}]\subset S^g \cA_X^\varphi$.
In other words, for $(\gamma_1, \ldots, \gamma_g) \in [S^g \tH_\RR]^0$, we set $\varpi_H\circ\kappa_\hX\gamma_i$ into $[\varphi_\fb^{[i-]}, \varphi_\fb^{[i+]}]$ respectively.
}}
\end{definition}

The holomorphic one-forms $\nuI{i}$ in (\ref{4eq:firstdiff}) are expressed in terms of $(\varphi,K)$ as follows.

\begin{lemma} \label{4lm:dudphi}
Let $b_0=-1$, i.e., $x=\ee^{2\ii\varphi}-1$. For $( \ee^{\ii \varphi_j}, K_j)_{j=1, 2, \ldots, g}\in S^gH$, the following holds:
$$
\left[\begin{matrix} d u_1 \\ d u_2\\ \vdots \\d u_\ell\\ \vdots \\ du_g
\end{matrix}\right]
=\frac{1}{2}
\left[
\frac{ \ee^{-(g-\ell)\ii\varphi_k}(2\ii \sin \varphi_k)^{\ell-1}}
{(2\ii)^{g-1}  K_k}
\right]
\left[\begin{matrix} d \varphi_1 \\ d \varphi_2 \\ \vdots \\
d \varphi_k \\ \vdots \\ d \varphi_g\end{matrix}\right].
$$
Let the matrix be denoted by $\cL=(\cL_{ij})$,
$$
\cL_{ij}=\displaystyle{\left[
\frac{(\cos\varphi_j-\ii\sin\varphi_j)^{(g-i)}(2\ii \sin\varphi_j)^{i-1}}
{(2\ii)^{g-1}  K_j}\right]_{ij}}.
$$
Then the determinant of $\cL$,
$$
\det(\cL)=\displaystyle{
\frac{\prod_{i<j}\sin(\varphi_j-\varphi_i)}{(2\ii)^{g(g-1)/2} K_1 K_2 \cdots K_g}}.
$$
\end{lemma}

\subsection{The correspondence between the Jacobian and $S^g\hX$}\label{ssec:corresp}

If we consider the inverse of $\cL$, we obtain the relation that each $d\varphi_i$ is expressed by the $du_j$.
This relation is the key in the Weierstrass-Baker theory on the hyperelliptic functions, and the flow along a direction $a\in\CC^g$ in the $u$-coordinates is the WBD equation.

However, since the inverse matrix contains complex numbers, it cannot generate the real solutions of the FGMKdV equation directly.
Thus we introduce the real coordinates $t={}^t(t_1,\ldots,t_g)$ by
\begin{equation}
\left[
\begin{matrix} dt_1 \\ \vdots \\ d t_g\end{matrix}\right]
:=\cI\cB\cS
\left[\begin{matrix} du_1 \\ \vdots \\ d u_g\end{matrix}\right], \qquad
\cS:=\mathrm{diag}((-1)^{g-1}, (-1)^{g-2}, \ldots, -1, 1),
\label{eq:dtdu}
\end{equation}
where $\cI$ and $\cB$ are the following matrices \cite[Lemma 3.15, Proposition A.2]{Ma26}, though the details are left to \cite{Ma26}:

$g=3$ case:
$$
\cI=\left[\begin{matrix}
1 & & \\
 & \ii& \\
 &  & 1 \\
\end{matrix}\right], \quad
\cB=\left[\begin{matrix}
1 & -1 & 0 \\
0 & -2 & 1 \\
0 & 0  & 1 \\
\end{matrix}\right], \quad
\cS=\left[\begin{matrix}
1 & & \\
 & -1& \\
 &  & 1 \\
\end{matrix}\right],
$$

$g=5$ case:
$$
\cI=\left[\begin{matrix}
1 &  &  &  & \\
 & \ii&  &  & \\
 &   & 1    & &  \\
 &  &    &\ii &  \\
 &   &   & & 1 \\
\end{matrix}\right], \quad
\cB=\left[\begin{matrix}
1 & -2 & 0 & 1 & 0\\
0 & -2/3& 1 & -1/3 & 0\\
0 & 0  & 1    &-1 & 0 \\
0 & 0  & 0    &-2 & 1 \\
0 & 0  &0   &0 & 1 \\
\end{matrix}\right], \quad
\cS=\left[\begin{matrix}
1 &  &  &  & \\
 & -1&  &  & \\
 &   & 1    & &  \\
 &  &    &-1 &  \\
 &   &   & & 1 \\
\end{matrix}\right].
$$
Here $\cB$ for $g=3$ is the restriction of $\cB$ for $g=5$ to the last three rows and columns.

We denote $\fs_i:= \sin \varphi_i$ and $\fc_i:= \cos \varphi_i$, and use the matrices of \cite[Lemmas 3.9--3.11]{Ma26},
$$
\cK:=2^{g-1}
\left[\begin{matrix}
 K_1 &  & & \\
& K_2 &  &  \\
 &  &\ddots & \\
& & &  K_g \\
\end{matrix}\right],
\quad
\cD:=
2^{g-1}\left[\begin{matrix}
\displaystyle{\prod_{i\neq 1}}(\fc_i\fs_1-\fc_1\fs_i) &  &  \\
  &\ddots & \\
& & \displaystyle{\prod_{i\neq g}}(\fc_i\fs_g-\fc_g\fs_i)
\end{matrix}\right],
$$
$$
\cE:=
\left[\begin{matrix}
\varepsilon_{1,0} & \varepsilon_{1,1} & \cdots &  \varepsilon_{1,g-1}\\
\varepsilon_{2,0} & \varepsilon_{2,1} & \cdots &  \varepsilon_{2,g-1}\\
\vdots & \vdots &\ddots &\vdots \\
\varepsilon_{g,0} & \varepsilon_{g,1} & \cdots &  \varepsilon_{g,g-1}\\
\end{matrix}\right],
$$
where $\fc_i\fs_j-\fc_j\fs_i=\sin(\varphi_j-\varphi_i)$, and $\varepsilon_{j,k}$ are the coefficients of the polynomial of $\eta$,
$$
\prod_{i=1,\neq j}^{g} ((\fs_i + \ii \fc_i) \eta - 2 \fs_i)=\varepsilon_{j,g-1} \eta^{g-1} + \cdots + \varepsilon_{j,1} \eta + \varepsilon_{j,0}.
$$
We decompose $\varepsilon_{j,k}$ into real parts and imaginary parts.
For $j=1,\ldots,g$ and $k=0,1,\ldots,g-1$, let
$$
\fe_{j,k}:=2^{g-1-k}\sum_{\substack{I\subset\{1,\ldots,g\}\setminus\{j\}\\ |I|=k}}\
\prod_{i\in I}\fc_i\prod_{i\notin I\cup\{j\}}\fs_i,
$$
e.g., for $g=5$ and $j=5$,
\begin{align*}
\fe_{5,0} &= 16 \fs_{1} \fs_{2} \fs_{3}\fs_{4},\qquad
\fe_{5,1} = 8 (\fs_{1} \fs_{2} \fs_{3}\fc_{4}
             + \fs_{1} \fs_{2} \fc_{3}\fs_{4}
             + \fs_{1} \fc_{2} \fs_{3}\fs_{4}
             + \fc_{1} \fs_{2} \fs_{3}\fs_{4}),\\
\fe_{5,2} &= 4 (\fs_{1} \fs_{2} \fc_{3} \fc_{4}
            + \fs_{1} \fs_{3} \fc_{2} \fc_{4}
            + \fs_{1} \fs_{4} \fc_{2} \fc_{3}
            + \fs_{2} \fs_{3} \fc_{1} \fc_{4}
            + \fs_{2} \fs_{4} \fc_{1} \fc_{3}
            + \fs_{3} \fs_{4} \fc_{1} \fc_{2}),\\
\fe_{5,3} &=  2 (\fs_{1} \fc_{2} \fc_{3} \fc_{4}
            + \fs_{2} \fc_{1} \fc_{3} \fc_{4}
            + \fs_{3} \fc_{1} \fc_{2} \fc_{4}
            + \fs_{4} \fc_{1} \fc_{2} \fc_{3}),\qquad
\fe_{5,4} = \fc_{1} \fc_{2} \fc_{3} \fc_{4}.
\end{align*}
These are real for real $\varphi_i$, and the direct computation shows the following \cite[Lemma 3.13]{Ma26}.

$g=3$ case:
$$
\varepsilon_{j,0}= \fe_{j,0},\quad
\varepsilon_{j,1}= -\fe_{j,0}-\ii\fe_{j,1},\quad
\varepsilon_{j,2}= \frac{1}{4}\fe_{j,0} +\frac{\ii}{2} \fe_{j,1}-\fe_{j,2}.
$$

$g=5$ case:
\begin{gather*}
\varepsilon_{j,0}= \fe_{j,0},\quad
\varepsilon_{j,1}= -2\fe_{j,0}-\ii\fe_{j,1},\quad
\varepsilon_{j,2}= \frac{3}{2}\fe_{j,0} +\frac{3\ii}{2} \fe_{j,1}-\fe_{j,2},\\
\varepsilon_{j,3}= -\frac{1}{2}\fe_{j,0}
-\frac{3\ii}{4}\fe_{j,1}+\fe_{j,2}+\ii\fe_{j,3},\quad
\varepsilon_{j,4}= \frac{1}{16}\fe_{j,0}
+\frac{\ii}{8}\fe_{j,1}-\frac{1}{4}\fe_{j,2}-\frac{\ii}{2}\fe_{j,3}+\fe_{j,4}.
\end{gather*}
We set
\begin{gather}
\varepsilon_{j,0,\even}:= \fe_{j,0},\quad
\varepsilon_{j,2,\odd}:= \frac{3}{2}\fe_{j,1},\quad
\varepsilon_{j,2,\even}:= \frac{3}{2}\fe_{j,0} -  \fe_{j,2},\nonumber\\
\varepsilon_{j,4,\odd}:= \frac{1}{8}\fe_{j,1}-\frac{1}{2}\fe_{j,3},\quad
\varepsilon_{j,4,\even}:=  \frac{1}{16}\fe_{j,0}- \frac{1}{4}\fe_{j,2}
                           +\fe_{j,4}
\label{eq:varepsilon_eo5}
\end{gather}
for $g=5$.
Using them, we define the real matrices $\tcV$:

$g=3$ case:
$$
\tcV:=\left[\begin{matrix}
\fe_{1,0} & \frac{1}{2}\fe_{1,1} & \frac{1}{4}\fe_{1,0}-\fe_{1,2}\\
\fe_{2,0} & \frac{1}{2}\fe_{2,1} & \frac{1}{4}\fe_{2,0}-\fe_{2,2}\\
\fe_{3,0} & \frac{1}{2}\fe_{3,1} & \frac{1}{4}\fe_{3,0}-\fe_{3,2}
\end{matrix}\right]
=\left[\begin{matrix}
4\fs_2\fs_3 & \sin(\varphi_2+\varphi_3) & -\cos(\varphi_2+\varphi_3)\\
4\fs_3\fs_1 & \sin(\varphi_3+\varphi_1) & -\cos(\varphi_3+\varphi_1)\\
4\fs_1\fs_2 & \sin(\varphi_1+\varphi_2) & -\cos(\varphi_1+\varphi_2)
\end{matrix}\right],
$$

$g=5$ case:
$$
\tcV:=\left[\begin{matrix}
\varepsilon_{1,0,\even} & \varepsilon_{1,2,\odd} &
\varepsilon_{1,2,\even} &
\varepsilon_{1,4,\odd} &
\varepsilon_{1,4,\even}\\
\varepsilon_{2,0,\even} &
\varepsilon_{2,2,\odd} &
\varepsilon_{2,2,\even} &
\varepsilon_{2,4,\odd} &
\varepsilon_{2,4,\even}\\
\vdots & \vdots &\vdots &\vdots &\vdots \\
\varepsilon_{5,0,\even} &
\varepsilon_{5,2,\odd} &
\varepsilon_{5,2,\even} &
\varepsilon_{5,4,\odd} &
\varepsilon_{5,4,\even}
\end{matrix}\right],
$$
where $\varepsilon_{i,4,\odd}=-\sin(\sum_{j\neq i}\varphi_j)$ and $\varepsilon_{i,4,\even}=\cos(\sum_{j\neq i}\varphi_j)$ $(i=1,\ldots,5)$.
Then for both cases we have $\cE=\tcV\cI\cB$ with $\cI$ and $\cB$ in (\ref{eq:dtdu}) \cite[Lemma 3.15]{Ma26}.
Here the decomposition for $g=3$ is written in the same form as that for $g=5$ in \cite{Ma26}, which differs in convention from \cite{Ma25b}.

Then we have the lemma \cite[Lemma 3.21]{Ma26}.
\begin{lemma} \label{4lm:dudphig}
For $(\varphi_a, K_a)_{a=1, \ldots, g} \in S^g H$, $\varphi_a \neq \varphi_b$ $(a\neq b)$, we have
\begin{equation}
\displaystyle{
\begin{pmatrix} d \varphi_1 \\ d \varphi_2 \\ \vdots \\ d \varphi_g\end{pmatrix}
=2\epsg\cK\cD^{-1} \cE\cS
\begin{pmatrix} d u_1 \\ d u_2\\ \vdots \\ du_g\end{pmatrix}
=2\epsg\cV
\begin{pmatrix} d t_1 \\ d t_2\\ \vdots \\ dt_g\end{pmatrix}
},
\qquad
\cL^{-1}=\epsg\cK \cD^{-1}\cE\cS,
\label{eq:Elas3.14}
\end{equation}
where $\epsg:=\ii^{1-g}$ and
\begin{equation}
\cV=(\cV_1,\ldots,\cV_g):=\cK\cD^{-1}\tcV,\qquad
\cV_{j,k}=\frac{K_j\tcV_{j,k}}{\prod_{i\neq j}\sin(\varphi_j-\varphi_i)}.
\label{eq:cV}
\end{equation}
$\cV$ is real valued for $(\varphi_a, K_a)_{a=1, \ldots, g} \in S^g H_\RR^\varphi$.
\end{lemma}

\subsection{The FGMKdV equation via the correspondence between the Jacobian and $S^g\hX$}\label{ssec:FGMKdV}

We set the function
\begin{equation}
\psi := 2(\varphi_1+\varphi_2+\cdots+\varphi_g),
\label{eq:psi}
\end{equation}
on a certain subset of $\CC^g$, which is equal to $-\ii\log\al_0(u)^2$ and to $\psi$ in Theorem \ref{4th:MKdVloop} up to constants.
It satisfies the MKdV equation (\ref{4eq:loopMKdV2}) over $\CC$,
where $\lambda_{2g}+3b_0$ is a constant determined by the curve; by the branch points in Subsection \ref{ssec:angle} with $b_0=-1$ and $\sin\varphi_{\fb,i}^{++}=1/k_i$, we have $b_{2i-1}+b_{2i}=2b_0+2\cos2\varphi_{\fb,i}^{++}=-4/k_i^2$ and
$$
\lambda_{2g}+3b_0=4\sum_{i=1}^g\frac{1}{k_i^2}-2,
$$
which also holds for $k_i<1$ in Remark \ref{rmk:kless1}, since $2b_0-2\cosh(2\,\mathrm{arccosh}(1/k_i))=-4/k_i^2$.

Then we have the theorem as in \cite[Theorem 4.4]{Ma26} (see Appendix \ref{app:corr}).
\begin{theorem}\label{th:4.2}
Assume $\varphi_i\in \RR$,  $(i=1, 2, \ldots, g)$, i.e., $\psi\in \RR$ or $\psi_{\ri}=0$.
Let $t:=t_{g-2\rr}$, $\ft:=t_{g-1\rr}$,  and $s:=t_{g\rr}$ belonging to $\RR$, and let us consider the differential equation,
\begin{equation}
\begin{pmatrix} d\varphi_1 \\ d \varphi_2 \\ \vdots \\ d \varphi_g\end{pmatrix}
=2\epsg(\cV_{g-2}, \cV_{g-1},\cV_g)\begin{pmatrix} dt \\ d \ft \\ d s\end{pmatrix}.\label{eq:4.2}
\end{equation}
Then (\ref{4eq:loopMKdV2}) is reduced to the coupled FGMKdV equations,
\begin{eqnarray}
&&(\partial_{u_{g-1},\rr}-\frac{1}{2}
(\lambda_{2g}+3b_0+\frac{3}{4}(\partial_\ft\psi_\rr)^2)
          \partial_{s})\psi_\rr +\frac{1}{8}
\left(\partial_{s} \psi_\rr\right)^3
 +\frac{1}{4}(\partial_{s}^3 \psi_\rr-3\partial_s\partial_\ft^2\psi_\rr)=0,
\label{eq:FGMKdV1r}
\\
&&(\partial_{u_{g-1},\ri}+\frac{1}{2}
(\lambda_{2g}+3b_0-\frac{3}{4}(\partial_s\psi_\rr)^2)
          \partial_{\ft})\psi_\rr +\frac{1}{8}
\left(\partial_{\ft} \psi_\rr\right)^3
 +\frac{1}{4}(\partial_{\ft}^3 \psi_\rr-3\partial_s^2\partial_\ft\psi_\rr)=0.
\label{eq:FGMKdV1i}
\end{eqnarray}
If $\partial_{u_g,\rr} \psi_{\ri}=\partial_s \psi_\ri=\partial_\ft \psi_\rr=$ constant for the region $S^g H_\RR$ (as a function of $(s,\ft)$, so that also $\partial_s\partial_\ft^2\psi_\rr=0$), (\ref{eq:FGMKdV1r}) is further reduced to the FMKdV equation over $\RR$.
\end{theorem}

We call (\ref{eq:4.2}) the WBD equation as mentioned in the Introduction.
The coupled equations (\ref{eq:FGMKdV1r}) and (\ref{eq:FGMKdV1i}) are the FGMKdV equations (\ref{1eq:gaugedMKdV2}) expressed in terms of the real coordinates $s$ and $\ft$.

Here $t=t_{g-2\rr}$ is a real coordinate of the Jacobian, and it differs from the time $t$ in (\ref{eq:MKdV}).

The plane curve is
\begin{equation}
Z(s)=\int_0^s \ee^{\ii\psi_\rr(s')}ds',
\label{eq:Z}
\end{equation}
whose tangential angle is $\psi_\rr$ and curvature $\partial_s\psi_\rr$.

\begin{theorem}\label{4th:reality_gga}
Let $(P_{a,0}=( \ee^{\ii\varphi_{a,0}}$, $K_{a,0}))_{a=1,\ldots,g}$ be a point in $\kappa_\hX[S^g \tH_\RR]^0$ where $\varphi_{a,0}\in [\varphi_\fb^{[a-]}, \varphi_\fb^{[a+]}]$, and set $\gamma_0 \in [S^g \tH_\RR]^0$ such that $\kappa_{\hX}\gamma_0=(P_{a,0})_{a=1,\ldots,g}$.
For $(t,s) \in \RR^2$,
\begin{equation}
  \begin{pmatrix} \varphi_1(t,s) \\ \varphi_2(t,s) \\ \vdots\\ \varphi_g(t,s)
  \end{pmatrix}
 :=  2\epsg\left(\int^t_0\cV_{g-2} d t + \int^s_0 \cV_g d s\right)+
\begin{pmatrix} \varphi_{1,0} \\ \varphi_{2,0} \\ \vdots\\ \varphi_{g,0}
  \end{pmatrix}
\label{eq:Xipnt}
\end{equation}
forms $\gamma(t,s)\in S^g \tH_\RR$ such that $\gamma(0,0)=\gamma_0$.
Then the image of $\gamma$,
\begin{equation}
\tSS_{\gamma_0}:=\{ \gamma(t,s) \ | \ (t,s) \in \RR^2\}\subset S^g\tH_\RR,
\label{eq:tS_varphi}
\end{equation}
provides a global solution of the FGMKdV equation in Theorem \ref{th:4.2}.
\end{theorem}

\begin{remark}\label{rmk:lift}
{\rm{
In Theorem \ref{4th:reality_gga}, the angles $\varphi_a$ are computed on $S^g\cA_X^\varphi$, and the orbit in $S^g\tH_\RR$ is obtained as their lift; this gives rise to the problem of the branching.
In \cite{Ma24b, Ma25b, Ma26}, (\ref{eq:Xipnt}) was evaluated by the following quadrature.
We consider a primitive quadrature (\ref{eq:4.2}) for a real infinitesimal value $\delta s$ instead of $ds$ by letting $dt =0$ and $d\ft =0$.
We find $\delta \varphi_{a} =2\epsg\cV_{g,a} \delta s$ from (\ref{eq:4.2}), where $\cV_{g,a}$ contains $K_a=\pm\sqrt{f_\mathrm{ang}(\varphi_a)}$.
The orbit of $\varphi_a$ moves back and forth between the branch points $[\varphi_\fb^{[a-]}, \varphi_\fb^{[a+]}]$ in (\ref{4eq:HEcurve_phi}) as in Figure \ref{fg:Fig01}.
Thus $\ee^{\ii \varphi_a}$ exists on the arc of the unit circle as in Figure \ref{fg:Fig01} so that $(\ee^{\ii \varphi_a},  K_a)\in H_\RR$ draws a loop as in Figure \ref{fg:Fig01}.
Then we find an orbit in $S^g H_\RR^\varphi$ as a solution of (\ref{eq:4.2}) since $\cV_a$ is regular for disjoint $\varphi_a$, and $[\varphi_\fb^{[a-]}, \varphi_\fb^{[a+]}]$ and $[\varphi_\fb^{[b-]}, \varphi_\fb^{[b+]}]$ are disjoint if $a\neq b$ in $[S^g \tH_\RR]^0$.
However, in this quadrature the sign of $K_a=\pm\sqrt{f_\mathrm{ang}(\varphi_a)}$ has to be chosen at every step, and the turning at the branch points has to be decided by a rule outside the differential equation.
}}
\end{remark}

\section{A novel quadrature: orbits in $S^g\hX$ and the FGMKdV equation}\label{ssec:orbit}

In this section, we present a novel quadrature, which regards the computation of the orbit as the problem of solving the coupled WBD equation (\ref{eq:WBaker}).
So far, the WBD equation has been solved as the orbit in $S^g\cA_X$ \cite{CNSNS24, Ma24b, Ma25b, Ma26}: an initial point is put on the arcs of $\cA_X$, each angle $\varphi_j$ is moved by the real increment given by (\ref{eq:4.2}), and $\psi_\rr$ and the plane curve $Z$ are obtained from the angles by (\ref{eq:psi}) and (\ref{eq:Z}) (Remark \ref{rmk:lift}).
This quadrature is the same as that in \cite{CNSNS24} for the KdV equation, and it is basically the same as the proof of Theorem 6.1 in \cite{Ma24b} and Theorem 4.12 in \cite{Ma25b}.
However, its lift to $S^g\tH_\RR$ requires the turning at the branch points.
In this paper, we regard the orbit directly as that in $S^g\tH_\RR$, i.e., as that of $(\varphi_j,K_j)$, and give a numerical method to obtain it as the solution of a system of ordinary differential equations in a higher-dimensional space.
It needs no turning at the branch points, enables the precise numerical evaluation by the Runge-Kutta method (Subsection \ref{ssec:hp}), and gives the natural treatment of the meeting (collision) problem, which is described in Section \ref{sec:th2}.

\subsection{Configurations of the points.}\label{ssec:config}

Before describing the novel quadrature, we arrange the configurations of the points, including the initial configurations.

The behavior of the orbit depends on the configuration of the points $(\varphi_j, K_j)$ on the arcs.

\smallskip
\noindent
(a) {\it{One point on each arc.}}
In \cite{Ma25b, Ma26}, the initial point is taken in $[S^g \tH_\RR]^0$, i.e., each $\varphi_j$ is put on a different arc $[\varphi_\fb^{[j-]}, \varphi_\fb^{[j+]}]$.
Then $\varphi_j(s)$ moves back and forth on its arc between the branch points, and $(\ee^{\ii\varphi_j},K_j)$ draws a loop on $H_\RR$.
Since the arcs are disjoint, two points never meet, $\cW_{j,g}$ in (\ref{eq:W}) is regular, and the orbit stays in $[S^g \tH_\RR]^0$ for all $s$ (Theorem \ref{4th:reality_gga}).
This is the case of the computations of genus five in Subsection \ref{sec:res1}.

\smallskip
\noindent
(b) {\it{Several points on the same arc.}}
In \cite{Ma24b} and \cite{M24a}, the curve is of genus three, and the three points are put on the same arc $[\varphi_\fb^{[1-]}, \varphi_\fb^{[1+]}]=[-\varphi_{\fb,1}^{++}, \varphi_{\fb,1}^{++}]$, i.e., the initial point is in $S^3[\varphi_\fb^{[1-]}, \varphi_\fb^{[1+]}]$ (\cite[Assumption 4.3]{Ma24b}).
Then two points $\varphi_a$ and $\varphi_b$ on the arc can meet, $\varphi_a(s_0)=\varphi_b(s_0)$, at which $\cW_{a,g}$ and $\cW_{b,g}$ in (\ref{eq:W}) diverge.
The behavior of the orbit at the meeting point was studied in \cite[Section 6.3]{Ma24b}; it is reconsidered in Section \ref{sec:th2}, where the possible types of the meeting are classified (Subsection \ref{ssec:meeting}).
This is the case of Subsection \ref{sec:res2}.

\subsection{The real matrix $\cW$: factorization of the WBD equation}\label{ssec:W}

Toward the high accuracy and the stability of the computation, we focus on (\ref{eq:Elas3.14}) in Lemma \ref{4lm:dudphig}.
We note that the right-hand side of the WBD equation (\ref{eq:4.2}) is written as the product of a part which is purely a function on $S^g\cA_X$ and $K_j$, which is a function on $S^gH_\RR$.
Thus we express it explicitly as such a product.

The increments are given by the columns of the real matrix $\cV$ in (\ref{eq:cV}).
We write them by the real matrix $\cW=(\cW_{j,k})$,
\begin{equation}
\cW_{j,k}:=\frac{\epsg\,\tcV_{j,k}}{\prod_{i\neq j}\sin(\varphi_j-\varphi_i)},\qquad\mbox{i.e.,}\qquad
\cV_{j,k}=\epsg K_j \cW_{j,k};
\label{eq:cW}
\end{equation}
since $\epsg^2=1$, (\ref{eq:Elas3.14}) and (\ref{eq:4.2}) read
\begin{equation}
\frac{\partial\varphi_j}{\partial t_k}=2K_j\cW_{j,k},
\label{eq:dphidt}
\end{equation}
and the columns $k=g$, $g-1$ and $g-2$ give the flows in $s:=t_{g\rr}$, $\ft:=t_{g-1\rr}$ and $t:=t_{g-2\rr}$ of Theorem \ref{th:4.2}.
For $g=3$ and $g=5$, they are given by
\begin{equation}
\cW_{j,g}=\frac{\cos\bigl(\sum_{i\neq j}\varphi_i\bigr)}{\prod_{i\neq j}\sin(\varphi_j-\varphi_i)},\qquad
\cW_{j,g-1}=-\frac{\sin\bigl(\sum_{i\neq j}\varphi_i\bigr)}{\prod_{i\neq j}\sin(\varphi_j-\varphi_i)},
\label{eq:W}
\end{equation}
and
\begin{equation}
\cW_{j,g-2}=
\begin{cases}
\displaystyle{-\frac{4\sin\varphi_a\sin\varphi_b}{\prod_{i\neq j}\sin(\varphi_j-\varphi_i)}},\quad
\{a,b\}=\{1,2,3\}\setminus\{j\} & (g=3),\\[4mm]
\displaystyle{\frac{4\bigl(\cos(\sum_{i\neq j}\varphi_i)-\prod_{i\neq j}\cos\varphi_i
+5\prod_{i\neq j}\sin\varphi_i\bigr)}{\prod_{i\neq j}\sin(\varphi_j-\varphi_i)}} & (g=5)
\end{cases}
\label{eq:Wgm2}
\end{equation}
(Appendix \ref{app:proofs}).
Then (\ref{eq:4.2}) in Theorem \ref{th:4.2} is written as
\begin{equation}
d\varphi_j=2K_j\bigl(\cW_{j,g-2}\,dt+\cW_{j,g-1}\,d\ft+\cW_{j,g}\,ds\bigr),\qquad (j=1,\ldots,g),
\label{eq:dphiW}
\end{equation}
with $\cW_{j,k}$ in (\ref{eq:W}) and (\ref{eq:Wgm2}).

Here $\cW_{j,k}$ does not contain $K_j$; it is a meromorphic function of $\varphi_1,\ldots,\varphi_g$, i.e., a function on $S^g\cA_X$, whereas (\ref{eq:dphidt}) is regarded as a differential equation on $S^gH_\RR$ through the factor $K_j$.

\subsection{The $(\varphi, K)$ form as the coupled WBD equation.}\label{ssec:phiK}

In this paper, we compute the orbit of $(\varphi, K)$ directly rather than the orbit of $\varphi$; in the computation of \cite{CNSNS24}, we treated $K$ as an auxiliary quantity.
As in \cite[Lemma 2.2]{Ma26} and \cite{D}, the WBD equation is written as follows (the proof is given in Appendix \ref{app:proofs}).

\begin{lemma}\label{lm:WBaker}
For $g=3$ and $5$, the $s$-flow of (\ref{eq:4.2}) $(dt=d\ft=0)$ is given by
\begin{equation}
\frac{\partial\varphi_j}{\partial s}=2K_j\cW_{j,g},\qquad \frac{\partial K_j}{\partial s}=f_\mathrm{ang}'(\varphi_j)
\cW_{j,g},\qquad (j=1,2,\ldots,g),
\label{eq:WBaker}
\end{equation}
where $\cW_{j,g}$ is given in (\ref{eq:W}) and
$$
f_\mathrm{ang}'(\varphi):=\frac{d}{d\varphi}f_\mathrm{ang}(\varphi).
$$
The same form holds for the $\ft$-flow $(dt=ds=0)$ and the $t$-flow $(d\ft=ds=0)$ with $\cW_{j,g}$ replaced by $\cW_{j,g-1}$ and $\cW_{j,g-2}$, respectively:
\begin{equation}
\frac{\partial\varphi_j}{\partial\ft}=2K_j\cW_{j,g-1},\quad \frac{\partial K_j}{\partial\ft}=f_\mathrm{ang}'(\varphi_j)\cW_{j,g-1},\qquad
\frac{\partial\varphi_j}{\partial t}=2K_j\cW_{j,g-2},\quad \frac{\partial K_j}{\partial t}=f_\mathrm{ang}'(\varphi_j)\cW_{j,g-2}.
\label{eq:WBaker_tf}
\end{equation}
\end{lemma}

We call (\ref{eq:WBaker}) the coupled WBD (CWBD) equation, and (\ref{eq:WBaker_tf}) the coupled WBD hierarchy.
The CWBD equation (\ref{eq:WBaker}) is the basic equation of the novel quadrature in this paper.
By solving the CWBD equation instead of the WBD equation (\ref{eq:4.2}), the high accuracy and the stability of the computation are achieved.

\begin{remark}\label{rmk:phiK}
{\rm{
In (\ref{eq:WBaker}) neither the square root $\sqrt{f_\mathrm{ang}(\varphi_j)}$ nor its sign appears, and $\cW_{j,g}$ is real for real $\varphi_i$.
At a branch point $K_j$ passes through zero and changes its sign, and $\varphi_j$ turns back automatically: no rule for the turning is needed.
The relation $K_j^2=f_\mathrm{ang}(\varphi_j)$ is a first integral, and its deviation $\delta_K(s):=\max_j|K_j^2-f_\mathrm{ang}(\varphi_j)|$ at each $s$ along the computed orbit shows whether the orbit stays on $\hX$; it does not measure the accuracy along the orbit (Subsection \ref{ssec:accuracy}).
}}
\end{remark}

In Remark \ref{rmk:lift}, the orbit in Theorem \ref{4th:reality_gga} is obtained as the lift of the orbit in $S^g\cA_X^\varphi$, which requires the turning at the branch points.
By Lemma \ref{lm:WBaker}, the orbit of the points $(\ee^{\ii\varphi_j},K_j)$ of $S^gH_\RR$ is computed directly as the solution of the CWBD equation and the CWBD hierarchy, and no turning is needed (Remark \ref{rmk:phiK}).
The correspondence between the CWBD equation and the FGMKdV equation is stated as follows.

\begin{theorem}\label{th:W}
Let $g=3$ or $5$, and let $\gamma_0=((\ee^{\ii\varphi_{a,0}},K_{a,0}))_{a=1,\ldots,g}\in[S^g \tH_\RR]^0$.
Then the following hold.
\begin{enumerate}
\item The CWBD equation (\ref{eq:WBaker}) in $s$ and the $t$-flow of the CWBD hierarchy (\ref{eq:WBaker_tf}) have the unique solution $(\varphi_a(t,s),K_a(t,s))_{a=1,\ldots,g}$ for all $(t,s)\in\RR^2$ with $(\varphi_a(0,0),K_a(0,0))=(\varphi_{a,0},K_{a,0})$, and
$$
\gamma(t,s):=((\ee^{\ii\varphi_a(t,s)},K_a(t,s)))_{a=1,\ldots,g}\in S^g\tH_\RR.
$$
\item $\psi_\rr(t,s):=2\sum_{a=1}^g\varphi_a(t,s)$ provides a global solution of the FGMKdV equation in Theorem \ref{th:4.2}.
\end{enumerate}
\end{theorem}

\begin{proof}
By Lemma \ref{lm:WBaker}, the orbit $\gamma(t,s)$ in Theorem \ref{4th:reality_gga} satisfies (\ref{eq:WBaker}) and (\ref{eq:WBaker_tf}) with $\gamma(0,0)=\gamma_0$.
On $[S^g \tH_\RR]^0$, the arcs are disjoint and $\prod_{i\neq j}\sin(\varphi_j-\varphi_i)\neq0$, and thus the right-hand sides are real analytic in $(\varphi_a,K_a)$; the solution of the initial value problem is unique \cite[Section 7.1]{SB80}, and it coincides with the orbit in Theorem \ref{4th:reality_gga}, which exists for all $(t,s)\in\RR^2$ and provides the global solution of the FGMKdV equation.
\end{proof}

Theorem \ref{th:W} shows that the global solution of the FGMKdV equation in Theorem \ref{4th:reality_gga} is obtained by solving the CWBD equation and hierarchy from the initial point $\gamma_0$, without the turning at the branch points.
The algorithm in Subsection \ref{ssec:hp} is based on this theorem.

\subsection{High-precision calculations: algorithm and program}\label{ssec:hp}\label{ssec:prog}

Adopting the $(\varphi,K)$ form (\ref{eq:WBaker}) of the WBD equation enables a variety of high-precision calculations.
The reason for this is, first, that it does not require the turning at the branch points, thereby eliminating the need for exception handling via if statements.
In other words, it has become possible to apply any calculation that computes the orbit $(\varphi_j,K_j)_{j=1,\ldots,g}$ as a system of ordinary differential equations with high precision.
In this paper, we use the Runge-Kutta method to demonstrate this.

We integrate (\ref{eq:WBaker}) together with $\partial\psi/\partial s=2\sum_j \partial\varphi_j/\partial s$ and $\partial Z/\partial s=\ee^{\ii\psi}$.
As noted in Remark \ref{rmk:phiK}, no rule for the turning at the branch points is needed.
We use the Runge-Kutta method \cite[Section 11.8]{QSS00} for (\ref{eq:WBaker}); in each step of length $\delta s$, $Z$ is obtained by the Gauss-Legendre quadrature \cite[Sections 10.2 and 10.4]{QSS00} of $\ee^{\ii\psi}$, where $\psi$ is given by the cubic Hermite interpolation \cite[Section 8.4]{QSS00} of $\psi$ and $\partial\psi/\partial s$ at the two ends of the step (RKGL).

\subsection{Closed curves}\label{ssec:closed}

A curve of length $\ell$ closes when $Z(\ell)=Z(0)$ and $\psi(\ell)-\psi(0)=2\pi n$ ($n$ the rotation number; $n=0$ for figure-eight type).
Since $\psi$ and $Z$ are integrated together with $(\varphi_j,K_j)$, these conditions are solved by least squares \cite[Chapter 10]{NW06} in the moduli $k_i$, the initial angles and $\ell$.
We solve them by a shooting method \cite[Section 7.3]{SB80}, i.e., the Gauss-Newton iteration \cite[Section 10.3]{NW06} with the Jacobian approximated by finite differences \cite[Section 8.1]{NW06}, in which the program of this section is run for each trial set of the parameters; it is handled by a script (see the supplementary material).
Higher conditions (continuity of the curvature and its derivatives) and the periodicity of the state can be added.

\subsection{Numerical results I: closed curves without meeting points}\label{sec:res1}

In this subsection, we show the numerical results of the program in Subsection \ref{ssec:prog} for Models A, B and C, whose parameters are listed in Table \ref{tb:models}.
Models A, B and C are closed curves of genus three and five without meeting points.
The initial point $(\varphi_{j,0},K_{j,0})$ is given at $s=0$, which is the start point of the closed part, and $K_{j,0}=\mathrm{sgn}\,K_{j,0}\sqrt{f_\mathrm{ang}(\varphi_{j,0})}$.
The values of the parameters in Table \ref{tb:models} are rounded; those used in the computations are given in the input data of the program.
As in \cite{Ma26}, we use $\psi_\ri^\circ:=\displaystyle{\int^s\partial_s\psi_\ri\,ds}$ to show the gauge field $\partial_s\psi_\ri=\partial_\ft\psi_\rr$, and the curve $C_Z:=\{Z(s)\ |\ s\in[0,\ell]\}\subset\RR^2=\CC$.

\begin{table}
\begin{center}
{\footnotesize
\begin{tabular}{c|ccc}
 & Model A & Model B & Model C \\ \hline
$g$ & 3 & 5 & 5 \\ \hline
$k_{1}$ & $1.5239097936056$ & $2.2635280784655$ & $2.2552600786794$ \\
$k_{2}$ & $1.4970952823854$ & $2.2567955759476$ & $2.2514144499376$ \\
$k_{3}$ & $1.0001702381490$ & $1.9403054746753$ & $1.9382762372466$ \\
$k_{4}$ & -- & $1.9394321815869$ & $1.9378433302094$ \\
$k_{5}$ & -- & $1.0000116455431$ & $1.0000399214022$ \\
\hline
$\varphi_{1,0}$ & $-1.0853586303418$ & $-1.5629762140794$ & $-1.5332332363188$ \\
$\varphi_{2,0}$ & $0.6368959201172$ & $-0.4590777012727$ & $-0.5415389131721$ \\
$\varphi_{3,0}$ & $1.5445069150253$ & $0.4570406582069$ & $-0.4567621919294$ \\
$\varphi_{4,0}$ & -- & $0.5412609372934$ & $0.4621481497044$ \\
$\varphi_{5,0}$ & -- & $1.2717529062517$ & $0.5424077729094$ \\
\hline
$\mathrm{sgn}\,K_{1,0}$ & $+$ & $+$ & $-$ \\
$\mathrm{sgn}\,K_{2,0}$ & $+$ & $-$ & $-$ \\
$\mathrm{sgn}\,K_{3,0}$ & $-$ & $+$ & $+$ \\
$\mathrm{sgn}\,K_{4,0}$ & -- & $-$ & $-$ \\
$\mathrm{sgn}\,K_{5,0}$ & -- & $+$ & $+$ \\
\hline
$\ell$ & $10.2352660092$ & $13.7994681578$ & $28.6141982135$ \\
$\delta s$ & $\ell/64000$ & $\ell/1024000$ & $\ell/1024000$ \\
\end{tabular}
}
\end{center}
\caption{Computational parameters of Models A, B and C: the moduli $k_i$, the initial point $(\varphi_{j,0},\mathrm{sgn}\,K_{j,0})$, the length $\ell$ of the closed curve, and the step $\delta s$ of the output.}\label{tb:models}
\end{table}

\begin{figure}[H]
\begin{center}
\begin{tabular}{cc}
\includegraphics[width=0.45\hsize]{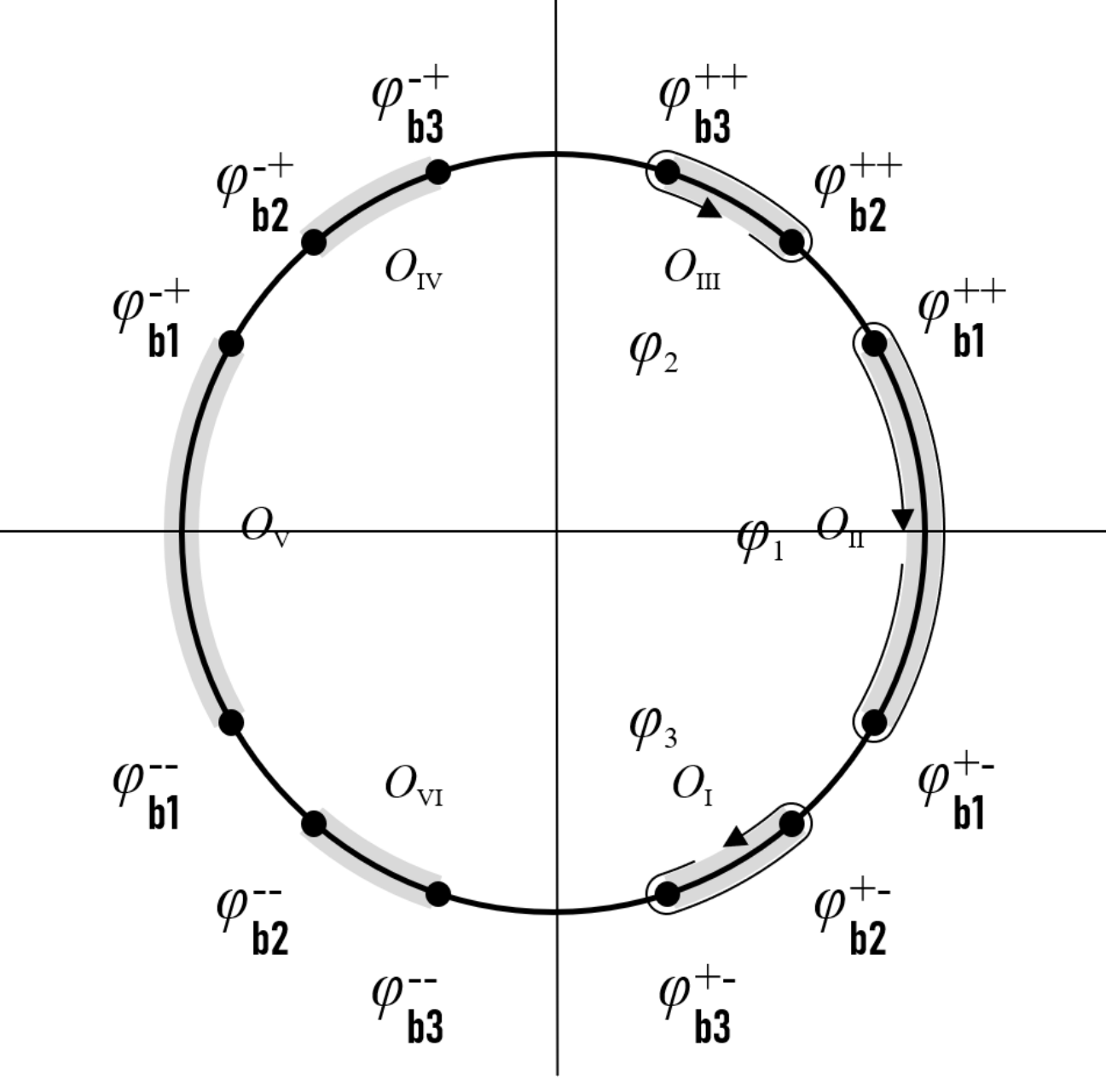} & \includegraphics[width=0.45\hsize]{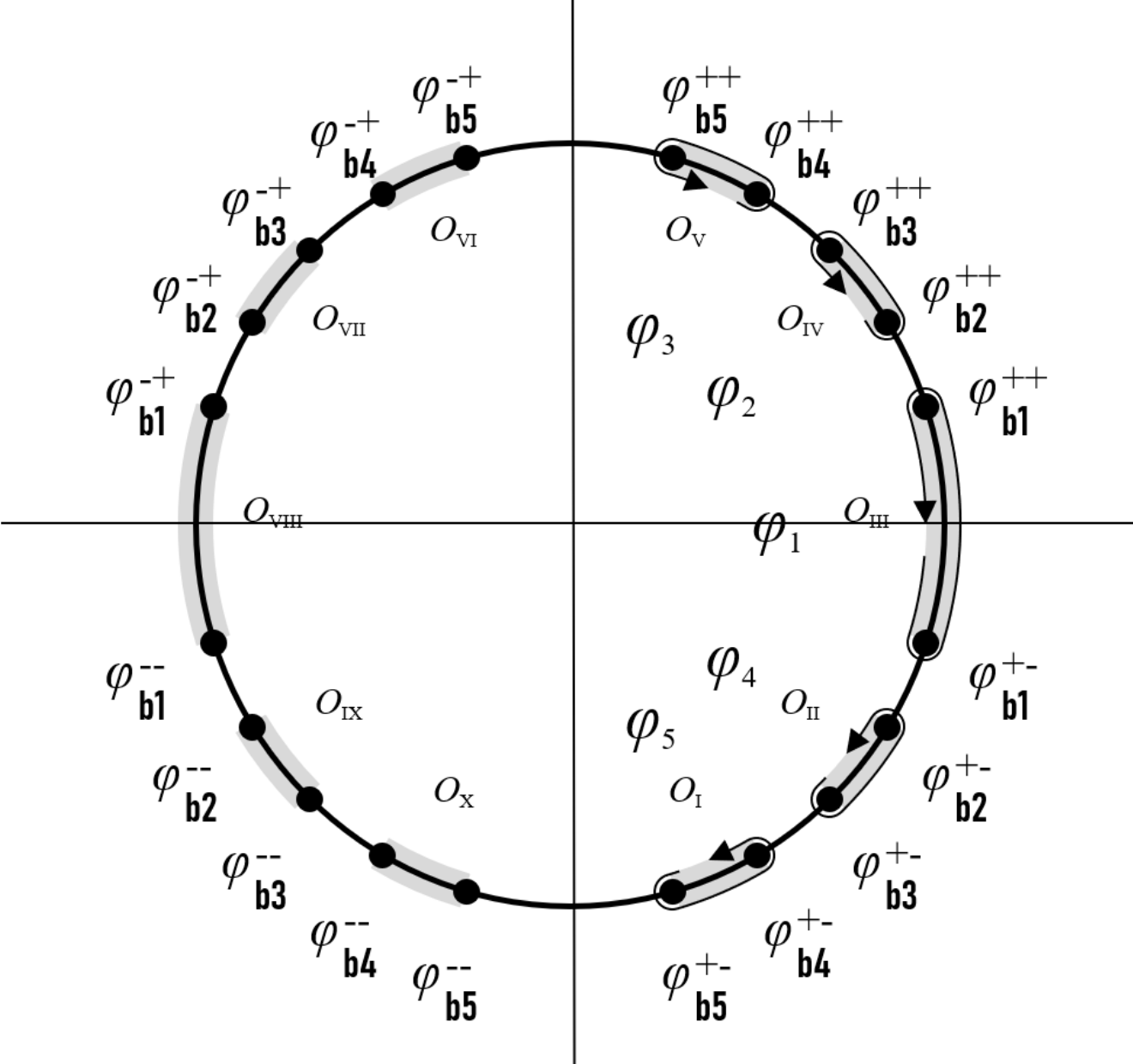}\\
(a) & (b)
\end{tabular}
\end{center}
\caption{Schematic configurations for $k_1>\cdots>k_g>1$: (a) $g=3$, (b) $g=5$. The gray arcs show the ovals $\cO_{\mathrm I},\cO_{\mathrm{II}},\ldots$ of $H_\RR$, and the closed curves with the arrows show the orbits $(\varphi_j,K_j)$ around the ovals; the positions are deformed for visibility.}\label{fg:conf}
\end{figure}

Figure \ref{fg:conf} illustrates the configuration (a) of Subsection \ref{ssec:config} schematically for $g=3$ and $g=5$.
The real part $H_\RR$ of $\hX$ consists of the ovals over the intervals of $\varphi$ where $f_\mathrm{ang}(\varphi)\ge0$, i.e., over the arcs of $\cA_X$; they are the connected components of the fixed points of the real structure $(\ee^{\ii\varphi},K)\mapsto(1/\overline{\ee^{\ii\varphi}},\overline{K})$ \cite{Vir08}.
We number the ovals as $\cO_{\mathrm I},\cO_{\mathrm{II}},\ldots$ in the increasing direction of $\varphi$ (modulo $2\pi$), where $\cO_{\mathrm I}$ is the oval over the interval containing $\varphi=-\pi/2$, or the first one after $\varphi=-\pi/2$ if $-\pi/2$ is in a gap.
For $k_1>k_2>\cdots>k_g>1$, there are $2g$ ovals, and the translation $\varphi\mapsto\varphi+\pi$ maps them to each other in pairs.
The initial point is put in $[S^g\tH_\RR]^0$, i.e., one point on each of the ovals $\cO_{\mathrm I},\ldots$ over the arcs of $\cA_X^\varphi$, and by Theorem \ref{4th:reality_gga} each orbit $(\varphi_j,K_j)$ stays on its own oval and goes around it as indicated by the arrows.
In Models A, B and C, $\varphi_j$ is on the $j$-th oval ($\cO_{\mathrm I}$, $\cO_{\mathrm{II}}$, $\ldots$ for $j=1,2,\ldots$); the intervals of the ovals are indicated on the right of Figures \ref{fg:modelA}, \ref{fg:modelB} and \ref{fg:modelC} (d) and at the top of (e).

\subsubsection{Model A: genus three}\label{ssec:modelA}

\begin{figure}[H]
\begin{center}
\begin{tabular}{cc}
\multicolumn{2}{c}{\includegraphics[width=0.45\hsize]{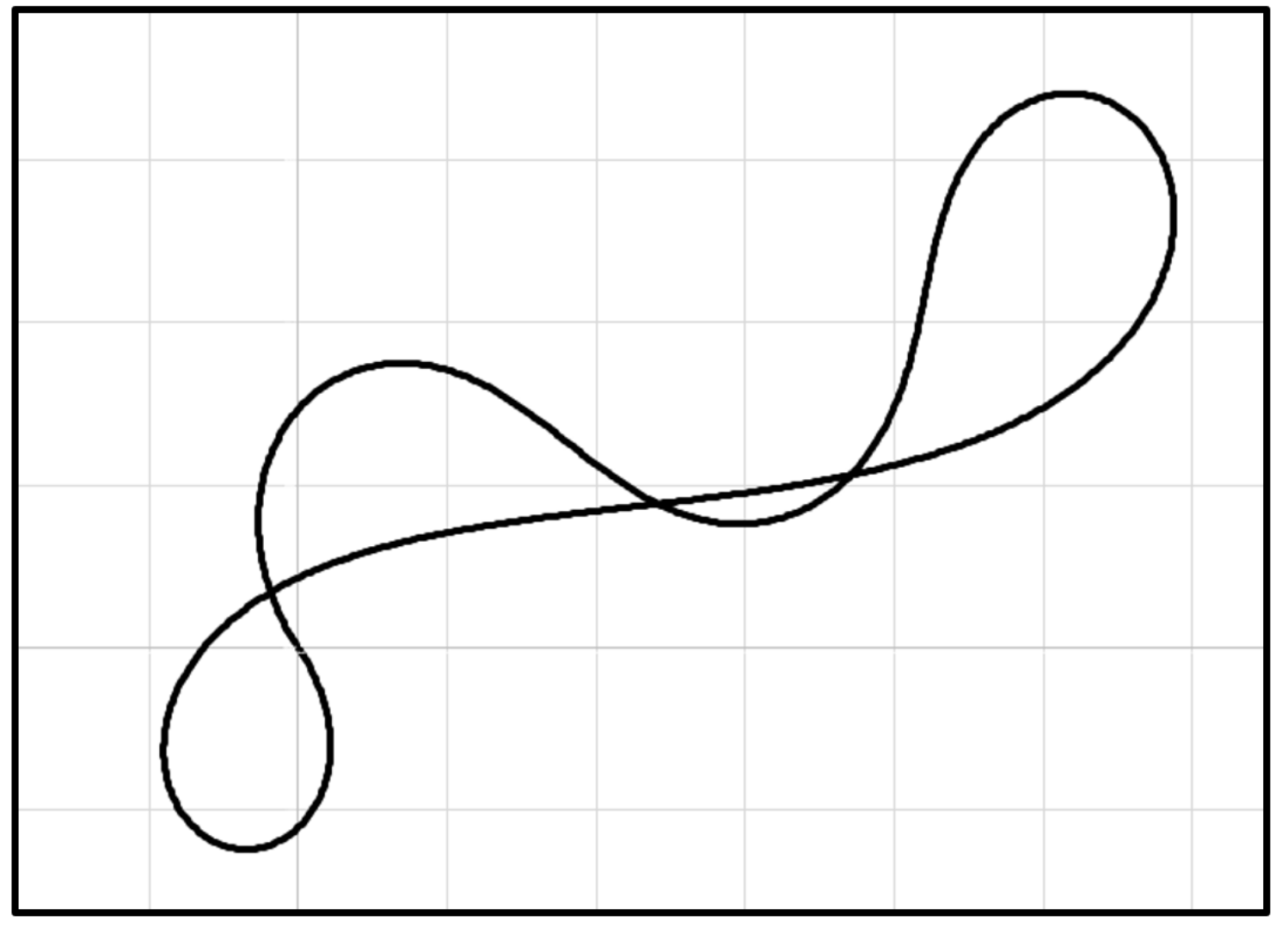}}\\
\multicolumn{2}{c}{(a)}\\[2mm]
\includegraphics[width=0.45\hsize]{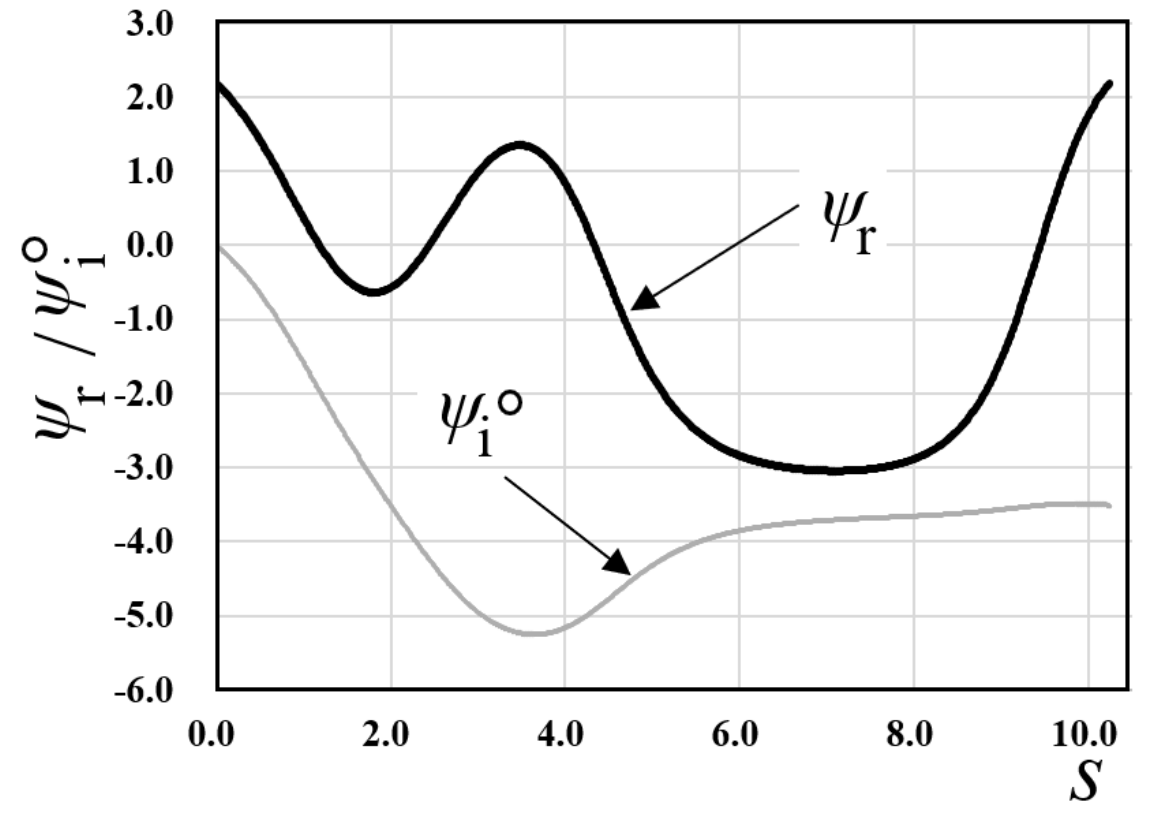} & \includegraphics[width=0.45\hsize]{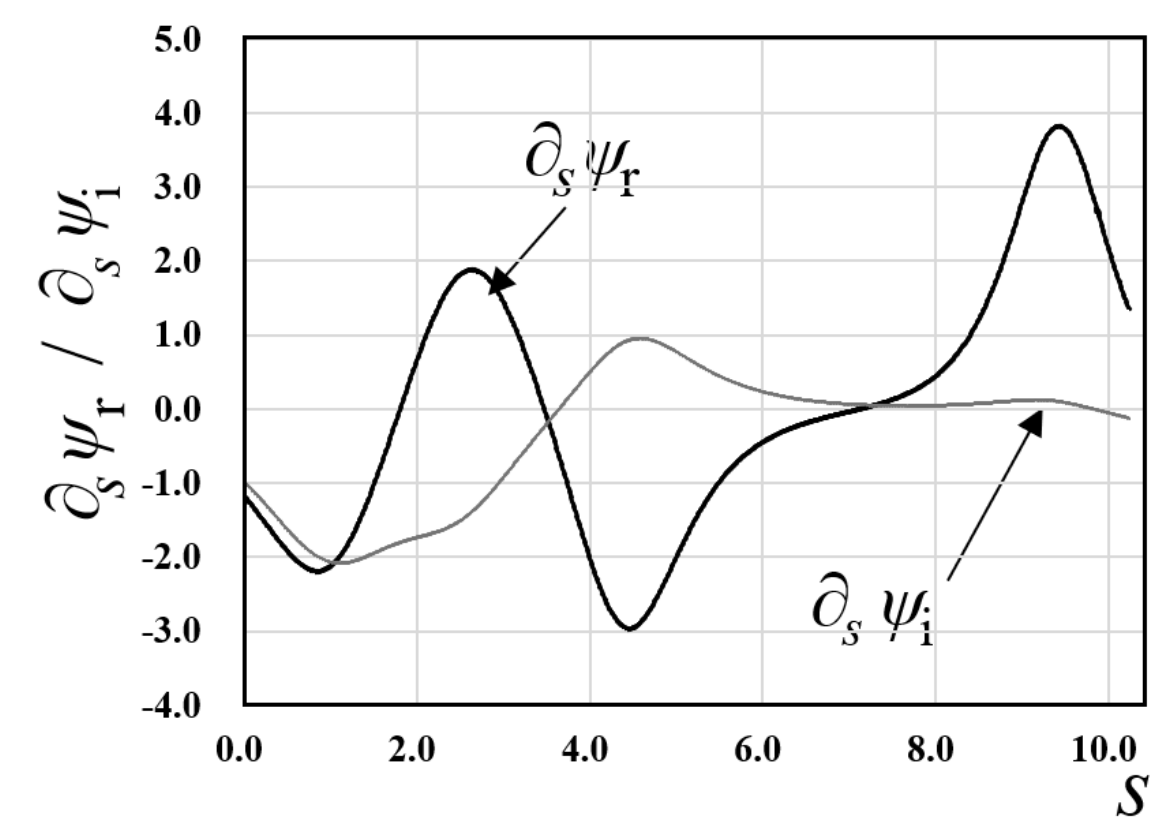}\\
(b) & (c)\\[2mm]
\includegraphics[width=0.45\hsize]{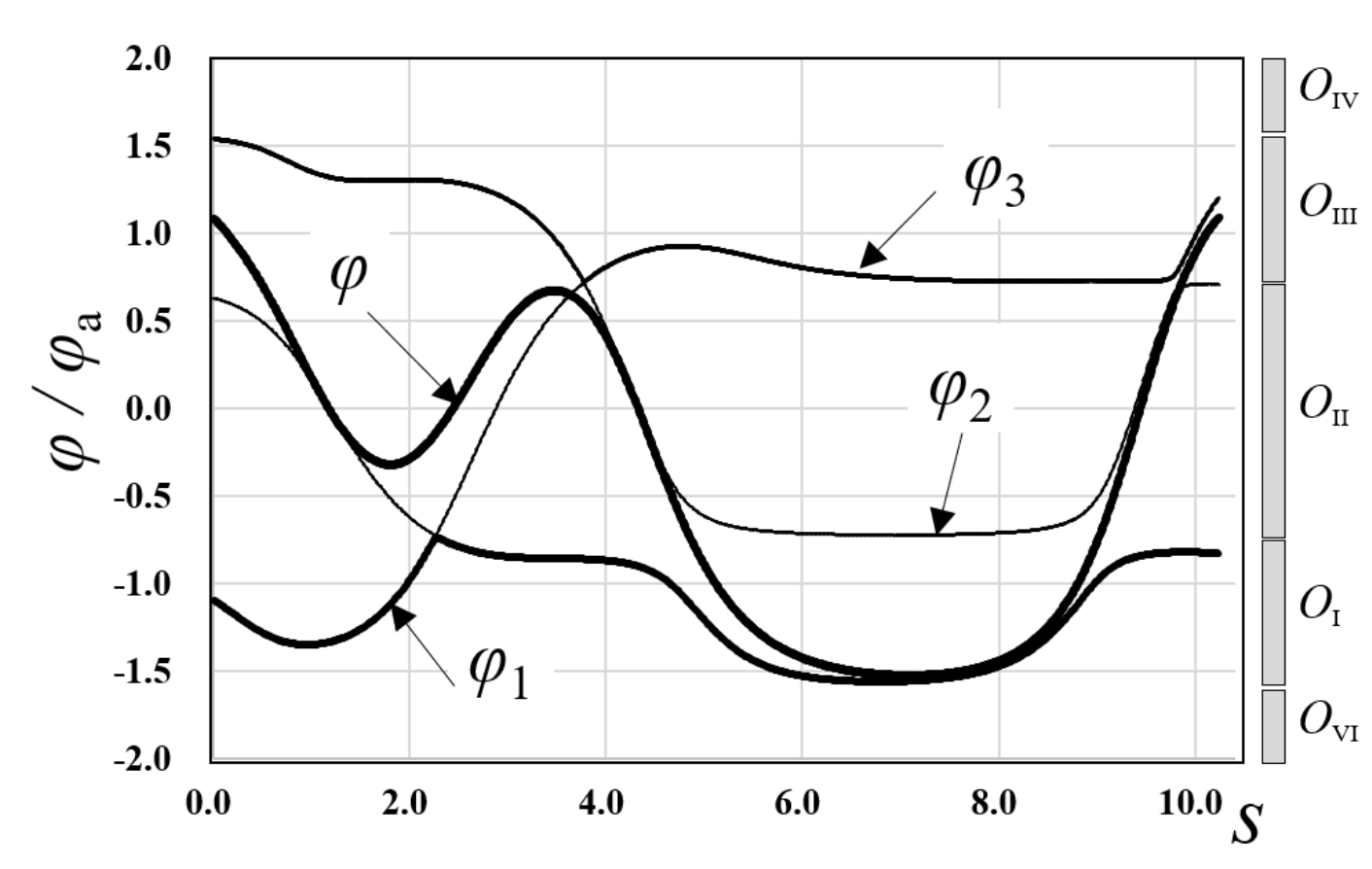} & \includegraphics[width=0.45\hsize]{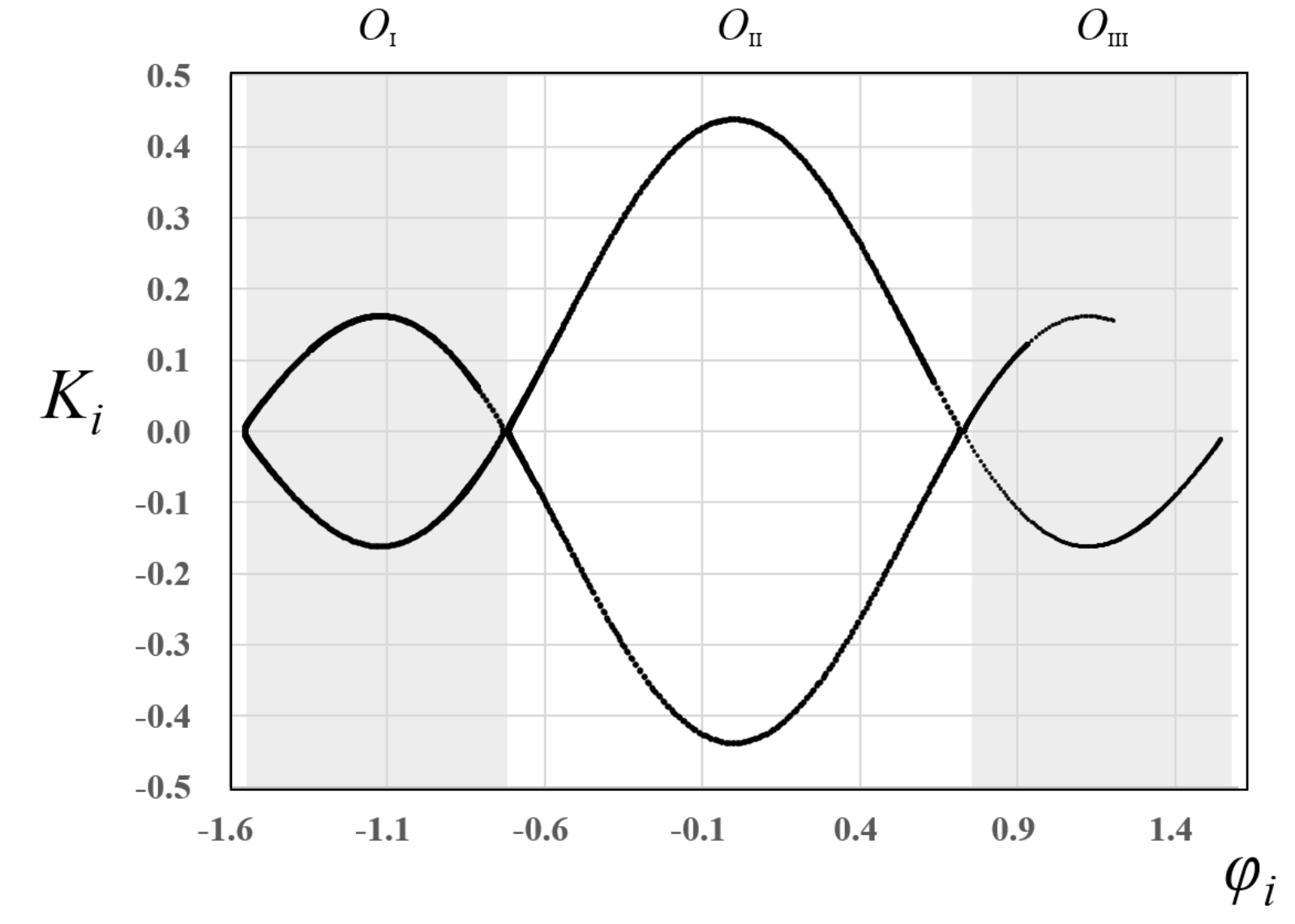}\\
(d) & (e)
\end{tabular}
\end{center}
\caption{Model A ($g=3$): (a) the curve $C_Z$, (b) $\psi_\rr$ and $\psi_\ri^\circ$, (c) $\partial_s\psi_\rr$ and $\partial_s\psi_\ri$, (d) $\psi_\rr/2$ and $\varphi_j$ $(j=1,2,3)$, (e) the orbits $(\varphi_j,K_j)$.}\label{fg:modelA}
\end{figure}

As listed in Table \ref{tb:models}, 
Model A is a closed curve of genus three with $k_1>k_2>k_3>1$, and each point $\varphi_j$ moves on its own arc as in Subsection \ref{ssec:config} (a).
Figure \ref{fg:modelA} (a) shows $C_Z$, (b) displays $\psi_\rr$ and $\psi_\ri^\circ$, and (c) shows $\partial_s\psi_\rr$ and $\partial_s\psi_\ri$.
Figure \ref{fg:modelA} (d) shows $\psi_\rr/2$ and $(\varphi_j)_{j=1,2,3}$, which display the contribution of each $\varphi_j$ to $\psi_\rr$, and (e) shows the orbits of $(\varphi_j,K_j)$ on the real part of $\hX$ in Figure \ref{fg:hX}.
In Figure \ref{fg:modelA} (d), each $\varphi_j$ stays in the interval of its own oval ($\cO_{\mathrm I}$, $\cO_{\mathrm{II}}$ and $\cO_{\mathrm{III}}$ for $j=1,2,3$) indicated on the right; when $\varphi_j$ reaches an end of the interval, i.e., a branch point, it turns back, and $K_j$ changes its sign there (Remark \ref{rmk:phiK}).

As shown in Figure \ref{fg:modelA} (a), a closed curve is obtained; its shape is similar to the figures in \cite{Ma25b}.
As shown in Figure \ref{fg:modelA} (c), $\partial_s\psi_\ri$ is not constant, i.e., the condition CIII is not satisfied, and thus $\psi_\rr$ is not a solution of the FMKdV equation; the deviation from CIII is also seen in Figure \ref{fg:modelA} (b).
At the same time, the local shapes of the curve in Figure \ref{fg:modelA} are similar to those known for Euler's elastica, which shows that the curve keeps the properties as a generalization of Euler's elastica.

On the other hand, the condition that $\partial_\ft^2\psi_\rr$ is constant in $s$, which comes from the cross term added in (\ref{eq:FGMKdV1r}), is not imposed in the present numerical computations.
Unfortunately, the condition CIII is not expected to be satisfied for low genus, and we regard that the condition on $\partial_\ft^2\psi_\rr$ should be considered after the problem of CIII is resolved.
Although CIII is not expected to be satisfied for low genus, from the viewpoint of a kind of generalization, we compare the shapes with those of DNA in Section \ref{sec:disc}.

Further, Figure \ref{fg:modelA} (e) shows that the orbit covers $H_\RR$ almost uniformly.
In Figure \ref{fg:modelA} (e), the ovals look connected at $\varphi\approx\pm0.72$, since $k_1\approx k_2$; however, the curve is not degenerate, the ovals are disjoint, and each orbit stays on its own oval, as illustrated in Figure \ref{fg:conf} (a).

For the closing conditions in Subsection \ref{ssec:closed}, let $\delta_\rG Z:=|Z(\ell)-Z(0)|$, $\delta_\rG\psi:=\psi(\ell)-\psi(0)-2\pi n$ with the rotation number $n$, and $\delta_\rG\partial_s\psi:=\partial_s\psi(\ell)-\partial_s\psi(0)$, and let $\delta_{\rG,K}:=\max_{s\in[0,\ell]}\delta_K(s)$ be the deviation of the first integral with $\delta_K(s)$ in Remark \ref{rmk:phiK}.
Here the subscript $\rG$ indicates the global quantities determined by the whole curve, in contrast to the local ones, such as the step $\delta s$, the increment $\delta\varphi_a$ in Remark \ref{rmk:lift} and $\delta_K(s)$.
We note that, for a closed curve, $n$ agrees with the (topological) index of the curve, $n=\Index(\partial_s Z)$ \cite{Mat07} \cite{BT82}.
For Model A with $\delta s=\ell/64000$, we have $\delta_\rG Z=1.57\times10^{-9}$, $\delta_\rG\psi=4.31\times10^{-10}$, $\delta_\rG\partial_s\psi=2.52$, $\Index(\partial_s Z)=0$ and $\delta_{\rG,K}=9.1\times10^{-15}$.

This means that the curve $C_Z$ is closed in the class $\cC^1$ in the numerical sense.

\subsubsection{Models B and C: genus five}\label{ssec:modelBC}

\begin{figure}[H]
\begin{center}
\begin{tabular}{cc}
\multicolumn{2}{c}{\includegraphics[width=0.45\hsize]{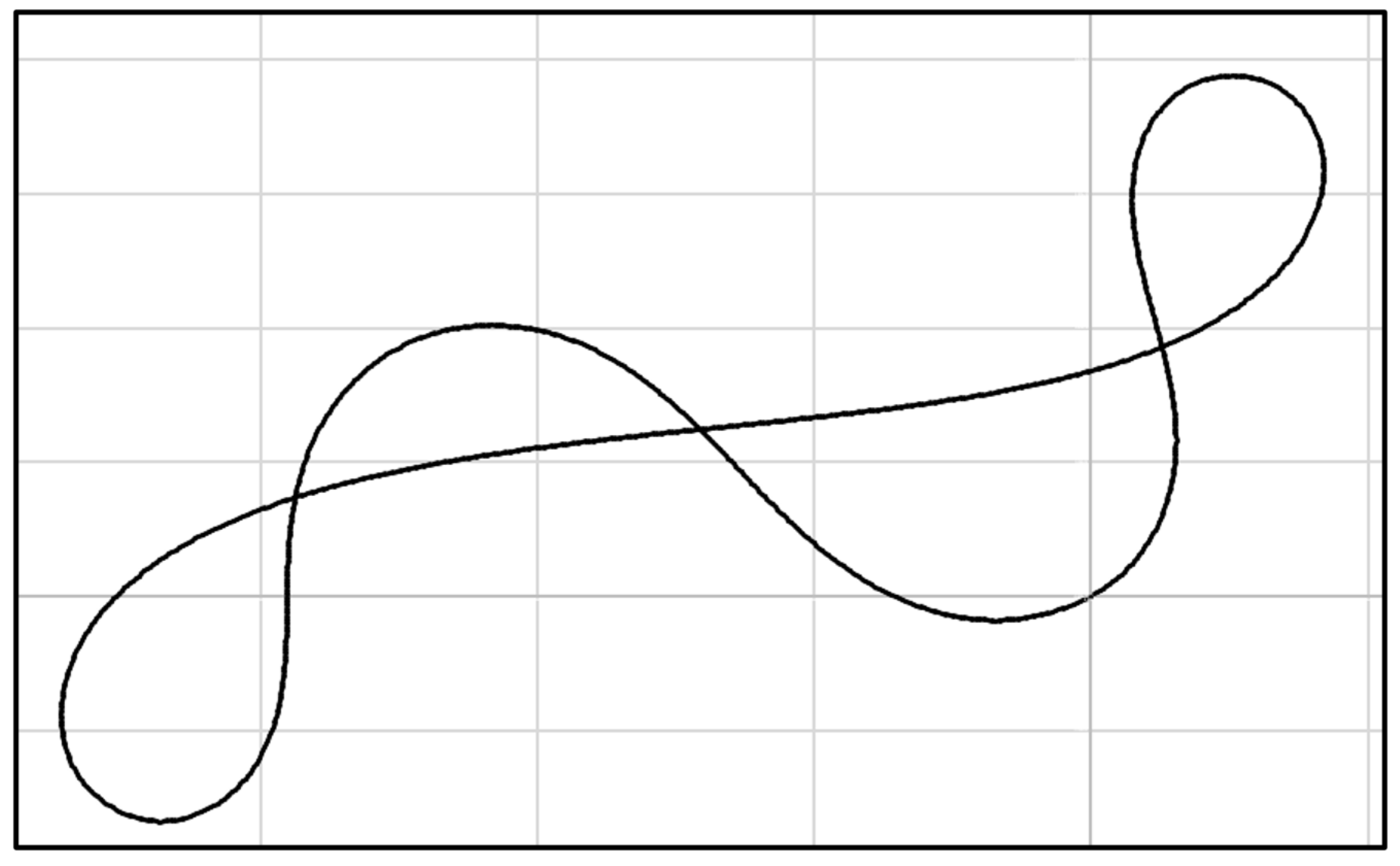}}\\
\multicolumn{2}{c}{(a)}\\[2mm]
\includegraphics[width=0.45\hsize]{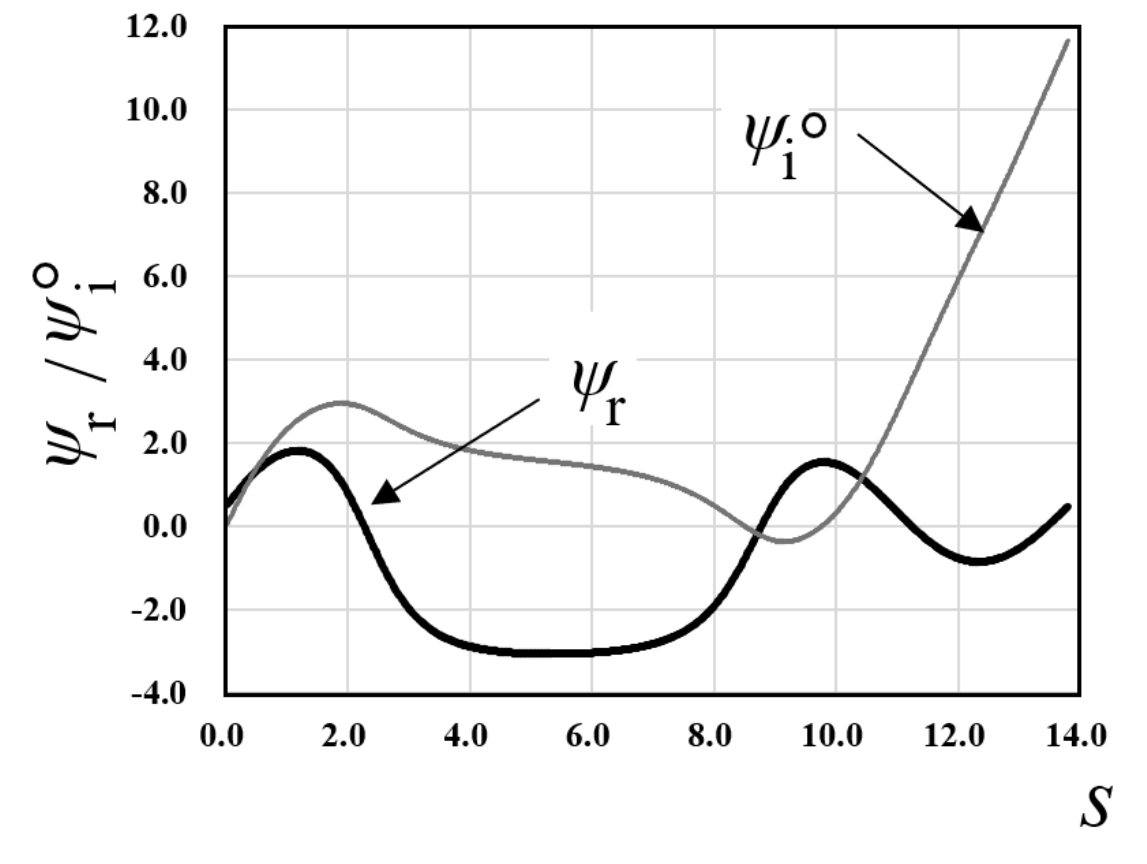} & \includegraphics[width=0.45\hsize]{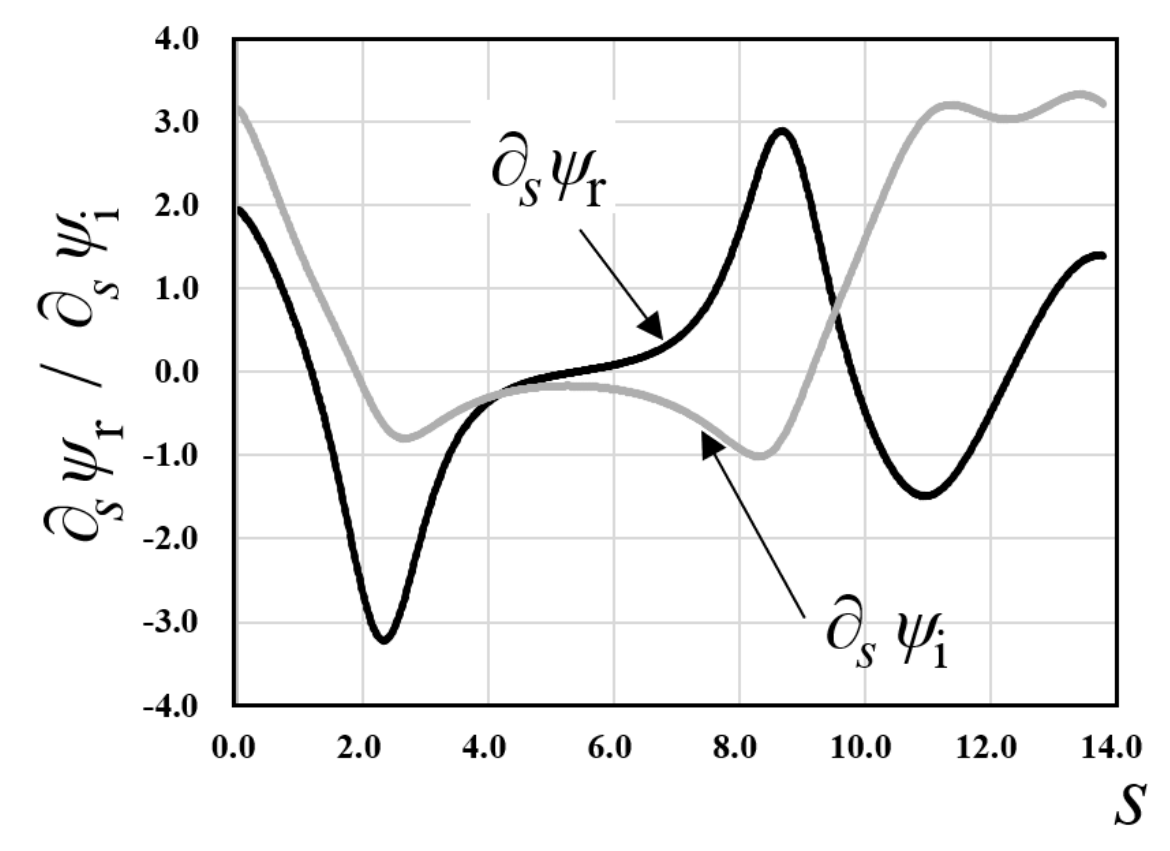}\\
(b) & (c)\\[2mm]
\includegraphics[width=0.45\hsize]{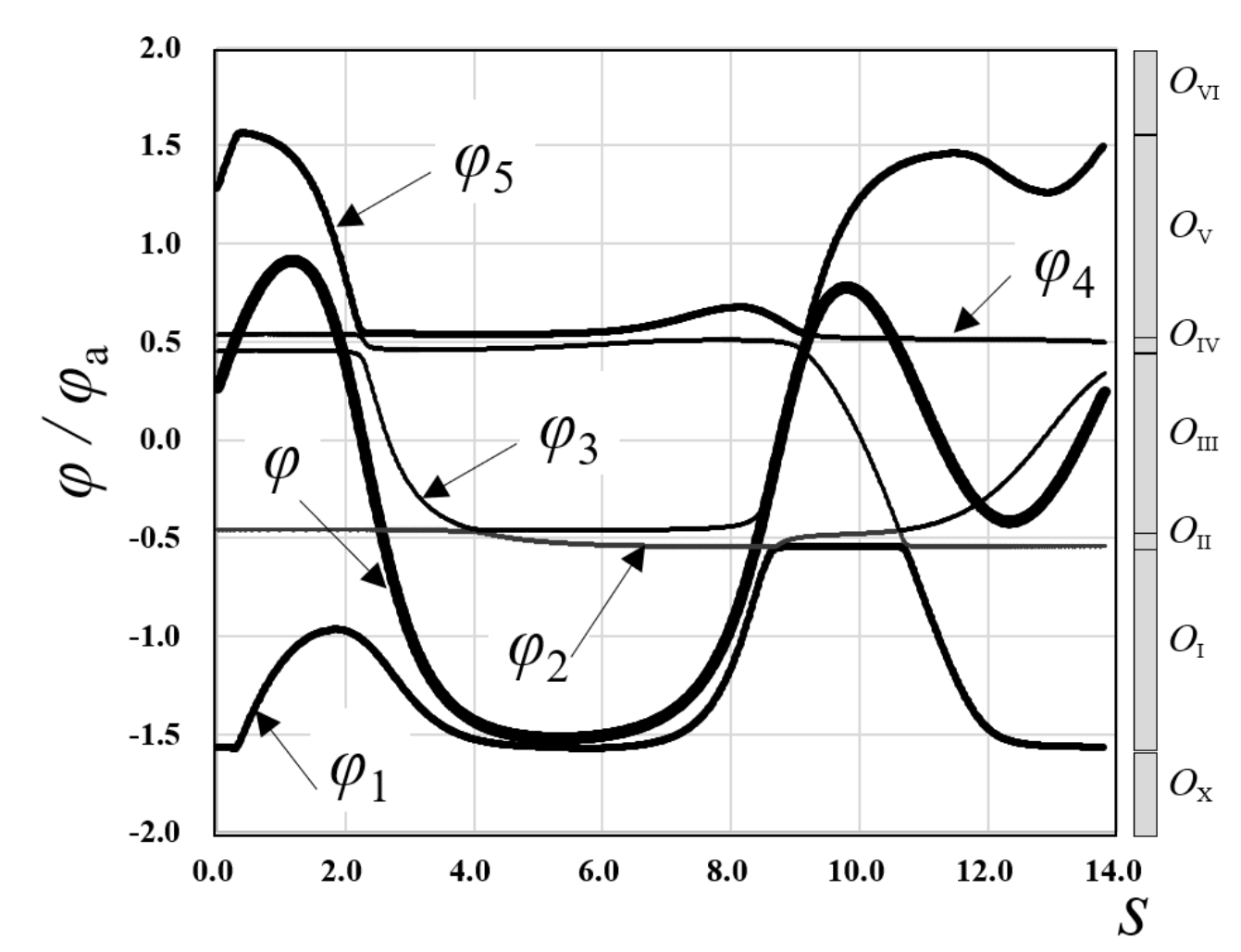} & \includegraphics[width=0.45\hsize]{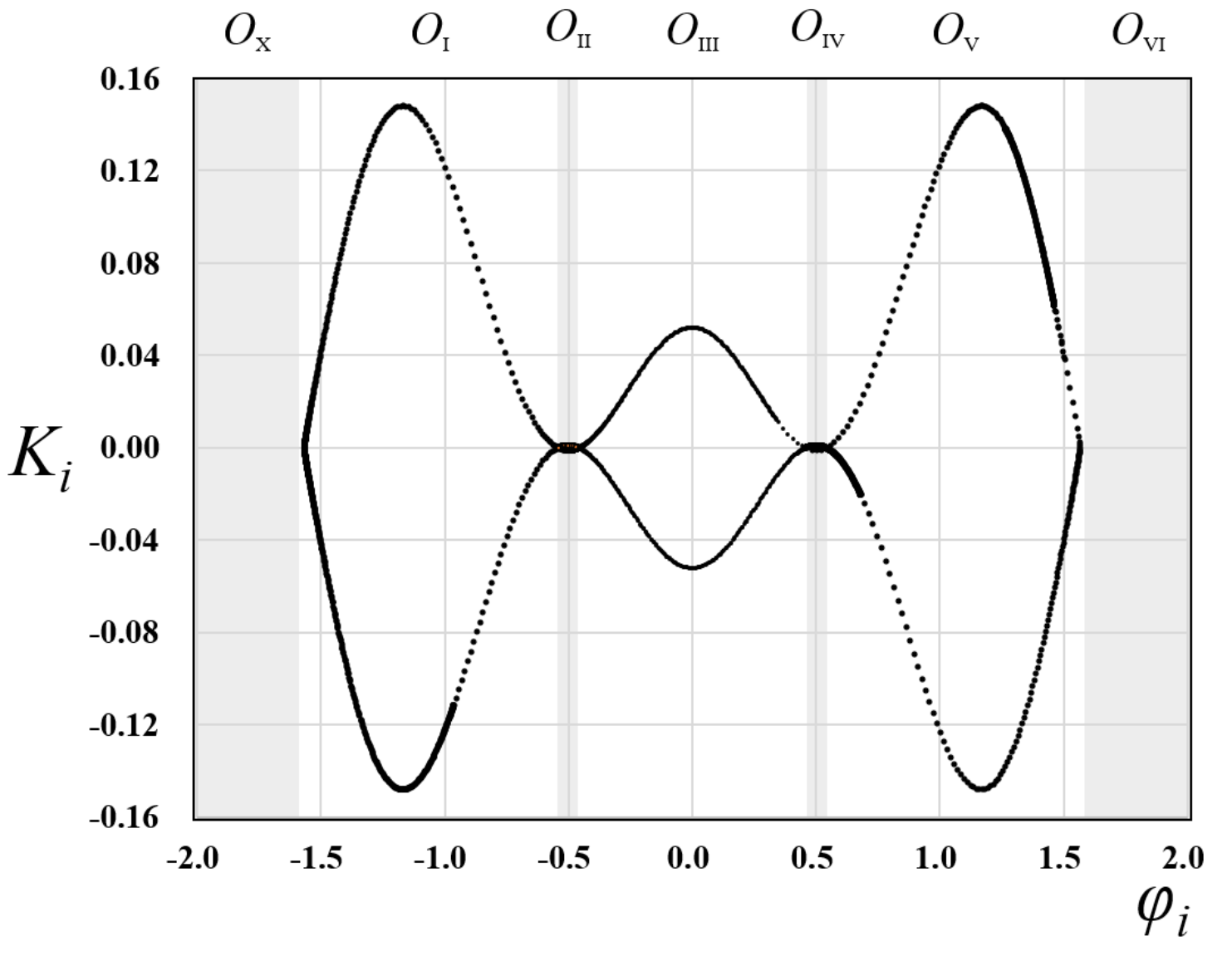}\\
(d) & (e)
\end{tabular}
\end{center}
\caption{Model B ($g=5$): (a) the curve $C_Z$, (b) $\psi_\rr$ and $\psi_\ri^\circ$, (c) $\partial_s\psi_\rr$ and $\partial_s\psi_\ri$, (d) $\psi_\rr/2$ and $\varphi_j$ $(j=1,\ldots,5)$, (e) the orbits $(\varphi_j,K_j)$.}\label{fg:modelB}
\end{figure}

\begin{figure}[H]
\begin{center}
\begin{tabular}{cc}
\multicolumn{2}{c}{\includegraphics[width=0.45\hsize]{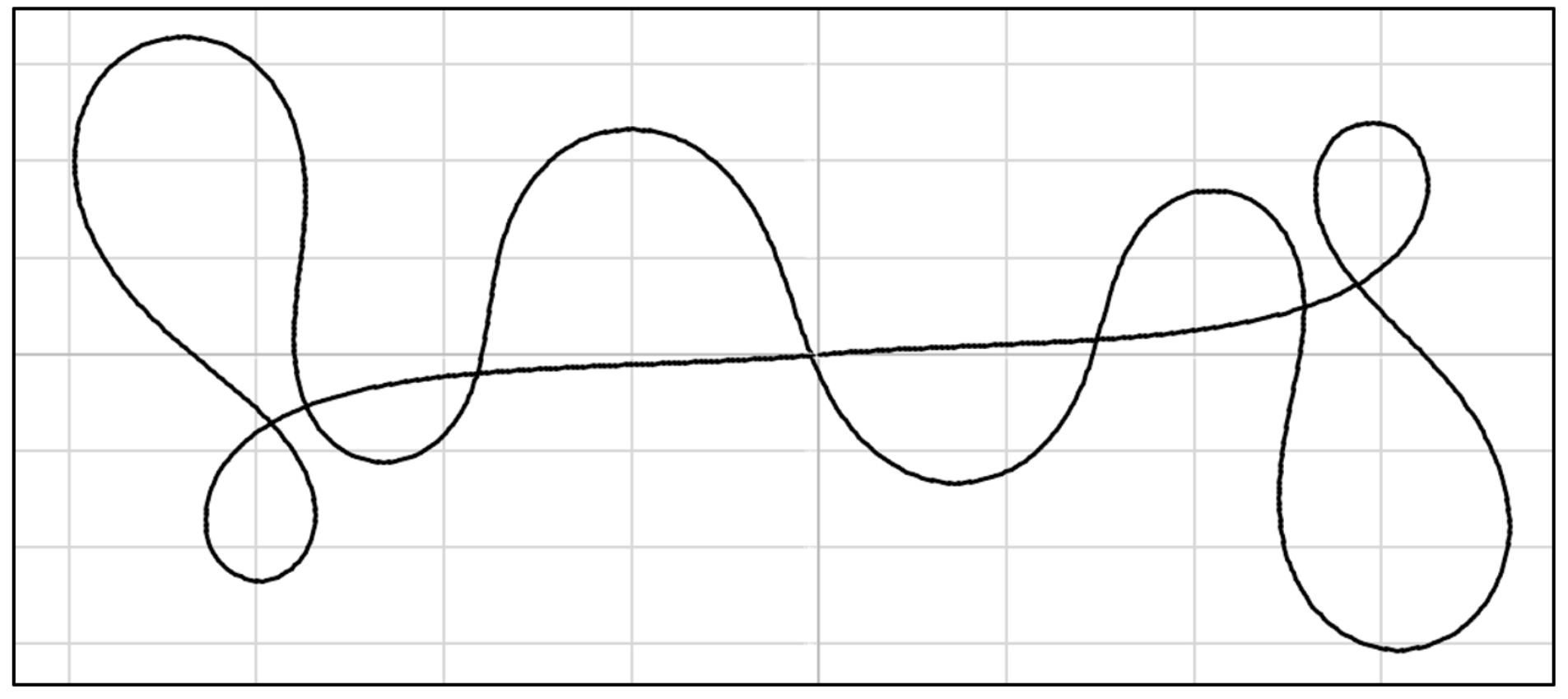}}\\
\multicolumn{2}{c}{(a)}\\[2mm]
\includegraphics[width=0.45\hsize]{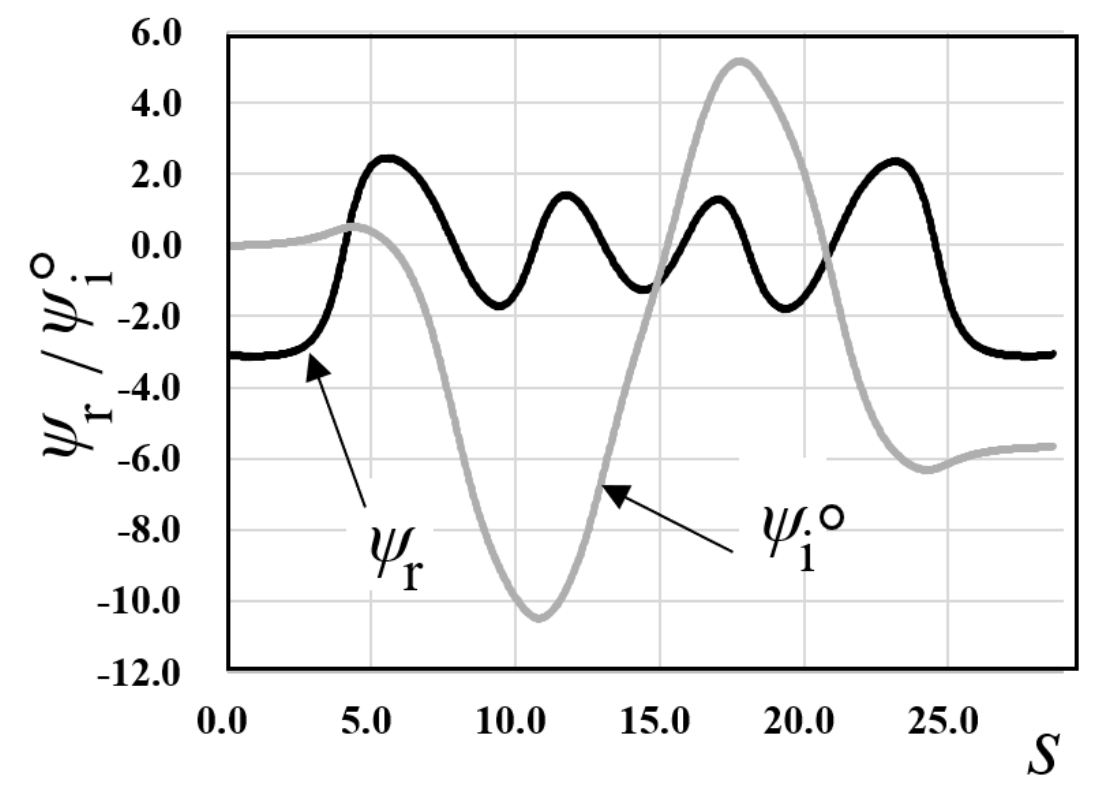} & \includegraphics[width=0.45\hsize]{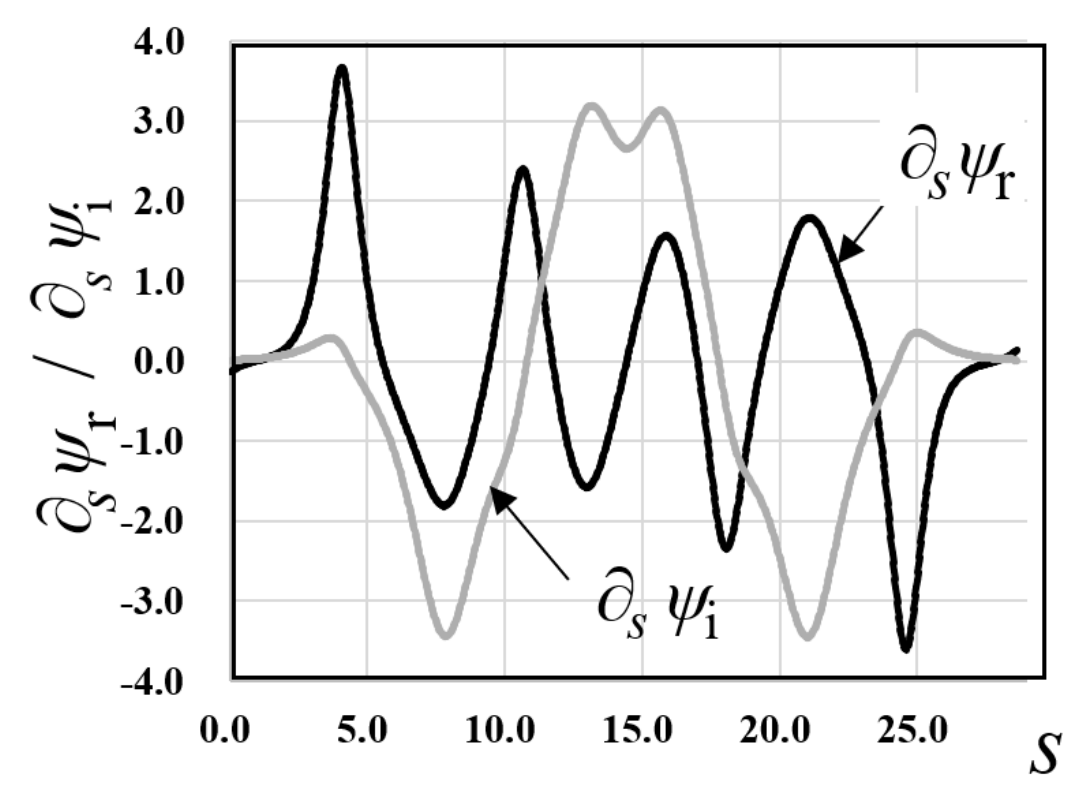}\\
(b) & (c)\\[2mm]
\includegraphics[width=0.45\hsize]{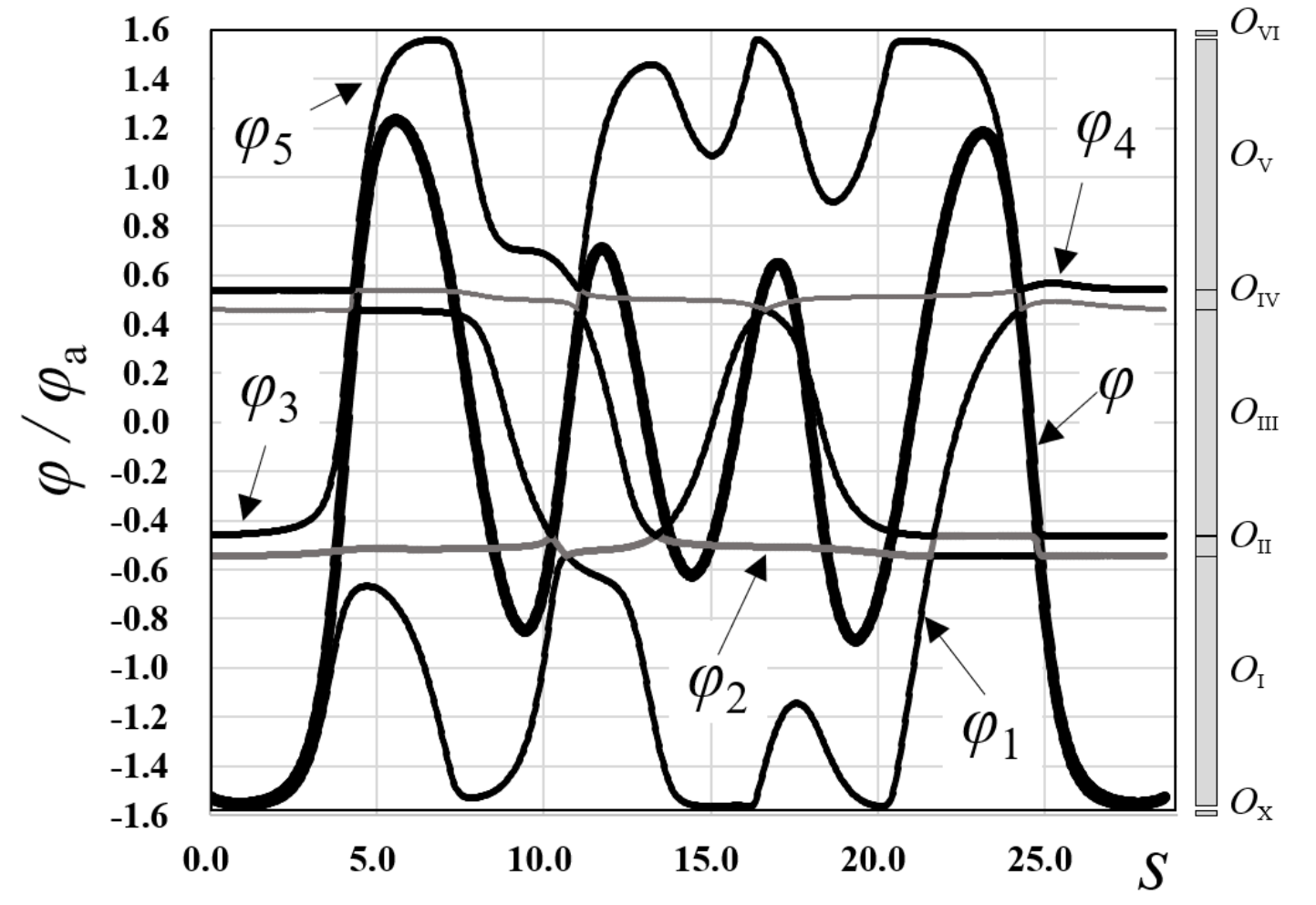} & \includegraphics[width=0.45\hsize]{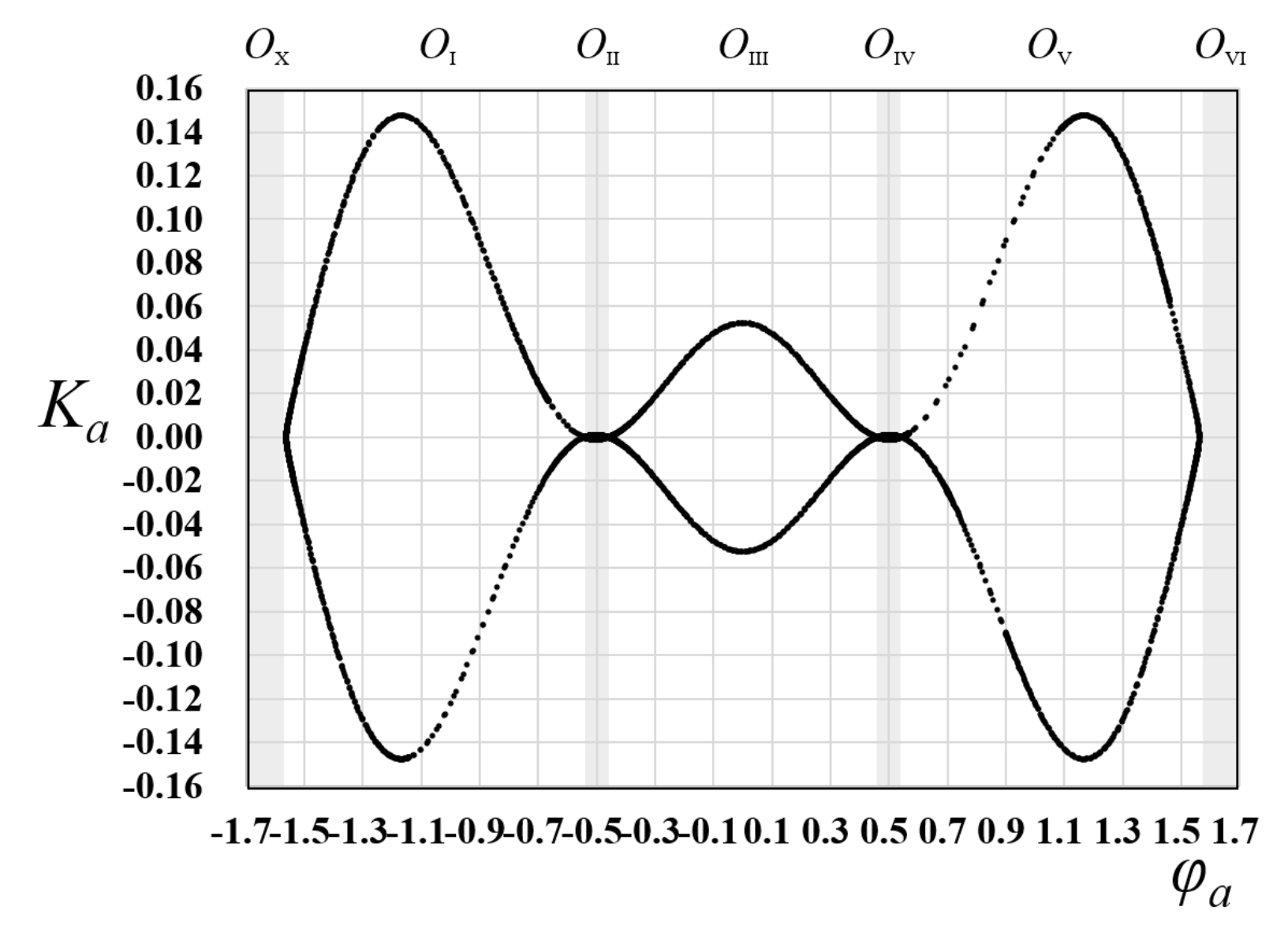}\\
(d) & (e)
\end{tabular}
\end{center}
\caption{Model C ($g=5$): (a) the curve $C_Z$, (b) $\psi_\rr$ and $\psi_\ri^\circ$, (c) $\partial_s\psi_\rr$ and $\partial_s\psi_\ri$, (d) $\psi_\rr/2$ and $\varphi_j$ $(j=1,\ldots,5)$, (e) the orbits $(\varphi_j,K_j)$.}\label{fg:modelC}
\end{figure}

As in Table \ref{tb:models}, Models B and C are closed curves of genus five with $k_1\approx k_2$, $k_3\approx k_4$ and $k_5\approx1$, and each point $\varphi_j$ moves on its own arc.
They are nearly degenerate curves, as mentioned in our previous report \cite{CNSNS24} for the KdV equation.
Figures \ref{fg:modelB} and \ref{fg:modelC} show the same quantities as Figure \ref{fg:modelA} for Models B and C.
With $\delta s=\ell/1024000$ ($n=0$), we have $\delta_\rG Z=2.66\times10^{-5}$, $\delta_\rG\psi=3.30\times10^{-6}$, $\delta_\rG\partial_s\psi=-5.54\times10^{-1}$ and $\delta_{\rG,K}=4.48\times10^{-15}$ for Model B, and $\delta_\rG Z=1.39\times10^{-4}$, $\delta_\rG\psi=-4.67\times10^{-7}$, $\delta_\rG\partial_s\psi=2.81\times10^{-1}$ and $\delta_{\rG,K}=4.47\times10^{-15}$ for Model C.

We may regard them numerically as closed curves of the class $\cC^1$.
In contrast to Model A of genus three, a complicated shape such as Model C is obtained.
As shown in Section \ref{sec:disc}, such complicated shapes are found for genus five, in contrast to genus three.

As shown in Figure \ref{fg:modelB} (a), a closed curve is obtained also for genus five; its shape is similar to the figures in \cite{Ma26}.
As for genus three, $\partial_s\psi_\ri$ is not constant as shown in Figure \ref{fg:modelB} (c), i.e., the condition CIII is not satisfied, and thus $\psi_\rr$ is not a solution of the FMKdV equation; the deviation from CIII is also seen in Figure \ref{fg:modelB} (b).
As mentioned for genus three, the condition CIII is not expected to be satisfied for low genus.
The curve keeps the properties as a generalization of Euler's elastica.
Further, Figure \ref{fg:modelB} (e) shows that the orbit covers $H_\RR$ almost uniformly.
As for Model A, in Figure \ref{fg:modelB} (d), each $\varphi_j$ stays in the interval of its own oval ($\cO_{\mathrm I},\ldots,\cO_{\mathrm V}$ for $j=1,\ldots,5$), and turns back at the branch points at its ends, where $K_j$ changes its sign.
In Figure \ref{fg:modelB} (e), the ovals look connected at $\varphi\approx\pm0.46$ and $\pm0.54$, since $k_1\approx k_2$ and $k_3\approx k_4$; however, the curve is not degenerate, the ovals are disjoint, and each orbit stays on its own oval, as illustrated in Figure \ref{fg:conf} (b).

For genus five, a closed curve with more crossings is obtained as shown in Figure \ref{fg:modelC} (a).
Also in this case, $\partial_s\psi_\ri$ is not constant, i.e., the condition CIII is not satisfied, and $\psi_\rr$ is not a solution of the FMKdV equation; the deviation from CIII is also seen in Figure \ref{fg:modelC} (b).
Although the curve in Figure \ref{fg:modelC} (a) is complicated, it keeps the properties as a generalization of Euler's elastica.
Further, Figure \ref{fg:modelC} (e) shows that the orbit covers $H_\RR$ almost uniformly.
The same holds for Model C as for Models A and B: in Figure \ref{fg:modelC} (d), each $\varphi_j$ stays in the interval of its own oval ($\cO_{\mathrm I},\ldots,\cO_{\mathrm V}$ for $j=1,\ldots,5$) and turns back at the branch points at its ends; in Figure \ref{fg:modelC} (e), the ovals look connected at $\varphi\approx\pm0.46$ and $\pm0.54$, but they are disjoint, and each orbit stays on its own oval (Figure \ref{fg:conf} (b)).

\subsubsection{Accuracy}\label{ssec:accuracy}

Here we discuss the accuracy of the program by using $\delta_\rG Z$ as an indicator, and we regard $\delta_\rG Z$ as a function of the step $\delta s$ of the $s$-flow.

Since no reference solution is available, we adopt the closure $\delta_\rG Z$ as an indicator of the accuracy.

\begin{figure}[H]
\begin{center}
\includegraphics[width=0.55\hsize]{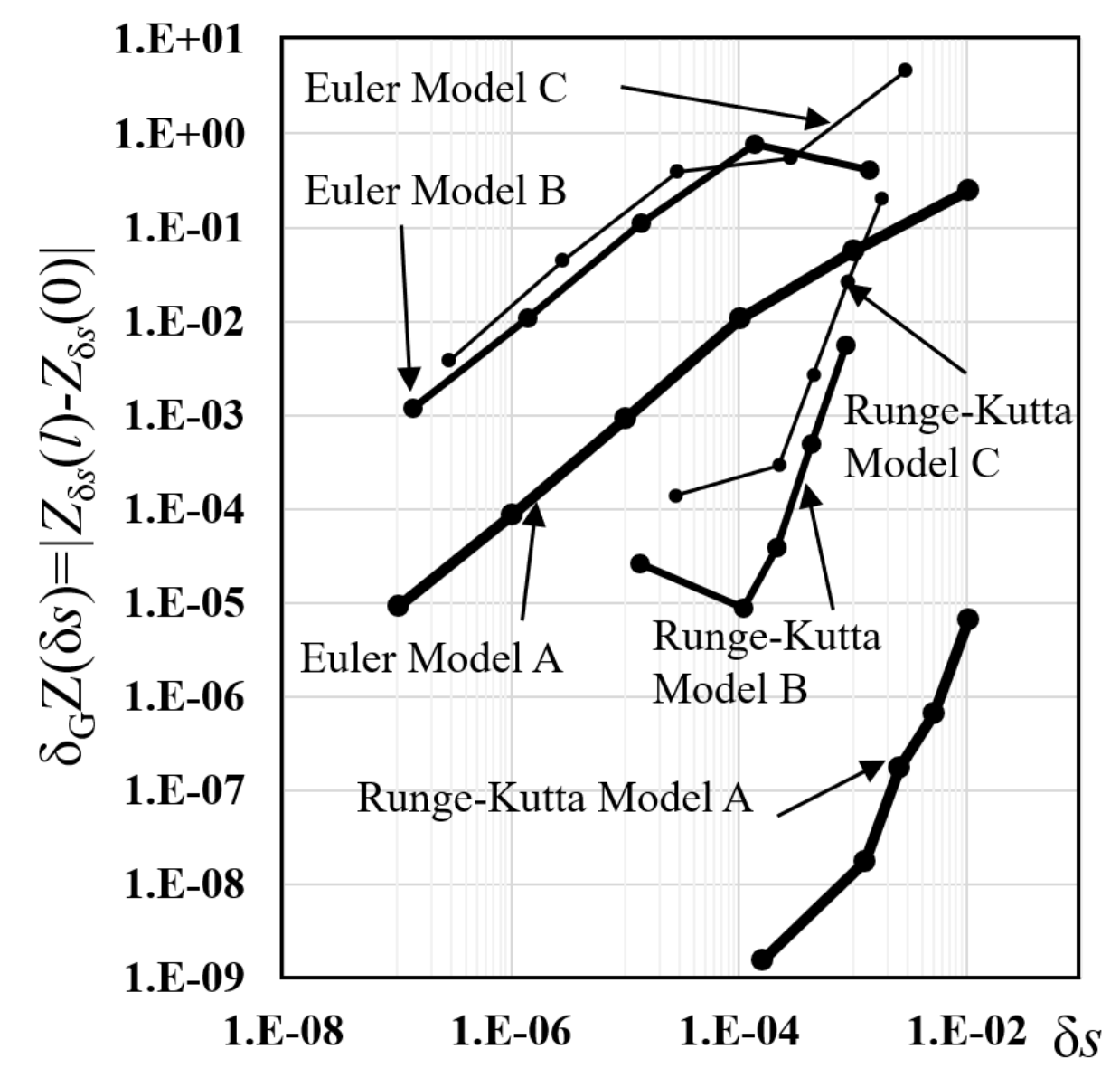}
\end{center}
\caption{The closure $\delta_\rG Z$ against the step $\delta s$ for Models A, B and C: RKGL and the Euler-type quadrature.}\label{fg:precision}
\end{figure}

For Models A, B and C, we computed the closed curves with various steps $\delta s$ by the Runge-Kutta method with the Gauss-Legendre quadrature of $Z$ (RKGL, Subsection \ref{ssec:prog}) and by the Euler-type quadrature of \cite{Ma24b, Ma25b, Ma26} \cite[Section 11.2]{QSS00} (Remark \ref{rmk:lift}), and evaluated the closure
$$
\delta_\rG Z(\delta s):=|Z_{\delta s}(\ell)-Z_{\delta s}(0)|
$$
of the computed curve $Z_{\delta s}$ at the fixed length $\ell$ in Table \ref{tb:models}.
Figure \ref{fg:precision} shows $\delta_\rG Z$ against $\delta s$.
The Euler-type quadrature gives $\delta_\rG Z$ proportional to $\delta s$ for small $\delta s$, whereas RKGL gives much smaller $\delta_\rG Z$ which decreases faster.
For Models B and C, $\delta_\rG Z$ of RKGL levels off at about $10^{-5}$ and $10^{-4}$.
For RKGL, the deviation $\delta_{\rG,K}$ of the first integral at the coarsest and the finest steps in Figure \ref{fg:precision} is $4.81\times10^{-10}$ ($\delta s=\ell/1000$) and $9.1\times10^{-15}$ ($\delta s=\ell/64000$) for Model A, $2.92\times10^{-13}$ ($\ell/16000$) and $4.48\times10^{-15}$ ($\ell/1024000$) for Model B, and $2.14\times10^{-12}$ ($\ell/16000$) and $4.47\times10^{-15}$ ($\ell/1024000$) for Model C, whereas $\delta_\rG Z$ at the same steps is $6.57\times10^{-6}$ and $1.57\times10^{-9}$, $5.64\times10^{-3}$ and $2.66\times10^{-5}$, and $2.04\times10^{-1}$ and $1.39\times10^{-4}$, respectively.

Thus the orbit stays on $\hX$ within $10^{-10}$ even when $\delta_\rG Z$ is large, e.g., for Model C with $\delta s=\ell/16000$; $\delta_{\rG,K}$ shows that the orbit does not leave $\hX$, whereas the accuracy along the orbit is measured by $\delta_\rG Z$.
For the Euler-type quadrature, $K_j=\pm\sqrt{f_\mathrm{ang}(\varphi_j)}$ is given by $\varphi_j$, and $\delta_{\rG,K}$ vanishes by construction.

The closure $\delta_\rG Z$ depends also on the moduli parameters $k_i$ and on the scale of the curve, and it is not necessarily a good indicator of the accuracy of the integration; in fact, for Model B, $\delta_\rG Z$ of RKGL does not decrease monotonically as $\delta s$ decreases.

However, these computations of $\delta_\rG Z$ show the following tendencies.
Although the comparison is only between genus three and five, Figure \ref{fg:precision} shows that a higher accuracy is required as the shape becomes more complicated.
Hence such a high accuracy is indispensable for the quadrature of the solutions of the FGMKdV equation whose shapes are close to the complicated supercoiled shapes of DNA shown in Section \ref{sec:disc}.
Similarly, Figure \ref{fg:precision} also suggests that the curves of higher genus, which are expected to be needed to obtain more complicated shapes, also require computations of high accuracy.
Although these results were expected, they provide guidance for future calculations with higher genera.

As described in Section \ref{sec:disc}, these shapes are related to the actual shapes of DNA.
Since we treat quantities whose analytic values are unknown, such as $\delta_\rG Z$, a sufficient accuracy of the computation is necessary to understand the natural phenomena.
It requires a stable and accurate method of computation.

This is achieved by the method of this paper.
In other words, the CWBD equation (\ref{eq:WBaker}), rather than the WBD equation (\ref{eq:4.2}), has the potential to enable more stable and highly accurate calculations, if necessary.
Further, in this sense, the method provides a platform for the computation of curves of higher genus.

\section{The points meeting on the same arc on the orbits for genus three}\label{sec:th2}

In this section, we reconsider the meeting of two points on the same arc from the viewpoint of the orbits in $S^g\hX$ as another application of the CWBD equation (\ref{eq:WBaker}).
This problem was already treated in \cite{Ma24b}, where the reality of each $\varphi_i$ was imposed, and the meeting point was passed by an Ansatz within this assumption (Remark \ref{rmk:MPAG63}).
Here, by the quadrature of Section \ref{ssec:orbit}, which does not require the reality of each $\varphi_i$, the orbit is continued through the meeting point as a complex conjugate pair, which keeps $\psi$ real (Proposition \ref{pr:pair}).

\subsection{The meeting problem}\label{ssec:meeting}

The meeting of two points on the same arc was studied for $g=3$ in \cite{Ma24b}, where each $\varphi_i$ was assumed to be real.
In this section we treat the meeting without this assumption.

\begin{problem}\label{pb:meet}
Let $g=3$, and let the three points be put on the same arc as in the configuration (b) of Subsection \ref{ssec:config}.
For the initial point $\gamma_0$, find the orbit $\gamma(s)$ of the $s$-flow (\ref{eq:WBaker}) in $S^3\hX$ through the meeting points, together with $\psi(s)=2\sum_j\varphi_j(s)$ and the curve $Z(s)$ along it.
\end{problem}

For $g=3$, the $s$-flow (\ref{eq:WBaker}) reads
\begin{equation}
\begin{split}
&\frac{\partial\varphi_1}{\partial s}=\frac{2K_1\cos(\varphi_2+\varphi_3)}{\sin(\varphi_1-\varphi_2)\sin(\varphi_1-\varphi_3)},\quad
\frac{\partial\varphi_2}{\partial s}=\frac{2K_2\cos(\varphi_3+\varphi_1)}{\sin(\varphi_2-\varphi_3)\sin(\varphi_2-\varphi_1)},\\
&\frac{\partial\varphi_3}{\partial s}=\frac{2K_3\cos(\varphi_1+\varphi_2)}{\sin(\varphi_3-\varphi_1)\sin(\varphi_3-\varphi_2)},
\end{split}
\label{eq:WB3}
\end{equation}
and $\partial K_j/\partial s=f_\mathrm{ang}'(\varphi_j)\cW_{j,g}$.
Let the three points be on the same arc as in Subsection \ref{ssec:config} (b).
Each point moves back and forth on the arc between the two branch points, and thus two of them, say $\varphi_1$ and $\varphi_2$, meet at some $s_0$, $\varphi_1(s_0)=\varphi_2(s_0)=:\varphi_0$.
At the meeting point the right-hand sides of (\ref{eq:WB3}) for $\varphi_1$ and $\varphi_2$ diverge, and (\ref{eq:WB3}) is singular as a system for $(\varphi_1,\varphi_2,\varphi_3)$.

There are two possibilities for the meeting at an interior point $\varphi_0$ of the arc:
(i) $K_1(s_0)=K_2(s_0)$, i.e., the two points $P_1$ and $P_2$ of $\hX$ coincide;
(ii) $K_1(s_0)=-K_2(s_0)$, i.e., $P_2=\iota P_1$ for the hyperelliptic involution \cite{FarkasKra} $\iota: (\ee^{\ii\varphi},K)\mapsto(\ee^{\ii\varphi},-K)$.
In the case (i), the two velocities in (\ref{eq:WB3}) have opposite signs near $s_0$, and the two points approach each other head-on.
In the case (ii), they have the same sign, and the two points move in the same direction.
We show in Lemma \ref{lm:meet} and Remark \ref{rmk:opp} that the case (ii) does not occur, and that in the case (i) the meeting point is a fold of the real orbit:
the real orbit in $S^3 H_\RR$ cannot be continued beyond $s_0$.
Beyond $s_0$, the two points leave the unit circle as a pair $\ee^{\ii\varphi_2}=1/\overline{\ee^{\ii\varphi_1}}$, i.e., $|x_1-b_0|=r$ and $|x_2-b_0|=1/r$ for some $r\neq1$, whereas $\psi=2(\varphi_1+\varphi_2+\varphi_3)$ remains real, and $|(b_0-x_1)(b_0-x_2)(b_0-x_3)|=1$ (the condition CI in Subsection \ref{ssec:curveMKdV}) is kept (Proposition \ref{pr:pair}).
Hence the real solution $\psi$ and the plane curve $Z(s)$ are obtained through the meeting point, but the orbit must be considered on the complex plane.

\subsection{Local behavior at the meeting point}\label{ssec:local}

Here $d_{>\ell}(\eta_1, \eta_2)$ denotes an element of the formal power series ring $\CC[[\eta_1, \eta_2]]$ whose smallest degree is $\ell+1$, and similarly $d_{>\ell}(\eta_1)$ for $\CC[[\eta_1]]$.

\begin{lemma}\label{lm:meet}
For $g=3$, let $(\varphi_j(s), K_j(s))_{j=1,2,3}$ be a real solution of (\ref{eq:WBaker}) such that $\varphi_1$ and $\varphi_2$ meet at an interior point $\varphi_0$ of an arc at $s=s_0$ with $K_1(s_0)=K_2(s_0)=K_0\neq0$, and $\varphi_{30}:=\varphi_3(s_0)\neq\varphi_0$.
Let $K(\varphi)$ be the branch of $\sqrt{f_\mathrm{ang}(\varphi)}$ with $K(\varphi_0)=K_0$, $K_0':=dK/d\varphi(\varphi_0)$,
$$
\fa_0:=\frac{2K_0\cos(\varphi_0+\varphi_{30})}{\sin(\varphi_0-\varphi_{30})}, \quad
\fa_1:=\frac{K_0'}{K_0}-\cot(\varphi_0-\varphi_{30}), \quad
\fa_2:=\tan(\varphi_0+\varphi_{30}),
$$
and assume $\fa_0\neq0$.
We introduce the local parameters $\eta_1$ and $\eta_2$ by $\varphi_1=\varphi_0+\eta_1$ and $\varphi_2=\varphi_0-\eta_2$.
Then the following hold.
\begin{enumerate}
\item
\begin{equation}
\begin{split}
(\eta_1+\eta_2)(1-\fa_1\eta_1-\fa_2\eta_2+d_{>1}(\eta_1,\eta_2))\,d\eta_1&=\fa_0\, ds,\\
(\eta_1+\eta_2)(1+\fa_1\eta_2+\fa_2\eta_1+d_{>1}(\eta_1,\eta_2))\,d\eta_2&=\fa_0\, ds.
\end{split}
\label{eq:meet33}
\end{equation}

\item The orbit in the $(\eta_1,\eta_2)$-plane is the solution of
\begin{equation}
\frac{d\eta_2}{d\eta_1}=1-(\fa_1+\fa_2)(\eta_1+\eta_2)+d_{>1}(\eta_1,\eta_2)
\label{eq:meet34}
\end{equation}
with $\eta_2(0)=0$, and it is a regular curve $\eta_2=\eta_1-(\fa_1+\fa_2)\eta_1^2+d_{>2}(\eta_1)$.

\item Along the orbit,
\begin{equation}
s-s_0=\frac{1}{\fa_0}\eta_1^2-\frac{\fa_1+\fa_2}{\fa_0}\eta_1^3+d_{>3}(\eta_1).
\label{eq:meet35}
\end{equation}

\item The exchange $\varphi_1\leftrightarrow\varphi_2$, i.e., $(\eta_1,\eta_2)\mapsto(-\eta_2,-\eta_1)$, maps the orbit to itself and preserves $s$.
\end{enumerate}
\end{lemma}

\begin{proof}
Near $s_0$, $K_1=K(\varphi_1)$ and $K_2=K(\varphi_2)$.
By (\ref{eq:WB3}),
$$
\frac{d\eta_1}{ds}=\frac{2K(\varphi_0+\eta_1)\cos(\varphi_0+\varphi_3-\eta_2)}{\sin(\eta_1+\eta_2)\sin(\varphi_0-\varphi_3+\eta_1)}
=\frac{\fa_0}{\eta_1+\eta_2}\left(1+\fa_1\eta_1+\fa_2\eta_2+d_{>1}(\eta_1,\eta_2)\right),
$$
$$
\frac{d\eta_2}{ds}=-\frac{\partial\varphi_2}{\partial s}=\frac{2K(\varphi_0-\eta_2)\cos(\varphi_0+\varphi_3+\eta_1)}{\sin(\eta_1+\eta_2)\sin(\varphi_0-\varphi_3-\eta_2)}
=\frac{\fa_0}{\eta_1+\eta_2}\left(1-\fa_1\eta_2-\fa_2\eta_1+d_{>1}(\eta_1,\eta_2)\right),
$$
where $\varphi_3$ is replaced by $\varphi_{30}$: since $\partial\varphi_3/\partial s$ is finite at $s_0$, $d\varphi_3/d\eta_1=(\partial\varphi_3/\partial s)/(d\eta_1/ds)=O(\eta_1+\eta_2)$, and the variation of $\varphi_3$ along the orbit is of second order and is included in $d_{>1}$.
These give (1).
The ratio of the two gives (\ref{eq:meet34}), whose right-hand side is regular at $(\eta_1,\eta_2)=(0,0)$; the solution is regular, and by substituting $\eta_2=\eta_1+e_1\eta_1^2+d_{>2}(\eta_1)$, we have $2e_1=-2(\fa_1+\fa_2)$.
Then $\eta_1+\eta_2=2\eta_1-(\fa_1+\fa_2)\eta_1^2+d_{>2}(\eta_1)$ and $(\eta_1+\eta_2)(1-\fa_1\eta_1-\fa_2\eta_2)=2\eta_1-3(\fa_1+\fa_2)\eta_1^2+d_{>2}(\eta_1)$, and the integration of the first equation of (1) gives (3).
Since (\ref{eq:WB3}) is symmetric under $(\varphi_1,K_1)\leftrightarrow(\varphi_2,K_2)$, the orbit through $(0,0)$ is invariant under $(\eta_1,\eta_2)\mapsto(-\eta_2,-\eta_1)$, and so is $s$.
\end{proof}

By (\ref{eq:meet35}), $s-s_0$ has the sign of $\fa_0$ for every small real $\eta_1\neq0$, i.e., $s_0$ is a fold of the real orbit.
Further, by Lemma \ref{lm:meet} (4), the real points with $\eta_1<0$ and those with $\eta_1>0$ are the same configurations with $\varphi_1$ and $\varphi_2$ exchanged:
the real orbit approaches the meeting point and goes back on the same side of $s_0$, as an orbit in $S^2[\varphi_\fb^{[1-]},\varphi_\fb^{[1+]}]$.
Hence the exchange of $\varphi_1$ and $\varphi_2$ does not give any real point on the other side of $s_0$.
On the other hand, $s$ is a function of the unordered pair $\{\varphi_1,\varphi_2\}$, and
$$
\fh_2:=(\varphi_1-\varphi_2)^2=(\eta_1+\eta_2)^2=4\eta_1^2-4(\fa_1+\fa_2)\eta_1^3+d_{>3}(\eta_1)=4\fa_0(s-s_0)+d_{>3}(\eta_1)
$$
is a regular function of $s$ which changes its sign at $s_0$.
For $\fa_0(s-s_0)<0$, $\fh_2<0$, i.e., $\varphi_1-\varphi_2$ is purely imaginary.

\begin{remark}\label{rmk:MPAG63}
{\rm{
We comment on the relation to \cite[Section 6]{Ma24b}.
In \cite{Ma24b}, in order to guarantee the reality of $\psi$, each $\varphi_i$ was assumed to be real, i.e., the orbit was considered on the real points of $S^3\hX$.
Under this constraint, the meeting point was passed by an Ansatz from the viewpoint of the symmetric product, in which the two points pass through each other as real numbers.
By Lemma \ref{lm:meet} (4), the real orbit is folded at the meeting point, and it is continued beyond $s_0$ only by joining another real orbit of the flow.
Hence the curves computed in \cite{Ma24b} and \cite{M24a} are piecewise solutions of the FGMKdV equation joined at the meeting points, and they coincide with the global solution of Proposition \ref{pr:pair} up to the first meeting point.
Without the constraint, $\varphi_A$ and $\varphi_B$ have a branch point of the square-root type at $s_0$ as functions of $s$ (Lemma \ref{lm:meet}), and beyond $s_0$ the two points form a complex conjugate pair, which keeps $\psi$ real (Proposition \ref{pr:pair}).
The differences of the formulae from \cite{Ma24b} are listed in Appendix \ref{app:corr}.
}}
\end{remark}

\begin{remark}\label{rmk:opp}
{\rm{
Assume instead that $\varphi_1$ and $\varphi_2$ approach the same interior point $\varphi_0$ with $K_1\to K_0$ and $K_2\to-K_0$ (the case (ii) in Subsection \ref{ssec:meeting}).
Then the right-hand side of the second equation of (\ref{eq:meet33}) is replaced by $-\fa_0\,ds$: the two points move in the same direction, and the leading terms cancel in $\partial(\varphi_1-\varphi_2)/\partial s$, which is bounded, whereas $\partial(\varphi_1+\varphi_2)/\partial s\approx2\fa_0/(\varphi_1-\varphi_2)$ diverges.
Hence $|\varphi_1-\varphi_2|$ decreases at most linearly in $s$, and $\varphi_1+\varphi_2$ diverges logarithmically if $\varphi_1-\varphi_2\to0$; this contradicts the assumption.
Thus the case (ii) does not occur at an interior point of the arc with $\fa_0\neq0$.
In the language of algebraic geometry, this agrees with the fact that the divisors containing $P+\iota P$ are special and that their image in $J_X$ is of codimension two \cite{ACGH85, FarkasKra}.
}}
\end{remark}

\subsection{Continuation as a complex conjugate pair}

Lemma \ref{lm:meet} (4) shows that the orbit near the meeting point is symmetric under the exchange of $\varphi_1$ and $\varphi_2$, and thus the natural parameter there should be symmetric: it is not the ordered pair $(\varphi_1,\varphi_2)$ but the unordered pair $\{\varphi_1,\varphi_2\}$.
This is the viewpoint of the symmetric product $S^gX$.
An unordered pair $\{\varphi_A,\varphi_B\}$ of complex numbers is determined by the coefficients of the polynomial $(z-\varphi_A)(z-\varphi_B)=z^2-\fh_1 z+(\fh_1^2-\fh_2)/4$, where $\fh_1:=\varphi_A+\varphi_B$ and $\fh_2:=(\varphi_A-\varphi_B)^2$, and thus $(\fh_1,\fh_2)$ are local coordinates of $S^2\CC$ also at the diagonal $\varphi_A=\varphi_B$, whereas $(\varphi_A,\varphi_B)$ are not.
Since $K_0\neq0$, $\varphi$ is a local coordinate of $\hX$ at $(\ee^{\ii\varphi_0},K_0)$, and $(\fh_1,\fh_2)$ together with $\varphi_j$ $(j\neq A,B)$ are local coordinates of $S^g\hX$ there.
The divisor $2P_A+\sum_{j\neq A,B}P_j$ is non-special since it contains no pair $P+\iota P$, and the Abel-Jacobi map is locally biholomorphic there \cite{FarkasKra, ACGH85}.
Since the $s$-flow is a straight line in the $u$-coordinates, it is holomorphic in these coordinates.
The following proposition shows this directly from (\ref{eq:WBaker}) for $g=3$ and $5$, and gives the continuation of the orbit beyond the meeting point.

\begin{proposition}\label{pr:pair}
Let $g=3$ or $5$, and let $(\varphi_j(s), K_j(s))_{j=1,\ldots,g}$ be a real solution of (\ref{eq:WBaker}) on one side of $s_0$ such that, as $s\to s_0$, two points $\varphi_A, \varphi_B$ tend to the same interior point $\varphi_0$ of an arc with $K_A, K_B\to K_0\neq0$, $K_0^2=f_\mathrm{ang}(\varphi_0)$, while the other points $\varphi_j$ $(j\neq A,B)$ tend to mutually distinct values different from $\varphi_0$.
Let
$$
\varphi_{\overline{AB}}:=\sum_{j\neq A,B}\varphi_j, \qquad
\cD_{\overline{AB}}(\varphi):=\prod_{j\neq A,B}\sin(\varphi-\varphi_j),
$$
let $\varphi_{\overline{AB},0}$ and $\cD_{\overline{AB},0}$ be their values at $s=s_0$ and $\varphi=\varphi_0$, and
$$
\fa_0:=\frac{2K_0\cos(\varphi_0+\varphi_{\overline{AB},0})}{\cD_{\overline{AB},0}},
$$
and assume $\fa_0\neq0$.
Then the following hold.
\begin{enumerate}
\item In the coordinates $\fh_1:=\varphi_A+\varphi_B$, $\fh_2:=(\varphi_A-\varphi_B)^2$ and $\varphi_j$ $(j\neq A,B)$, (\ref{eq:WBaker}) is a holomorphic system of ordinary differential equations with real coefficients near the meeting point, and its solution is real analytic in $s$ near $s_0$.

\item $\fh_2(s)=4\fa_0(s-s_0)+O((s-s_0)^2)$.

\item On the side $\fa_0(s-s_0)>0$, $\varphi_A$ and $\varphi_B$ are real and lie on the arc.
On the side $\fa_0(s-s_0)<0$, they form a complex conjugate pair,
$$
\varphi_A=\alpha+\ii\beta, \quad \varphi_B=\overline{\varphi_A}=\alpha-\ii\beta \quad (\beta\neq 0),\qquad K_B=\overline{K_A},
$$
i.e., $\ee^{\ii\varphi_B}=1/\overline{\ee^{\ii\varphi_A}}$ is the reflection of $\ee^{\ii\varphi_A}$ in the unit circle, and the other $\varphi_j$ and $K_j$ are real.

\item $\psi=2(\fh_1+\sum_{j\neq A,B}\varphi_j)$ is real and real analytic in $s$ near $s_0$; hence the curve $Z(s)$ in (\ref{eq:Z}) and its curvature are real analytic through $s_0$.
\end{enumerate}
\end{proposition}

\begin{proof}
Since $K_0\neq0$, $\varphi$ is a local parameter of the curve (\ref{4eq:HEcurve_phi}) at $(\ee^{\ii\varphi_0}, K_0)$, and $K=K(\varphi)$ there, where $K(\varphi)$ is the branch of $\sqrt{f_\mathrm{ang}(\varphi)}$ with $K(\varphi_0)=K_0$; it is real analytic with real Taylor coefficients at $\varphi_0$.
The second equation of (\ref{eq:WBaker}) is consistent with $K_j=K(\varphi_j)$, and thus we consider the first equation with $K_j=K(\varphi_j)$ for $j=A,B$.
Let $G(\varphi,\varphi'):=\displaystyle{\frac{2K(\varphi)\cos(\varphi'+\varphi_{\overline{AB}})}{\cD_{\overline{AB}}(\varphi)}}$ and $\xi:=\varphi_A-\varphi_B$; note that $G(\varphi_0,\varphi_0)=\fa_0$ at $s_0$.
By (\ref{eq:WBaker}) and (\ref{eq:W}),
$$
\frac{\partial\varphi_A}{\partial s}=\frac{G(\varphi_A,\varphi_B)}{\sin\xi},\quad
\frac{\partial\varphi_B}{\partial s}=-\frac{G(\varphi_B,\varphi_A)}{\sin\xi},
$$
and hence
$$
\frac{\partial\fh_1}{\partial s}=\frac{G(\varphi_A,\varphi_B)-G(\varphi_B,\varphi_A)}{\sin\xi},\quad
\frac{\partial\fh_2}{\partial s}=\frac{2\xi}{\sin\xi}\bigl(G(\varphi_A,\varphi_B)+G(\varphi_B,\varphi_A)\bigr).
$$
The numerator of the first is antisymmetric under the exchange $\varphi_A\leftrightarrow\varphi_B$ and vanishes at $\xi=0$, and $\xi/\sin\xi$ is even in $\xi$.
Hence both right-hand sides are holomorphic and symmetric in $(\varphi_A,\varphi_B)$, i.e., holomorphic functions of $(\fh_1,\fh_2)$ and of $\varphi_j$ $(j\neq A,B)$.
For $j\neq A,B$, $\cW_{j,g}$ contains $\varphi_A$ and $\varphi_B$ through $\cos(\fh_1+\cdots)$ and $\sin(\varphi_j-\varphi_A)\sin(\varphi_j-\varphi_B)=\frac12(\cos\sqrt{\fh_2}-\cos(2\varphi_j-\fh_1))$, which are holomorphic in $(\fh_1,\fh_2)$, and its denominator does not vanish near the meeting point.
All the coefficients of the power series are real, since $K(\varphi)$, $\sin$ and $\cos$ have real Taylor coefficients at real points.
This shows (1), and the solution through the real point $(\fh_1,\fh_2,\varphi_j)(s_0)=(2\varphi_0,0,\varphi_j(s_0))$ is real and real analytic in $s$; by the uniqueness \cite[Section 7.1]{SB80}, it coincides with the given real solution on its side.
At $s_0$, $\partial\fh_2/\partial s=4G(\varphi_0,\varphi_0)=4\fa_0$, which shows (2).
Since $\varphi_{A,B}=(\fh_1\pm\sqrt{\fh_2})/2$ with real $\fh_1$, they are real for $\fh_2>0$ and complex conjugate to each other for $\fh_2<0$; then $K_B=K(\overline{\varphi_A})=\overline{K(\varphi_A)}=\overline{K_A}$.
This shows (3), and (4) follows from (1) and (\ref{eq:psi}).
\end{proof}

For $g=3$, $\fa_0$ coincides with that in Lemma \ref{lm:meet}, and Proposition \ref{pr:pair} (2) agrees with $\fh_2=4\fa_0(s-s_0)+\cdots$ obtained there.

\begin{remark}\label{rmk:pair}
{\rm{
Away from the meeting points, the set of the configurations with $\varphi_B=\overline{\varphi_A}$, $K_B=\overline{K_A}$ and the other $(\varphi_j, K_j)$ real is invariant under the flow (\ref{eq:WBaker}) for real $s$, since $\cW_{A,g}$ evaluated at the reflected configuration is $\overline{\cW_{B,g}}$.
On it, $\psi$ is real, and the condition CI in Subsection \ref{ssec:curveMKdV} holds although the orbit leaves $S^g H_\RR$.
When $\fh_2$ vanishes again at $s_1$, the pair returns to the arc, and by Proposition \ref{pr:pair} the two points separate on the arc again.
In all the numerical computations in Subsection \ref{sec:res2}, the pair returned to the arc at some $s_1$.
}}
\end{remark}

\begin{remark}\label{rmk:FGMKdVpair}
{\rm{
In the setting of Problem \ref{pb:meet}, the orbit leaves $S^3H_\RR$, and Theorems \ref{th:4.2}, \ref{4th:reality_gga} and \ref{th:W} are not applied directly.
However, the FGMKdV equations (\ref{eq:FGMKdV1r}) and (\ref{eq:FGMKdV1i}) on $S^g\hX$ are differential identities obtained from (\ref{4eq:loopMKdV2}), which holds as an identity (Theorem \ref{4th:MKdVloop}), and $\psi$ and $s$ are real along the orbit (Proposition \ref{pr:pair}).
Further, as in Remark \ref{rmk:pair}, the set of the configurations with $\varphi_B=\overline{\varphi_A}$, $K_B=\overline{K_A}$ and the other $(\varphi_j,K_j)$ real is invariant also under the $\ft$- and $t$-flows (\ref{eq:WBaker_tf}), since $\cW_{A,k}$ evaluated at the reflected configuration is $\overline{\cW_{B,k}}$ for $k=g-2$, $g-1$, $g$; hence the quantities symmetric in $\varphi_j$, such as $\partial_\ft\psi_\rr$, are real on it.
Hence, as in Theorem \ref{th:W}, $\psi_\rr=\psi$ along the orbit of Problem \ref{pb:meet} gives a solution of the FGMKdV equation.
}}
\end{remark}

\subsection{Algorithm and program: Complex quantities}\label{ssec:progC}

For the case of Section \ref{sec:th2}, $\varphi_j$ and $K_j$ are made complex and (\ref{eq:WBaker}) is used as a holomorphic system.
At a meeting of two points the right-hand side is singular, since $\varphi_A(s)$ and $\varphi_B(s)$ have a branch point of the square-root type at $s_0$ as functions of $s$ (Lemma \ref{lm:meet}).
The integration passes it by a detour of $s$ in the complex plane.
When the two points are close to each other and approaching, the length $T$ of $s$ to the meeting point is estimated from $|\sin(\varphi_A-\varphi_B)|\propto\sqrt{s_0-s}$, and $s$ moves along the rectangle
$s\to s+\ii h_{\rm d}\to s+L_{\rm d}+\ii h_{\rm d}\to s+L_{\rm d}$,
where $L_{\rm d}$ is a fixed multiple of $T$ (four times in our computations) and $h_{\rm d}\geq L_{\rm d}$, so that the end point lies beyond $s_0$.
The result does not depend on the path due to the property of the analytic functions of $s$.
More precisely, by Proposition \ref{pr:pair} (1), $\fh_1$, $\fh_2$ and the other $\varphi_j$ $(j\neq A,B)$ are holomorphic functions of the complex variable $s$ in a neighborhood of $s_0$, and $s_0$ is not a singular point of them; hence, by the analytic continuation (the Cauchy theorem), their values at the end point do not depend on the path, provided that the rectangle lies in the neighborhood and encloses no other singular point.
Only $\varphi_A$ and $\varphi_B$ have the branch point at $s_0$, and the paths above and below $s_0$ give the same pair $\{\varphi_A,\varphi_B\}$ with the labels $A$ and $B$ exchanged.
The same applies to the return of the pair to the arc at $s_1$.
The coordinates $(\fh_1,\fh_2)$ of Proposition \ref{pr:pair} give another way to pass the meeting point along the real $s$-axis.
On the real $s$-axis the real structure is imposed after every step: a point on the circle has real $\varphi_j,K_j$, and a pair off the circle has $\varphi_B=\overline{\varphi_A}$, $K_B=\overline{K_A}$.

\subsection{Output near the meeting points}

The detour is completed within one output step; if it is longer than the step length $ds$ of the output, the step is extended to the length of the detour.
Hence, near a meeting point, the interval between two output points is the length $L_{\rm d}$ of the detour, of order $10^{-2}$, independently of $ds$.

The curve $Z$ itself is not affected by this.
As in Subsection \ref{ssec:hp}, $Z$ is obtained in each step by the Gauss-Legendre quadrature with the Hermite interpolation of $\psi$.
Since $\psi$ is real analytic through the meeting point (Proposition \ref{pr:pair} (4)), and the end points of the step are computed with high accuracy, the error of $Z$ is of high order in $\delta s$.
However, a figure drawn by connecting the output points by segments may show the discreteness there:
the deviation of the chord from the curve is about $|\partial_s\psi|\,\delta s^2/8$, and the curvature $\partial_s\psi$ plotted against $s$ lacks points in the interval.
In the computations of Subsection \ref{sec:res2}, the discreteness is visible in the examples with a large curvature, $|\partial_s\psi|\approx13$, where the curve consists of small loops; it is removed by the post-processing below.
If necessary, intermediate points are supplied by the same Hermite interpolation of $\psi$ and the quadrature, as a post-processing of the output data $(s,\psi,\partial\psi/\partial s,Z)$ at every step, which is consistent with the accuracy of $Z$ due to the analyticity of $\psi$; alternatively, the detour is made shorter with more Runge-Kutta steps on it.

\subsection{Numerical results II: genus three with meeting points}\label{sec:res2}

\begin{figure}[H]
\begin{center}
\includegraphics[width=0.45\hsize]{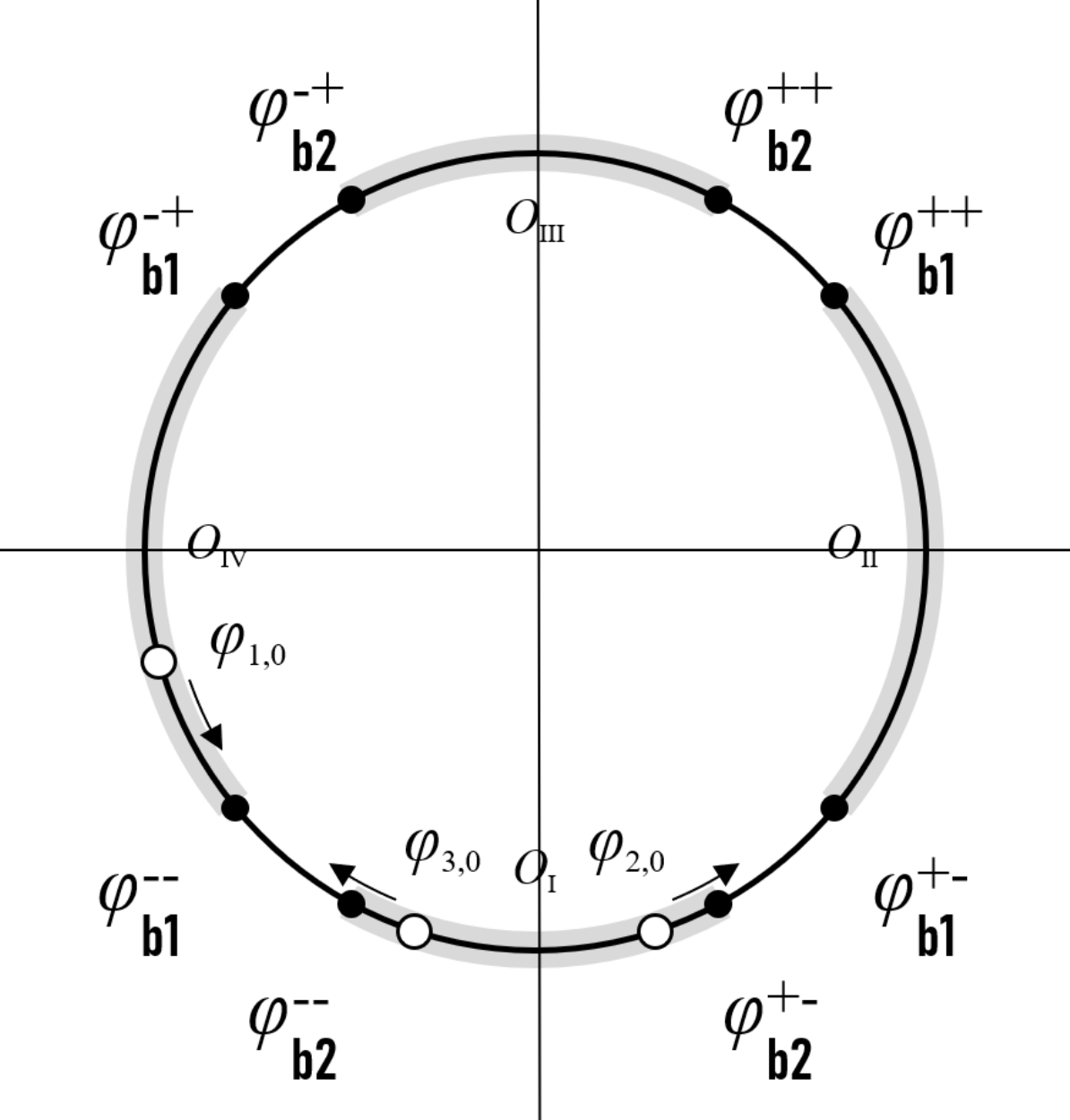}
\end{center}
\caption{Schematic configuration of Model D ($k_1>k_2>1>k_3$): the gray arcs show the ovals $\cO_{\mathrm I},\ldots,\cO_{\mathrm{IV}}$ of $H_\RR$, the open circles the initial points $\varphi_{j,0}$, and the arrows their initial directions; the positions are deformed for visibility.}\label{fg:confD}
\end{figure}

Model D has $k_1>k_2>1>k_3$ (Remark \ref{rmk:kless1}), and its configuration differs from that of Figure \ref{fg:Fig01} and from those treated above, where $k_g>1$: only the branch points $\ee^{\ii\varphi_{\fb,1}^{\pm\pm}}$ and $\ee^{\ii\varphi_{\fb,2}^{\pm\pm}}$ lie on the unit circle.
Even in this case, the real part $H_\RR$ consists of ovals, and the arguments proceed in parallel; we do not repeat the detailed definitions here.
Figure \ref{fg:confD} shows the configuration schematically.
$H_\RR$ consists of the four ovals $\cO_{\mathrm I},\ldots,\cO_{\mathrm{IV}}$, numbered as in Subsection \ref{sec:res1} (see Subsection \ref{ssec:hop} for their intervals).
The initial point $\varphi_{1,0}$ is on $\cO_{\mathrm{IV}}$, and $\varphi_{2,0}$ and $\varphi_{3,0}$ are on $\cO_{\mathrm I}$, with the initial directions indicated by the arrows.
Since two points are put on the same oval $\cO_{\mathrm I}$, they are expected to meet, as considered in Section \ref{sec:th2}.

\begin{table}
\begin{center}
{\footnotesize
\begin{tabular}{c|c}
 & Model D\\ \hline
$g$ & 3\\ \hline
$k_{1}$ & $1.1721364022857$\\
$k_{2}$ & $1.1504051572597$\\
$k_{3}$ & $0.9267060266522$\\ \hline
$\varphi_{1,0}$ & $3.3964459167590$\\
$\varphi_{2,0}$ & $-1.0925676092757$\\
$\varphi_{3,0}$ & $-2.0460983608595$\\ \hline
$\mathrm{sgn}\,K_{1,0}$ & $-$\\
$\mathrm{sgn}\,K_{2,0}$ & $+$\\
$\mathrm{sgn}\,K_{3,0}$ & $-$\\ \hline
$\ell$ & $7.0882806796$\\
$\delta s$ & $1.0\times10^{-4}$\\
\end{tabular}
}
\end{center}
\caption{Computational parameters of Model D; the notation is as in Table \ref{tb:models}.}\label{tb:modelD}
\end{table}

\begin{figure}[H]
\begin{center}
\begin{tabular}{cc}
\multicolumn{2}{c}{\includegraphics[width=0.38\hsize]{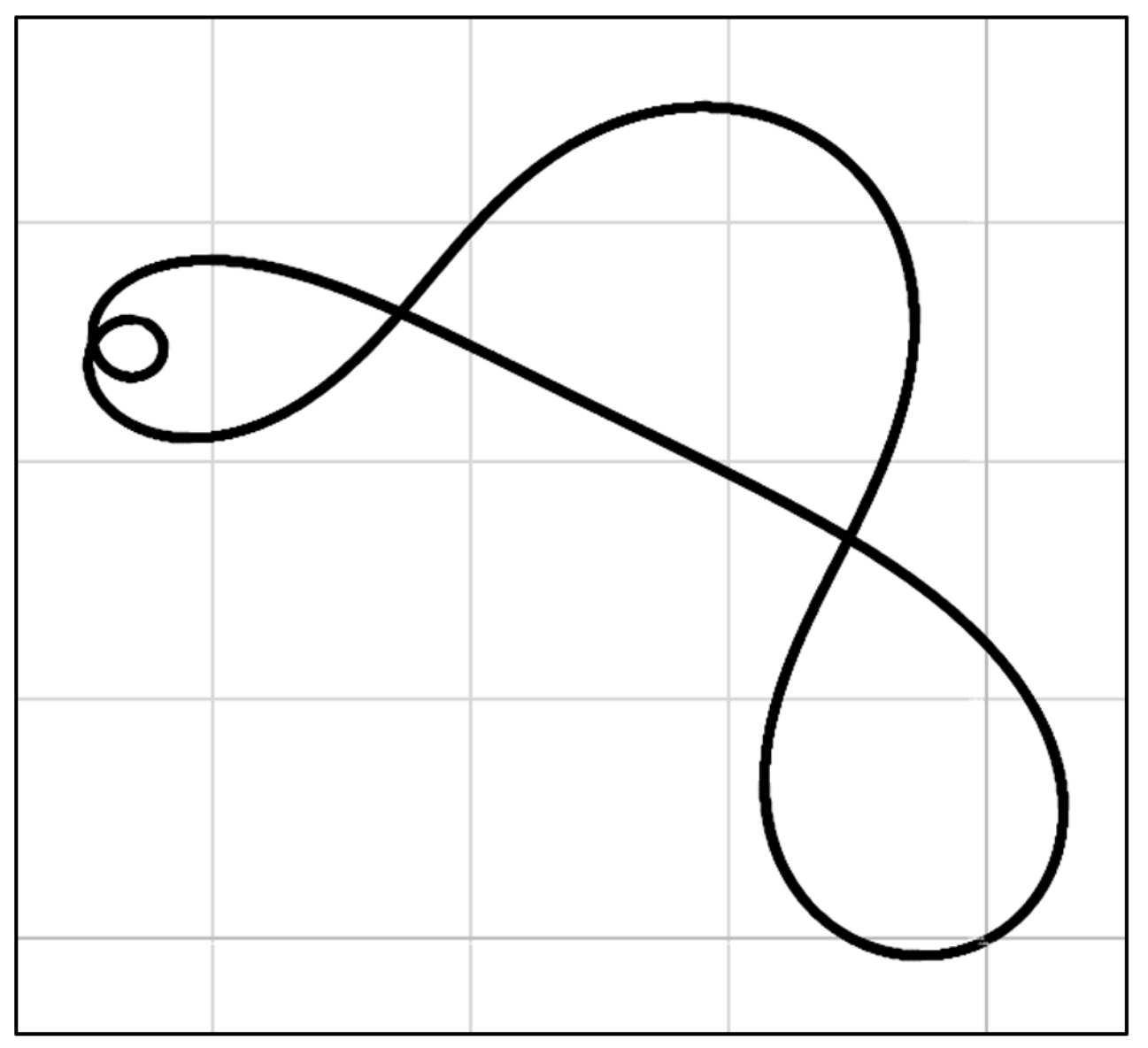}}\\
\multicolumn{2}{c}{(a)}\\[2mm]
\includegraphics[width=0.38\hsize]{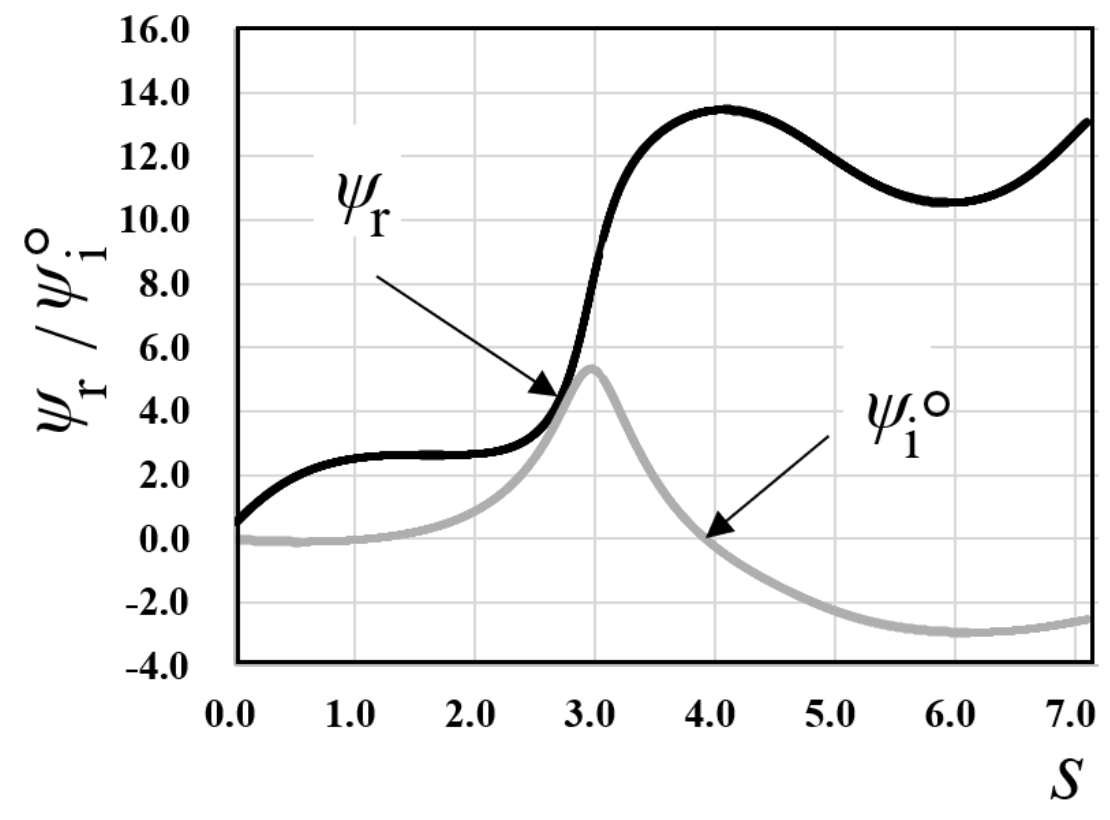} & \includegraphics[width=0.38\hsize]{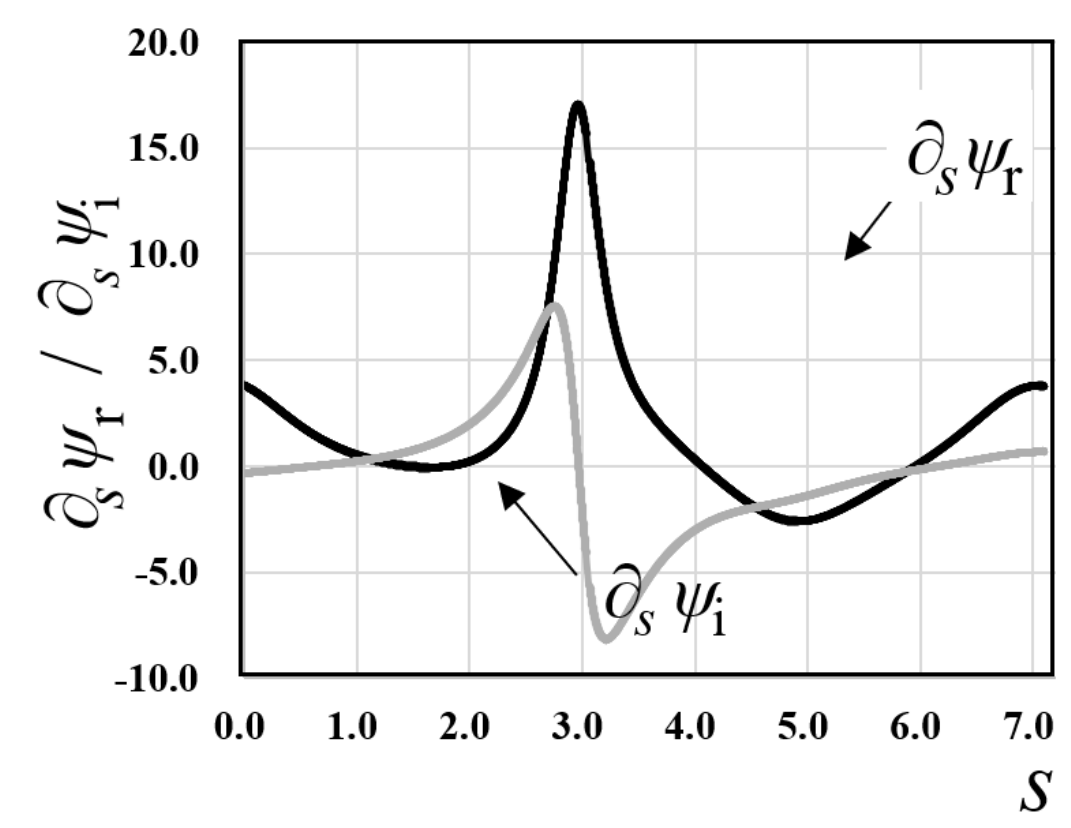}\\
(b) & (c)\\[2mm]
\includegraphics[width=0.38\hsize]{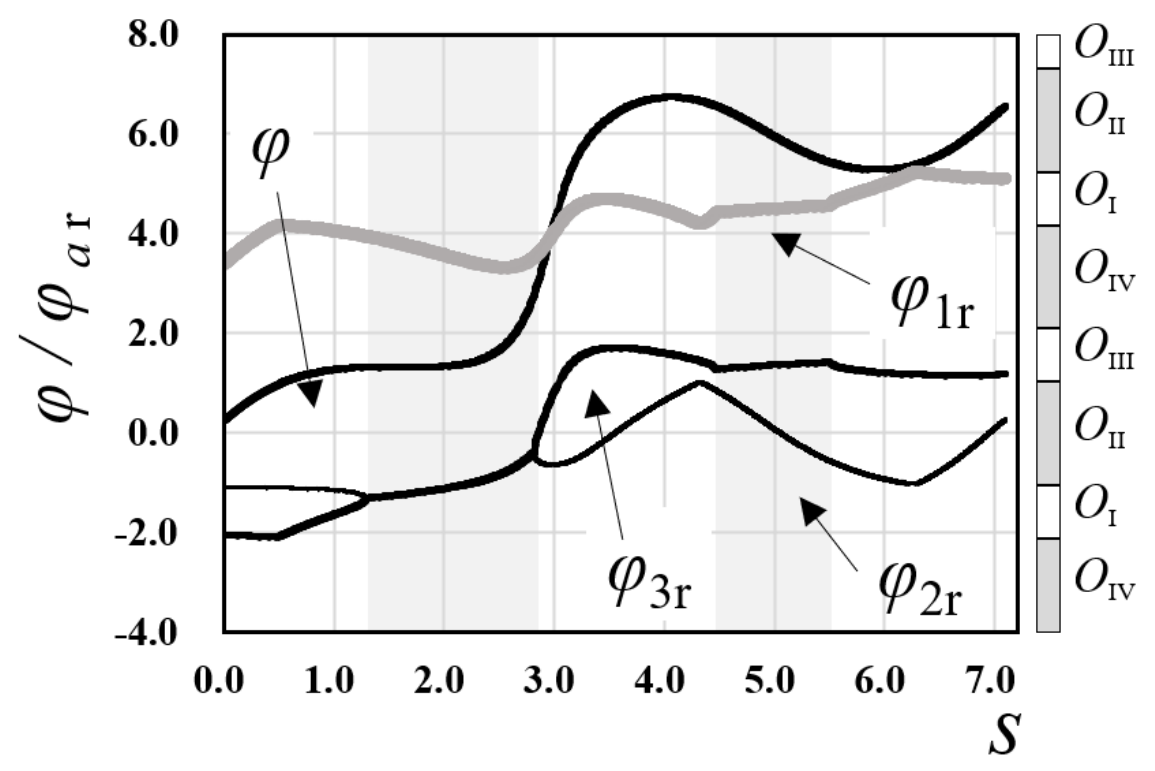} & \includegraphics[width=0.38\hsize]{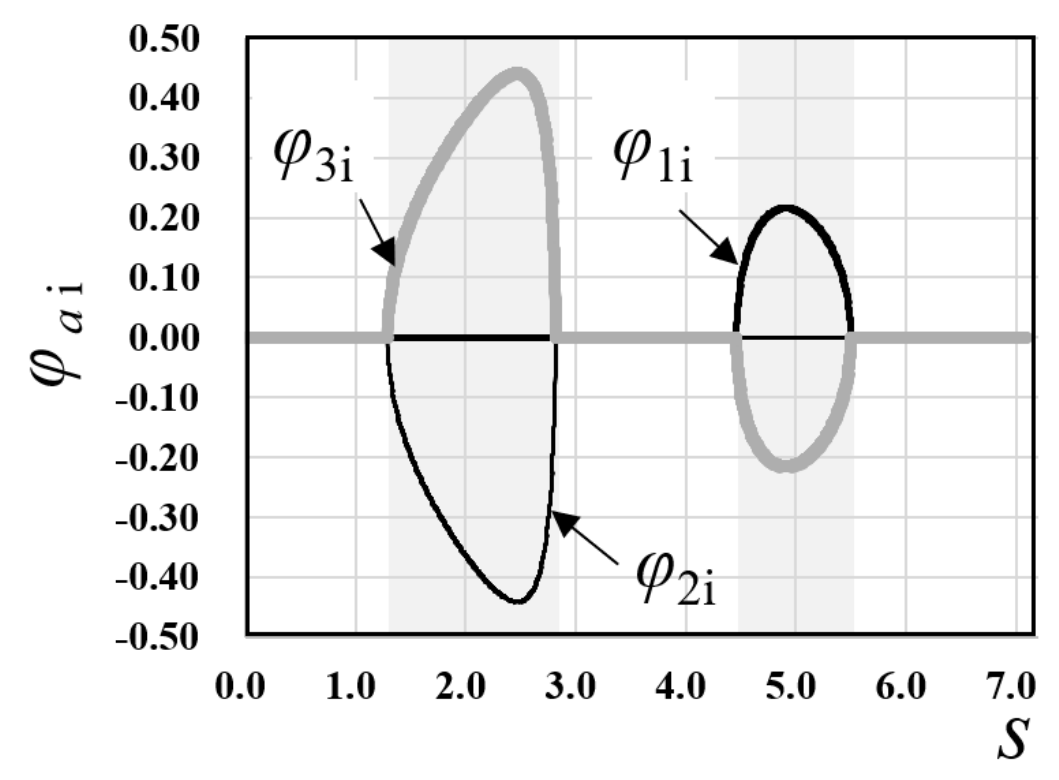}\\
(d) & (e)\\[2mm]
\includegraphics[width=0.38\hsize]{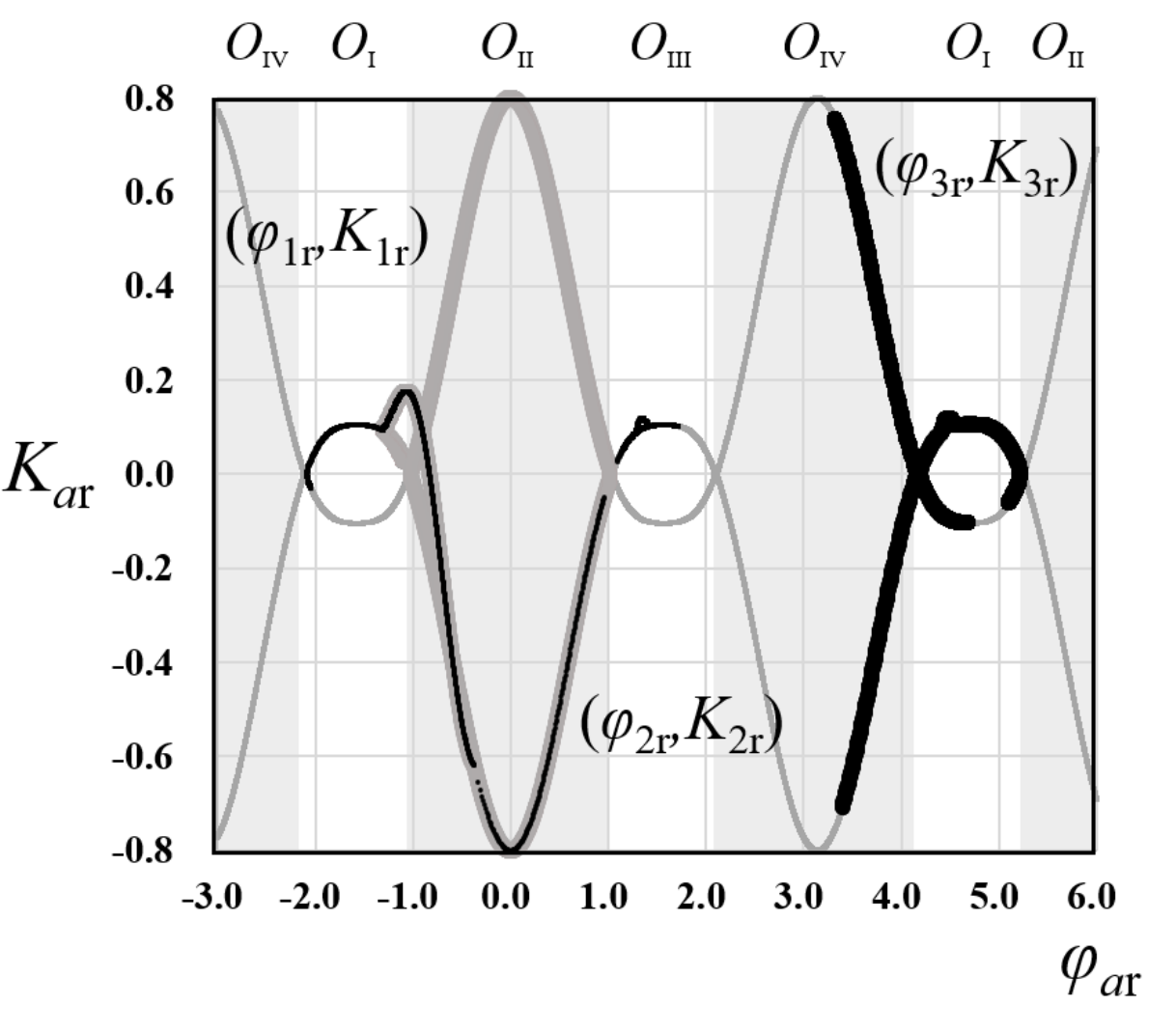} & \includegraphics[width=0.38\hsize]{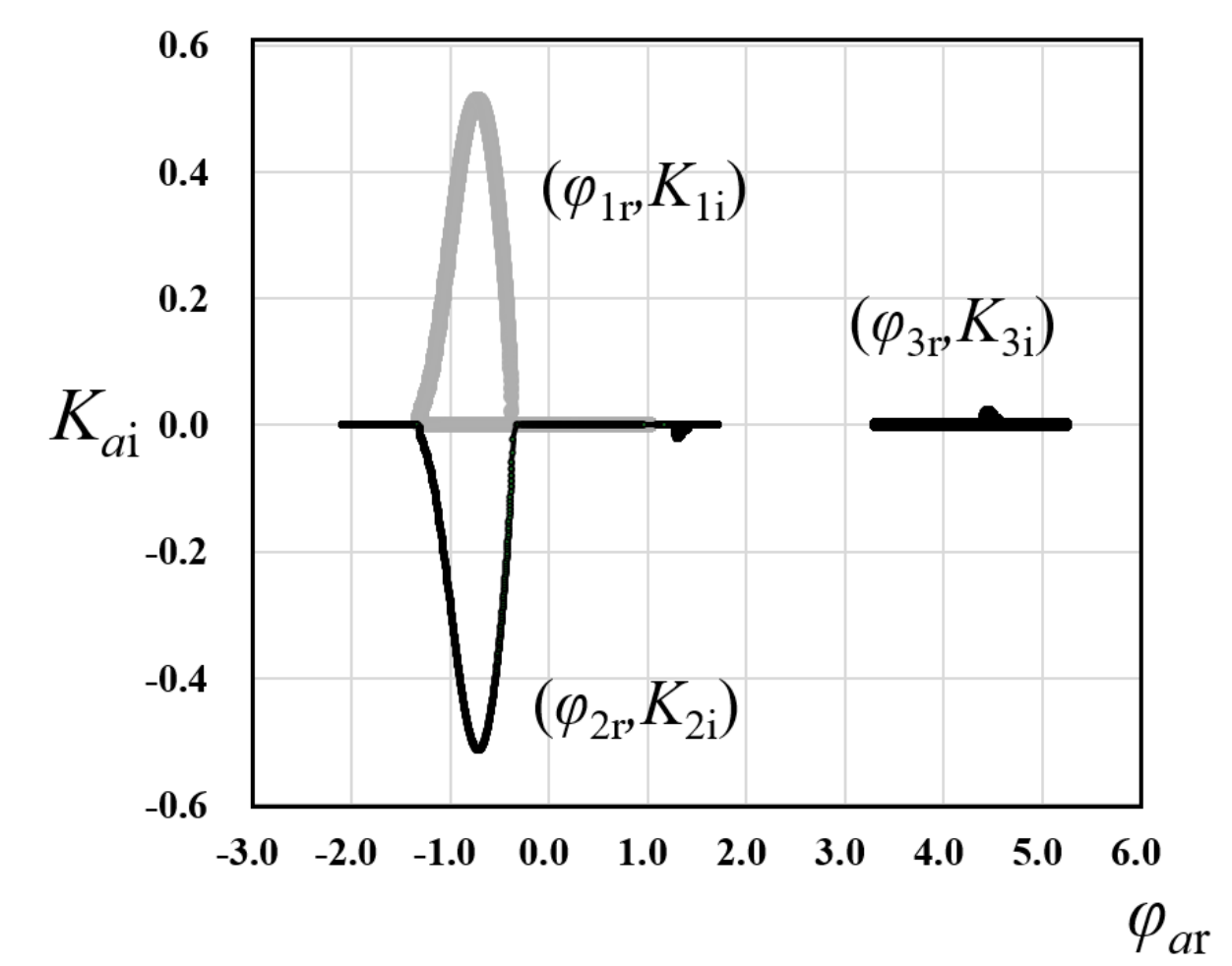}\\
(f) & (g)
\end{tabular}
\end{center}
\caption{Model D ($g=3$, $k_3<1$, with meeting points): (a) the curve $C_Z$, (b) $\psi_\rr$ and $\psi_\ri^\circ$, (c) $\partial_s\psi_\rr$ and $\partial_s\psi_\ri$, (d) $\mathrm{Re}\,\varphi_j$, (e) $\mathrm{Im}\,\varphi_j$, (f) $(\mathrm{Re}\,\varphi_j,\mathrm{Re}\,K_j)$, (g) $(\mathrm{Re}\,\varphi_j,\mathrm{Im}\,K_j)$.}\label{fg:modelD}
\end{figure}

Model D in Table \ref{tb:modelD} is a closed curve of genus three with $k_1>k_2>1>k_3$ (Remark \ref{rmk:kless1}), in which two points meet on the same arc as in Section \ref{sec:th2}; the notation is as in Subsection \ref{sec:res1}.
Figure \ref{fg:modelD} (a) shows $C_Z$, (b) displays $\psi_\rr$ and $\psi_\ri^\circ$, and (c) shows $\partial_s\psi_\rr$ and $\partial_s\psi_\ri$.
Figure \ref{fg:modelD} (d) and (e) show the real and imaginary parts of $\varphi_j$, and (f) and (g) show the orbits of $(\mathrm{Re}\,\varphi_j,\mathrm{Re}\,K_j)$ and $(\mathrm{Re}\,\varphi_j,\mathrm{Im}\,K_j)$.
With $\delta s=1.0\times10^{-4}$, we have $\delta_\rG Z=8.36\times10^{-4}$, $\delta_\rG\psi=3.19\times10^{-3}$, $\delta_\rG\partial_s\psi=-5.49\times10^{-4}$ and $\delta_{\rG,K}=2.58\times10^{-11}$, where $\delta_{\rG,K}$ is evaluated with the complex $\varphi_j$ and $K_j$.
The index is $\Index(\partial_s Z)=2$.
Thus Model D should be regarded as a closed curve of the class $\cC^2$ in the numerical sense.

Figure \ref{fg:modelD} (d) and (e) show three meetings.
At $s_1\approx1.296$, $\varphi_2$ and $\varphi_3$ meet and form a complex conjugate pair, which returns to the real axis at $s_2\approx2.818$.
At $s_3\approx3.04$, $\varphi_1$ and $\varphi_3$ meet modulo $\pi$ near the branch points, and they move from $\cO_{\mathrm{IV}}$ and $\cO_{\mathrm{II}}$ to $\cO_{\mathrm I}$ and $\cO_{\mathrm{III}}$, respectively.
At $s_4\approx4.464$, $\varphi_1$ and $\varphi_3$ meet and form a pair with $\mathrm{Re}\,\varphi_1-\mathrm{Re}\,\varphi_3=\pi$, which returns to the real axis at $s_5\approx5.504$; no further meeting occurs up to $s=\ell$.
By these values of $s$, with $s_0:=0$ and $s_6:=\ell$, we divide $0\le s\le\ell$ into the following $\SS_k$ $(k=1,\ldots,6)$:
\begin{enumerate}
\item[$\SS_1$:] $[0,s_1)$: before the first meeting; $\varphi_1$ is on $\cO_{\mathrm{IV}}$, and $\varphi_2$ and $\varphi_3$ are on $\cO_{\mathrm I}$.
\item[$\SS_2$:] $[s_1,s_2)$: at $s_1\approx1.296$, $\varphi_2$ and $\varphi_3$ meet and form a complex conjugate pair, which is off the real axis in $\SS_2$.
\item[$\SS_3$:] $[s_2,s_3)$: at $s_2\approx2.818$, the pair returns to the real axis on $\cO_{\mathrm{II}}$; all the points are real until the second meeting.
\item[$\SS_4$:] $[s_3,s_4)$: at $s_3\approx3.04$, $\varphi_1$ and $\varphi_3$ meet modulo $\pi$ near the branch points, and they move from $\cO_{\mathrm{IV}}$ and $\cO_{\mathrm{II}}$ to $\cO_{\mathrm I}$ and $\cO_{\mathrm{III}}$, respectively; all the points are real until the third meeting.
\item[$\SS_5$:] $[s_4,s_5)$: at $s_4\approx4.464$, $\varphi_1$ and $\varphi_3$ meet and form a pair with $\mathrm{Re}\,\varphi_1-\mathrm{Re}\,\varphi_3=\pi$, which is off the real axis in $\SS_5$.
\item[$\SS_6$:] $[s_5,\ell]$: at $s_5\approx5.504$, the pair returns to the real axis with $\varphi_1$ on $\cO_{\mathrm I}$ and $\varphi_3$ on $\cO_{\mathrm{III}}$; no further meeting occurs up to $s=\ell$.
\end{enumerate}
Table \ref{tb:stages} shows, for each $\SS_k$, the oval of Figure \ref{fg:confD} on which each $\varphi_j$ lies, or the pair which it forms.
In the real part, the points move from an oval to another through the meetings (Figure \ref{fg:modelD} (d) and (f)), whereas $\psi$ and $C_Z$ are smooth through them (Figure \ref{fg:modelD} (a)--(c)).
The transitions between $\SS_k$ are described in Subsection \ref{ssec:hop}.
Figure \ref{fg:modelD} (f) shows that, in $\SS_2$ and $\SS_5$, the point $(\mathrm{Re}\,\varphi_a,\mathrm{Re}\,K_a)$ of the pair is not necessarily on the real ovals.

This fact is related to the topological index $\Index(\partial_s Z)=2$, and this example gives a very interesting result for the understanding of the supercoiled shapes of DNA discussed in Section \ref{sec:disc}.

\begin{table}[H]
\begin{center}
{\footnotesize
\begin{tabular}{c|cccccc}
$\varphi_j$ & $\SS_1$ & $\SS_2$ & $\SS_3$ & $\SS_4$ & $\SS_5$ & $\SS_6$\\ \hline
$s$ & $[0,s_1)$ & $[s_1,s_2)$ & $[s_2,s_3)$ & $[s_3,s_4)$ & $[s_4,s_5)$ & $[s_5,\ell]$\\ \hline
$\varphi_1$ & $\cO_{\mathrm{IV}}$ & $\cO_{\mathrm{IV}}$ & $\cO_{\mathrm{IV}}$ & $\cO_{\mathrm{I}}$ & pair ($\varphi_3$) & $\cO_{\mathrm{I}}$\\
$\varphi_2$ & $\cO_{\mathrm{I}}$ & pair ($\varphi_3$) & $\cO_{\mathrm{II}}$ & $\cO_{\mathrm{II}}$ & $\cO_{\mathrm{II}}$ & $\cO_{\mathrm{II}}$\\
$\varphi_3$ & $\cO_{\mathrm{I}}$ & pair ($\varphi_2$) & $\cO_{\mathrm{II}}$ & $\cO_{\mathrm{III}}$ & pair ($\varphi_1$) & $\cO_{\mathrm{III}}$
\end{tabular}
}
\end{center}
\caption{The intervals $\SS_k$ of Model D: the oval on which $\varphi_j$ lies; ``pair ($\varphi_b$)'' means that $\varphi_j$ is off the real axis and forms a complex conjugate pair with $\varphi_b$. Here $s_1\approx1.296$, $s_2\approx2.818$, $s_3\approx3.04$, $s_4\approx4.464$, $s_5\approx5.504$ and $\ell\approx7.088$.}\label{tb:stages}
\end{table}

\subsection{Transitions between the ovals}\label{ssec:hop}

For odd $g$, (\ref{eq:WBaker}) is invariant under $(\varphi_j,K_j)\mapsto(\varphi_j+\pi,K_j)$ for each $j$, since $f_\mathrm{ang}$ and $f_\mathrm{ang}'$ have the period $\pi$, and the number of the factors $\sin(\varphi_j-\varphi_i)$ in $\cW_{j,g}$ is even.
We use the ovals and their numbering in Subsection \ref{sec:res1}.
For Model D ($k_1>k_2>1>k_3$), $f_\mathrm{ang}(\varphi)\ge0$ for real $\varphi$ if and only if $|\sin\varphi|\le1/k_1$ or $|\sin\varphi|\ge1/k_2$, and the real part of $\hX$ consists of the four ovals over
$$
\cO_{\mathrm I}:\ |\varphi+\tfrac{\pi}{2}|\le\tfrac{\pi}{2}-\varphi_{\fb,2}^{++},\quad
\cO_{\mathrm{II}}:\ |\varphi|\le\varphi_{\fb,1}^{++},\quad
\cO_{\mathrm{III}}:\ |\varphi-\tfrac{\pi}{2}|\le\tfrac{\pi}{2}-\varphi_{\fb,2}^{++},\quad
\cO_{\mathrm{IV}}:\ |\varphi\mp\pi|\le\varphi_{\fb,1}^{++},
$$
with $K=\pm\sqrt{f_\mathrm{ang}(\varphi)}$, where $\varphi_{\fb,1}^{++}\approx1.0220$ and $\varphi_{\fb,2}^{++}\approx1.0537$ in (\ref{eq:phib}).
The ovals $\cO_a$ with odd $a$ and those with even $a$ have different properties: the odd ones $\cO_{\mathrm I}$ and $\cO_{\mathrm{III}}$ lie around $\varphi=\mp\pi/2$, where $|\sin\varphi|\ge1/k_2$, and the even ones $\cO_{\mathrm{II}}$ and $\cO_{\mathrm{IV}}$ lie around $\varphi=0$ and $\pm\pi$, where $|\sin\varphi|\le1/k_1$; the translation $\varphi\mapsto\varphi+\pi$ maps $\cO_{\mathrm I}$ and $\cO_{\mathrm{II}}$ to $\cO_{\mathrm{III}}$ and $\cO_{\mathrm{IV}}$, respectively.
By the invariance above, two points meet when $\varphi_a\equiv\varphi_b$ modulo $\pi$; in particular, two points on $\cO_{\mathrm I}$ and $\cO_{\mathrm{III}}$ can meet.
Let $n_{\mathrm e}(s)$ and $n_{\mathrm o}(s)$ be the numbers of the real points $(\varphi_j,K_j)$ on the even and the odd ovals, and $n_{\mathrm p}(s)$ the number of the complex conjugate pairs, so that $n_{\mathrm e}+n_{\mathrm o}+2n_{\mathrm p}=3$.

In terms of $\SS_k$ in Table \ref{tb:stages}, $(n_{\mathrm e},n_{\mathrm o},n_{\mathrm p})=(1,2,0)$ in $\SS_1$, and the transitions are as follows; in Figure \ref{fg:modelD} (d) and (e), the gray parts show the intervals in which $\varphi_a$ is off the real axis after the meeting.
\begin{itemize}
\item ($\SS_1\to\SS_2$) At $s_1$, $\varphi_2$ and $\varphi_3$ meet on $\cO_{\mathrm I}$ and form a complex conjugate pair (Proposition \ref{pr:pair}): $(n_{\mathrm e},n_{\mathrm o},n_{\mathrm p})=(1,0,1)$.
\item ($\SS_2\to\SS_3$) At $s_2$, the pair returns to the real axis on $\cO_{\mathrm{II}}$, and the two points separate on it: $(n_{\mathrm e},n_{\mathrm o},n_{\mathrm p})=(3,0,0)$.
\item ($\SS_3\to\SS_4$) At $s_3$, $\varphi_1$ and $\varphi_3$ near the ends of $\cO_{\mathrm{IV}}$ and $\cO_{\mathrm{II}}$ meet modulo $\pi$, and they appear near the ends of $\cO_{\mathrm I}$ and $\cO_{\mathrm{III}}$, respectively: $(n_{\mathrm e},n_{\mathrm o},n_{\mathrm p})=(1,2,0)$.
Since the meeting is passed within one output step, which is extended by a detour of Subsection \ref{ssec:progC}, the departure from the real axis does not appear in the output.
Before and after the meeting, the order of $\varphi_1-\pi$ and $\varphi_3$ is reversed; by the symmetry of $S^3X$, this is interpreted as the exchange of $\varphi_1$ and $\varphi_3$ up to the shift by $\pi$, $(\varphi_1,\varphi_3)\mapsto(\varphi_3+\pi,\varphi_1-\pi)$ (Remark \ref{rmk:branch}).
\item ($\SS_4\to\SS_5$) At $s_4$, $\varphi_1$ on $\cO_{\mathrm I}$ and $\varphi_3$ on $\cO_{\mathrm{III}}$ meet and form a pair with $\mathrm{Re}\,\varphi_1-\mathrm{Re}\,\varphi_3=\pi$: $(n_{\mathrm e},n_{\mathrm o},n_{\mathrm p})=(1,0,1)$.
\item ($\SS_5\to\SS_6$) At $s_5$, the pair returns to the real axis with $\varphi_1$ on $\cO_{\mathrm I}$ and $\varphi_3$ on $\cO_{\mathrm{III}}$: $(n_{\mathrm e},n_{\mathrm o},n_{\mathrm p})=(1,2,0)$.
\end{itemize}
Thus, in Model D, a point leaves the real ovals together with another point, and the points return to the real axis on ovals which may differ from the original ones, e.g., $\varphi_2$ and $\varphi_3$ on $\cO_{\mathrm I}$ in $\SS_1$ return on $\cO_{\mathrm{II}}$ in $\SS_3$; in this sense, the real parts of the points move from an oval to another through the meetings.
Throughout, $\psi$ is real and $C_Z$ is smooth through the meetings (Proposition \ref{pr:pair}).


\begin{remark}\label{rmk:branch}
{\rm{

In Section \ref{sec:th2}, the meeting of two points was considered at interior points of an arc, where $K_0\neq0$.
The meeting of two points near a branch point, where $K\to0$, was excluded for a practical reason of the numerical computation.
However it might be an interesting problem from the algebro-geometric viewpoint.
In Model D, such a meeting near the branch points is observed at $s_3$ (Subsection \ref{ssec:hop}): the departure from the real axis does not appear in the output, and the two points are interpreted as exchanged by the symmetry of $S^3X$.
Although we mentioned in the Introduction that the Ansatz adopted in \cite{Ma24b} had little mathematical ground, it is interesting that a phenomenon similar to the Ansatz may occur.
Thus, its geometric and analytic background should be clarified in a future study.
}}
\end{remark}

\section{Discussion}\label{sec:disc}

In this paper, we have presented a novel quadrature of the real hyperelliptic solutions of the FGMKdV equation \cite{Ma24b, Ma25b, Ma26}, which makes the computation of the solutions and of the related generalized elastica stable and accurate.

In the previous quadrature \cite{CNSNS24, Ma24b, Ma25b, Ma26}, the WBD equation (\ref{eq:4.2}) was solved for the angles $\varphi_j$ on $S^g\cA_X$, and the orbit in $S^g\tH_\RR$ was obtained as their lift; the points had to turn back at the branch points by a rule outside the differential equation, which prevented the use of high-order schemes such as the Runge-Kutta method (Remark \ref{rmk:lift}).
In this paper, we regarded the orbit directly as that of the points $(\varphi_j,K_j)$ of $S^gH_\RR$, and obtained the CWBD equation (\ref{eq:WBaker}) in Lemma \ref{lm:WBaker}, in which neither the square root $\sqrt{f_\mathrm{ang}(\varphi_j)}$ nor its sign appears and the turning at the branch points occurs automatically (Remark \ref{rmk:phiK}).
Theorem \ref{th:W} shows that its solution gives the global solution of the FGMKdV equation without the turning.

Based on Theorem \ref{th:W}, we computed the three closed curves of Models A, B and C of genus three and five by the Runge-Kutta method (RKGL).
As shown in Figure \ref{fg:precision}, the closure $\delta_\rG Z$ of RKGL is much smaller than that of the Euler-type quadrature and decreases much faster as $\delta s$ decreases; the computation is stabilized, and complicated shapes such as Model C are obtained with high accuracy.
Further, our study suggests that the CWBD equation (\ref{eq:WBaker}) has the potential to provide higher accuracy and stability if necessary.

The CWBD equation also gives the natural treatment of the meeting of two points on the same arc, which was studied in \cite{Ma24b} under the assumption that each $\varphi_i$ is real.
Lemma \ref{lm:meet} shows that the meeting point is a fold of the real orbit, and Proposition \ref{pr:pair} shows that, without the assumption, the orbit is continued beyond the meeting point as a complex conjugate pair, which keeps $\psi$ real; the curve $Z$ and its curvature are real analytic through the meeting point.
In Model D, the points move from an oval of the real part of $\hX$ to another through the meetings (Subsection \ref{ssec:hop}), and the closed curve has the index $\Index(\partial_s Z)=2$.
For the meeting problem, an interesting phenomenon is observed in Model D, as shown in Remark \ref{rmk:branch}.
It is very interesting that, through such a numerical-analytic problem, a phenomenon reminiscent of the bosonic behavior in quantum field theory \cite{KNTY88} appears, and that the departure of the points from the real axis into the complex domain gives a phenomenon similar to the tunneling in quantum mechanics; in \cite{Mat97RMP}, the tunneling in the quartic potential was described by the elliptic functions, where the classical motion in the allowed region and the tunneling motion in the forbidden region are connected by the Jacobi transformation to the imaginary time.

Owing to the high accuracy and the stability, we can present families of solutions with various curves, and we compare their shapes with those of actual DNA as follows.

\subsection*{Shapes of the curves and DNA}

\begin{figure}[H]
\begin{center}
\begin{tabular}{cc}
\includegraphics[height=0.29\hsize]{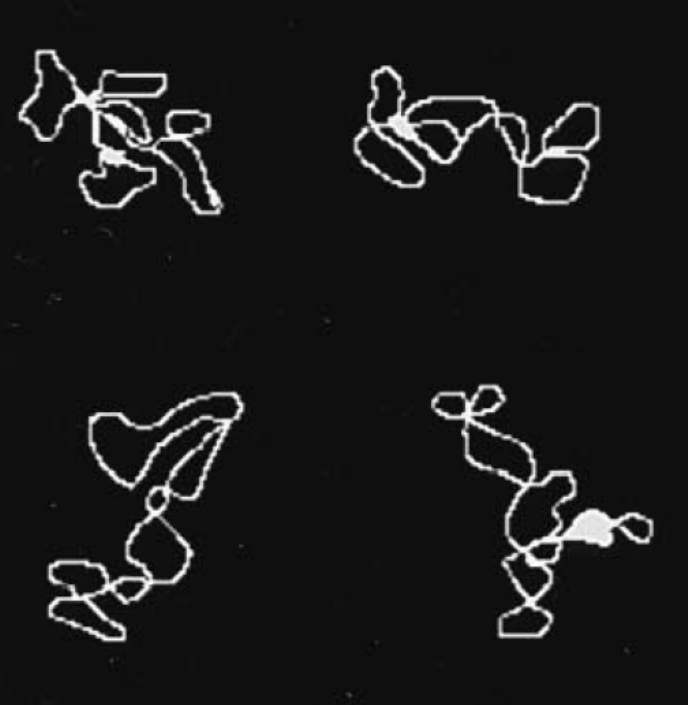} & 
\includegraphics[height=0.3\hsize]{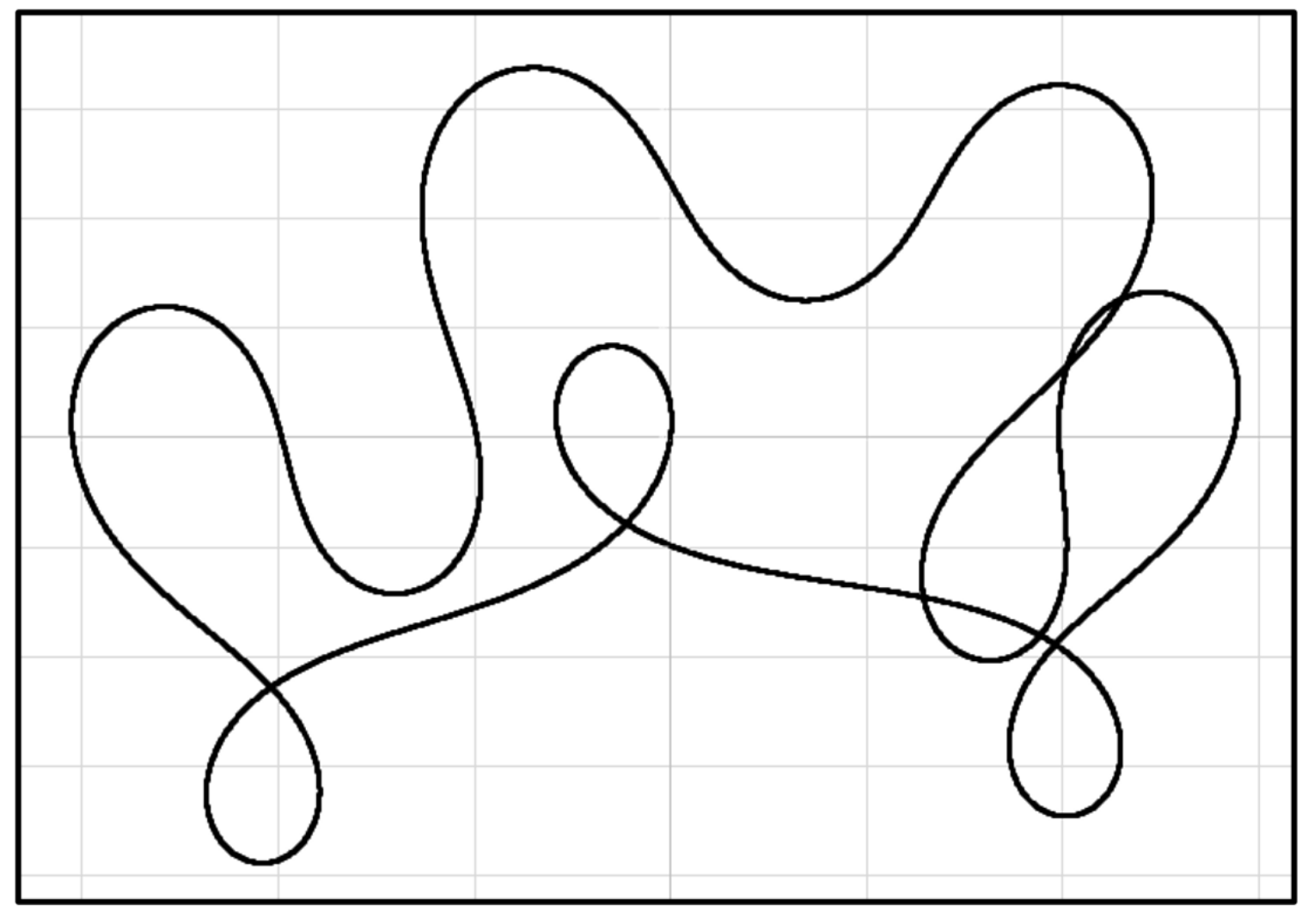}\\
(a) & (b)
\end{tabular}
\end{center}
\caption{(a) Computer traces of AFM images of supercoiled DNA (pSA509 plasmid) \cite[a part of Fig.~1(B)]{LS97}, and (b) Model E: a closed curve of genus five ($C^2$).
}\label{fg:dna2} 
\end{figure}

\begin{figure}[H]
\begin{center}
\includegraphics[width=0.8\hsize]{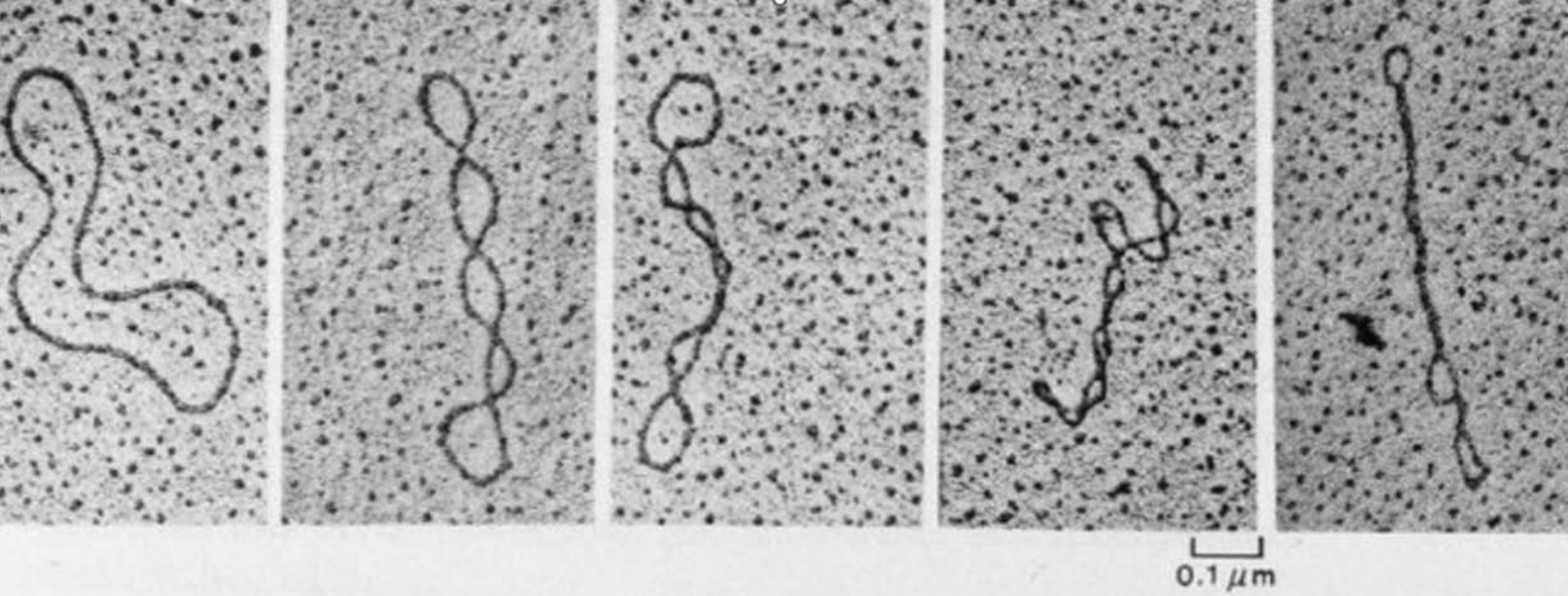}\\(a)\\[3mm]
\begin{tabular}{ccccc}
\includegraphics[angle=-90, totalheight=0.28\hsize]{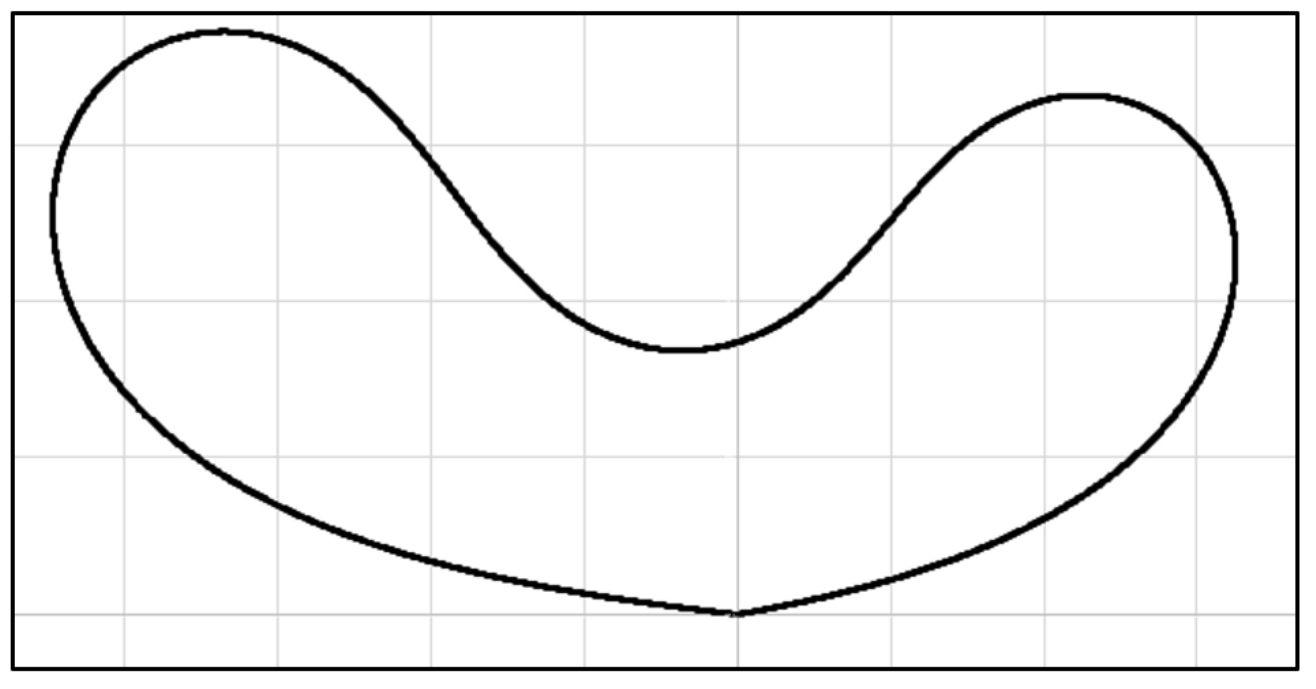} &
\includegraphics[angle=-90, totalheight=0.28\hsize]{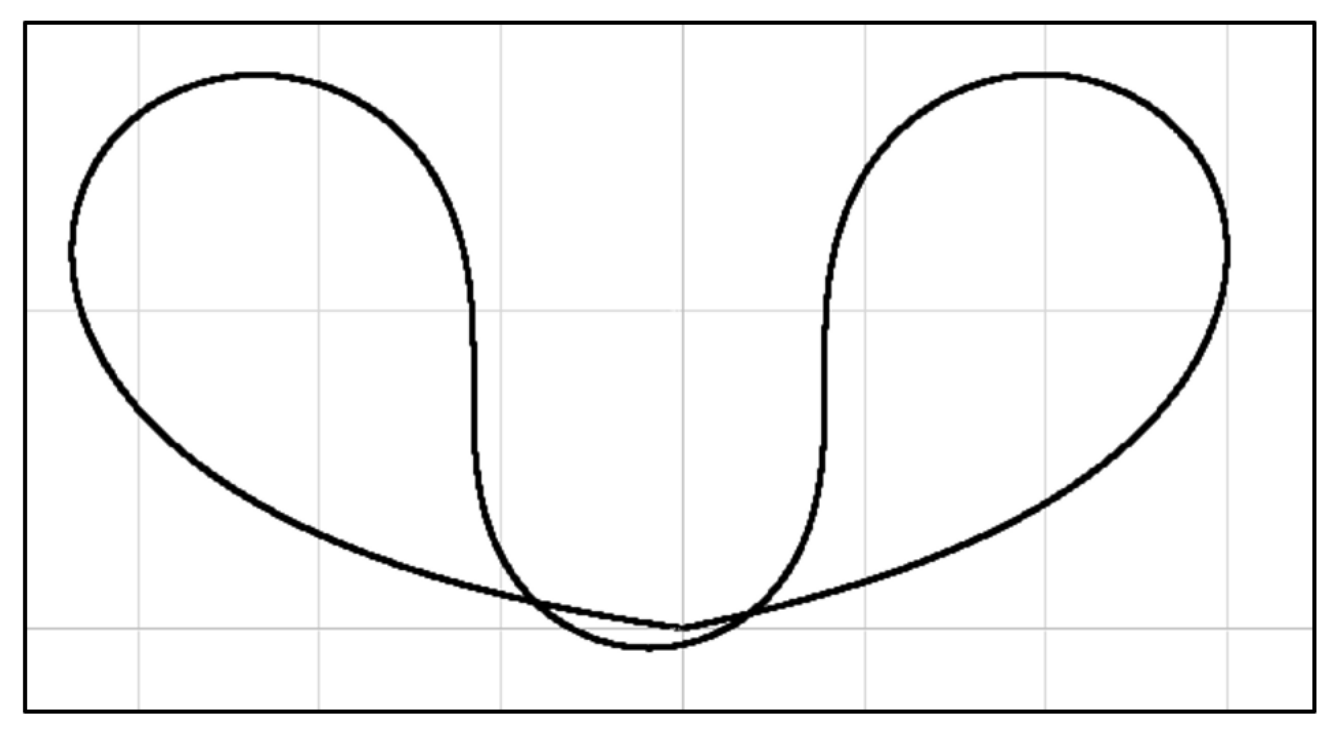} &
\includegraphics[angle=-90, totalheight=0.28\hsize]{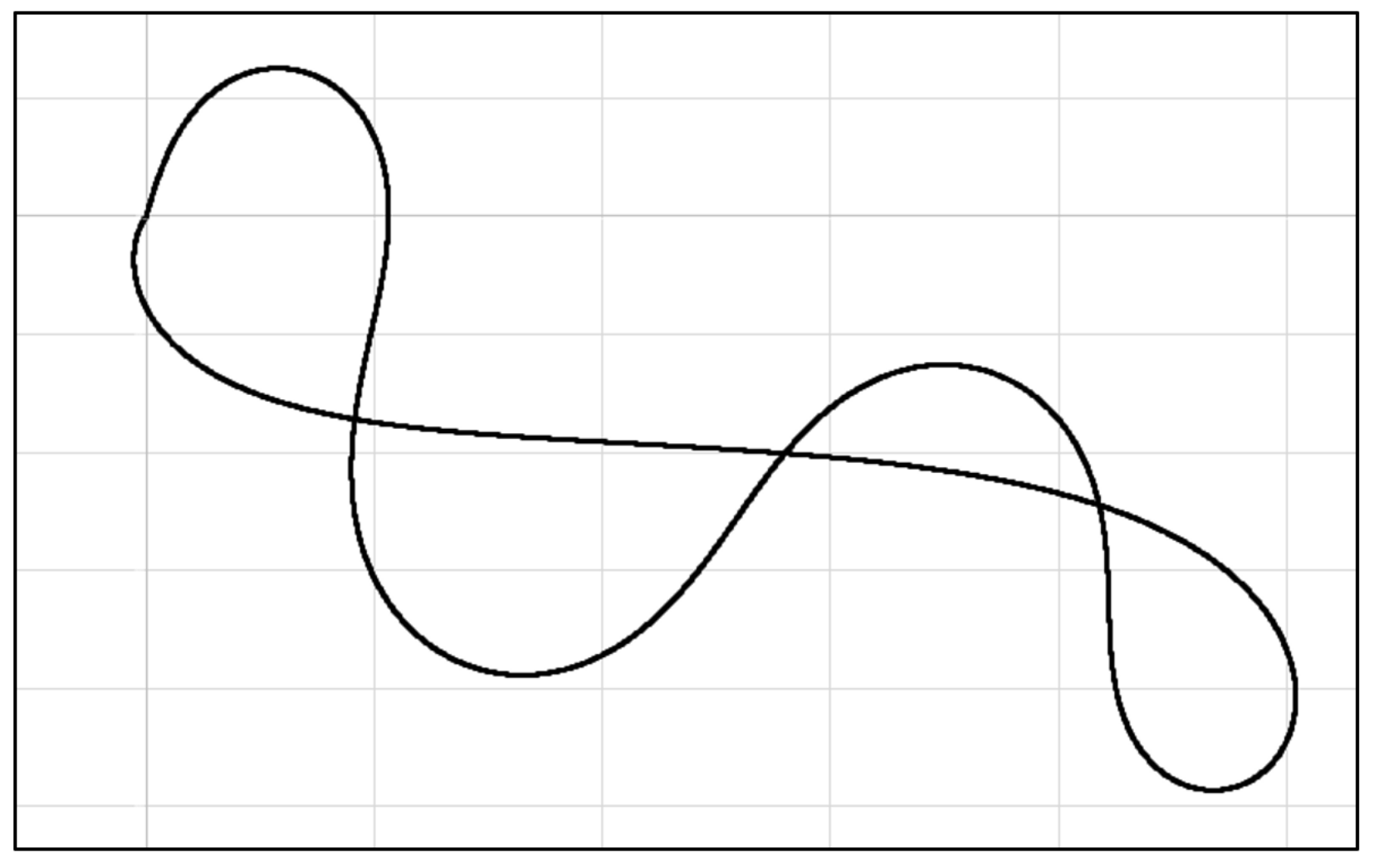} &
\includegraphics[angle=-90, totalheight=0.28\hsize]{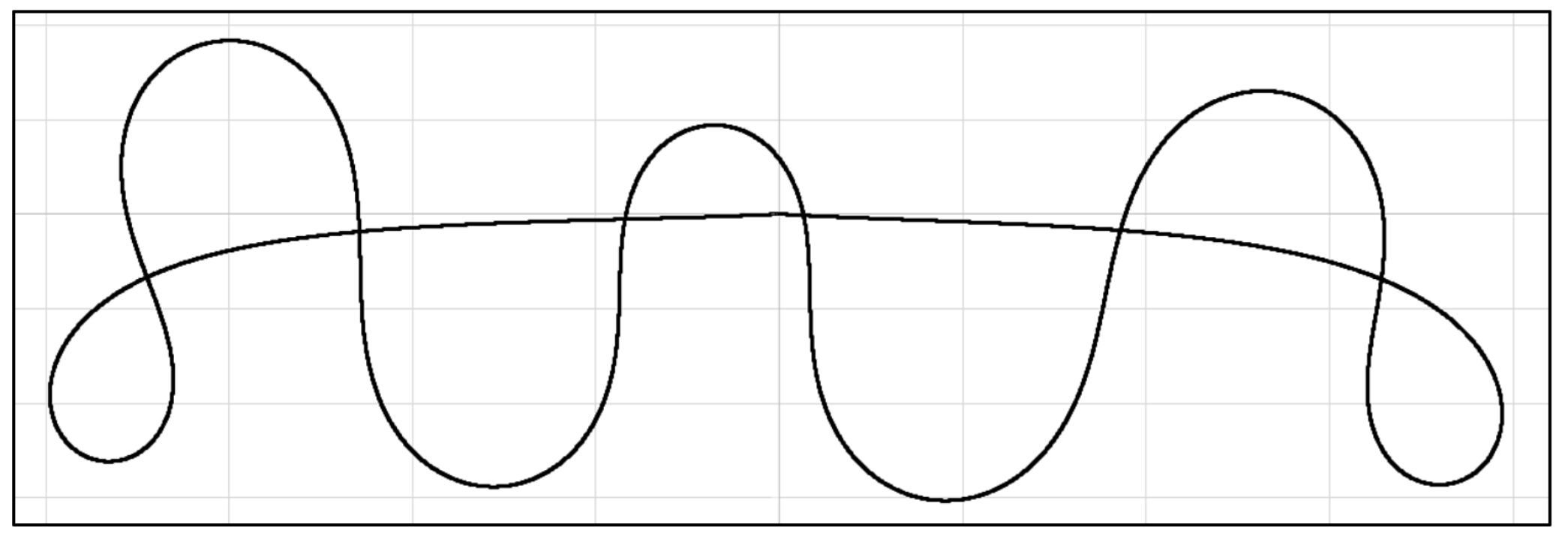} &
\includegraphics[angle=-90, totalheight=0.28\hsize]{g5N57_Z.pdf}\\
(b) & (c) & (d) & (e) & (f)
\end{tabular}
\end{center}
\caption{(a) Electron micrographs of DNA by Laurien Polder \cite[Fig.~1-24, p.~36]{KB92}, reproduced with permission from Roger Kornberg, and closed curves of genus five: (b) Model F, (c) Model G, (d) Model H, (e) Model I, (f) Model C (Figure \ref{fg:modelC} (a) shown again).
}\label{fg:dna3} 
\end{figure}

\begin{figure}[H]
\begin{center}
\begin{tabular}{cc}
\includegraphics[height=0.27\hsize]{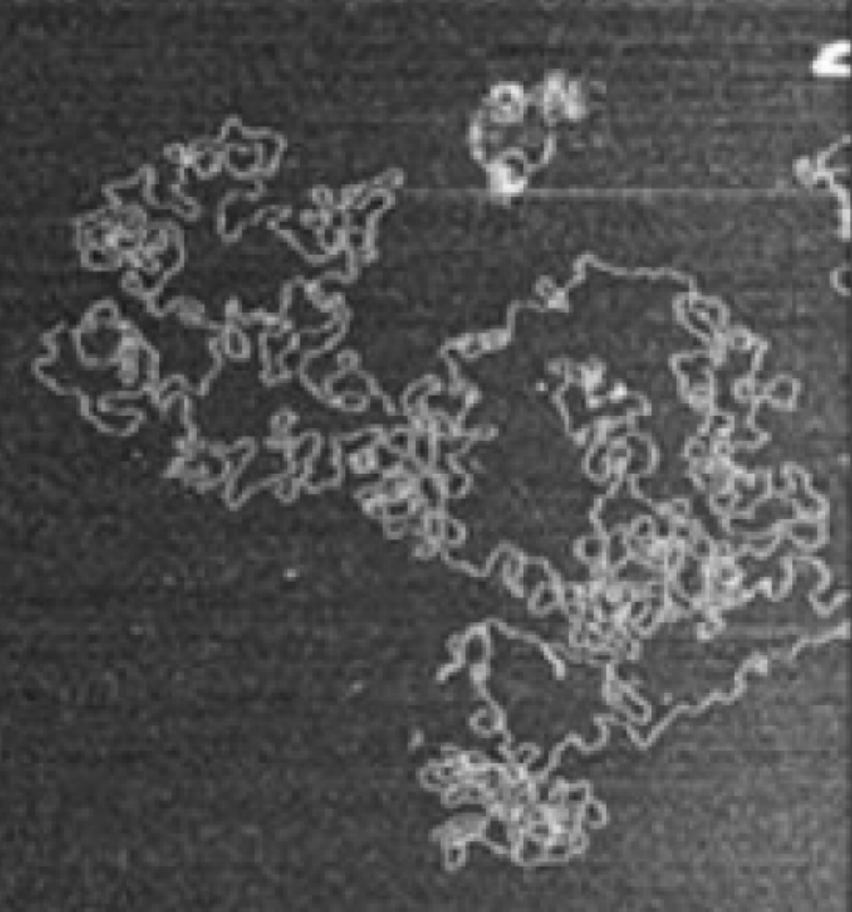} &
\includegraphics[height=0.27\hsize]{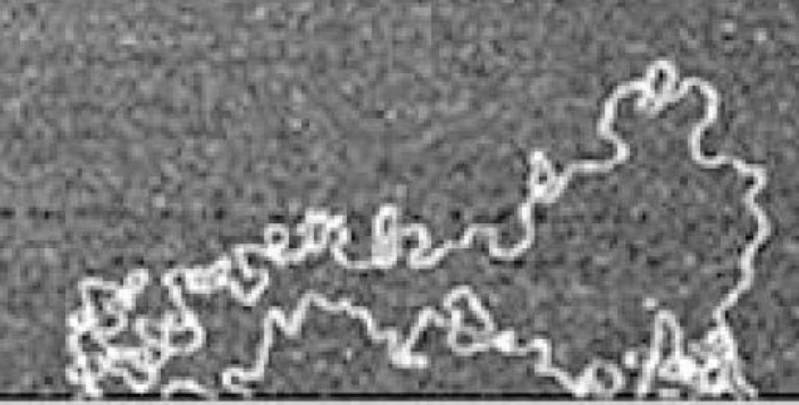}\\
(a) & (b)\\[3mm]
\includegraphics[height=0.3\hsize]{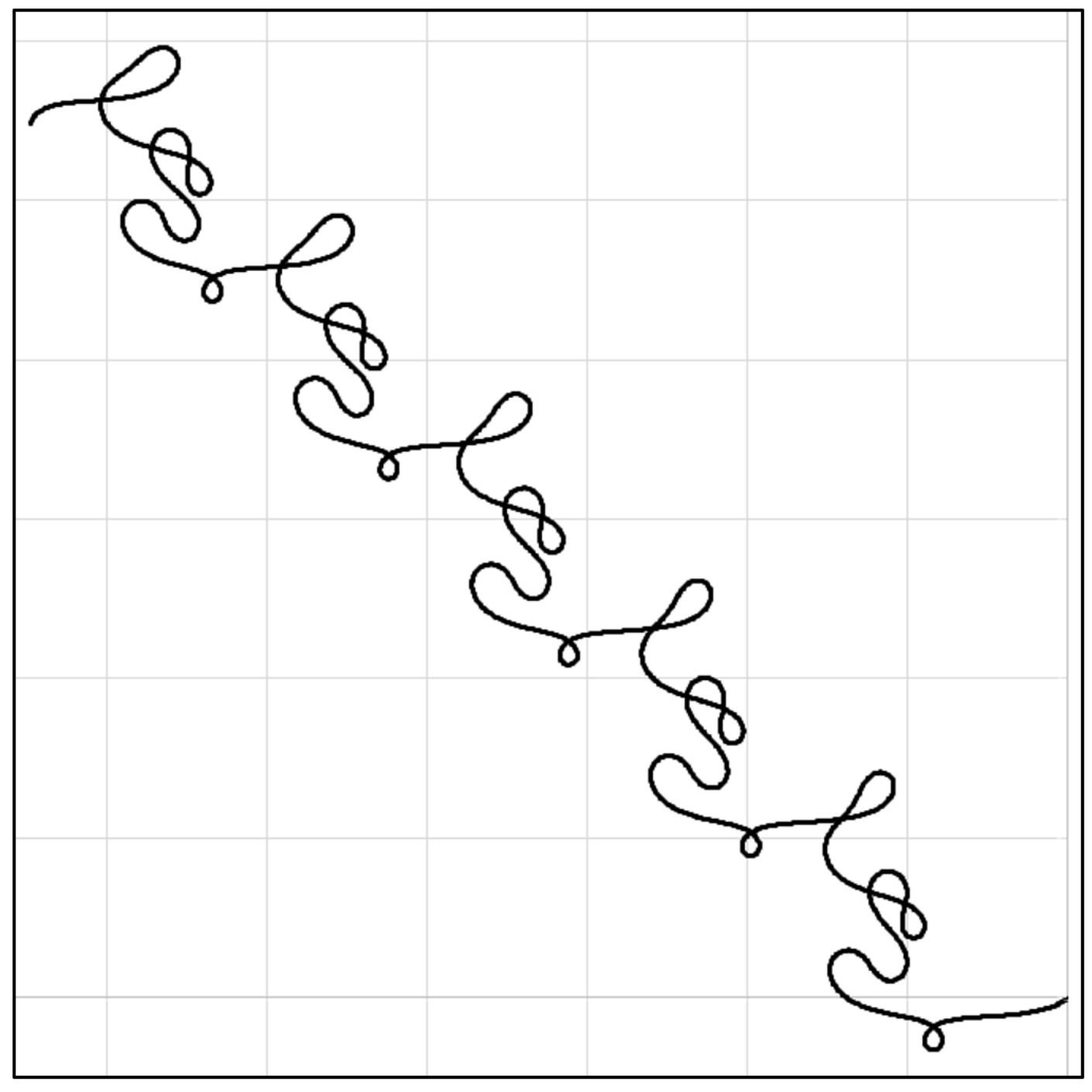} &
\includegraphics[height=0.3\hsize]{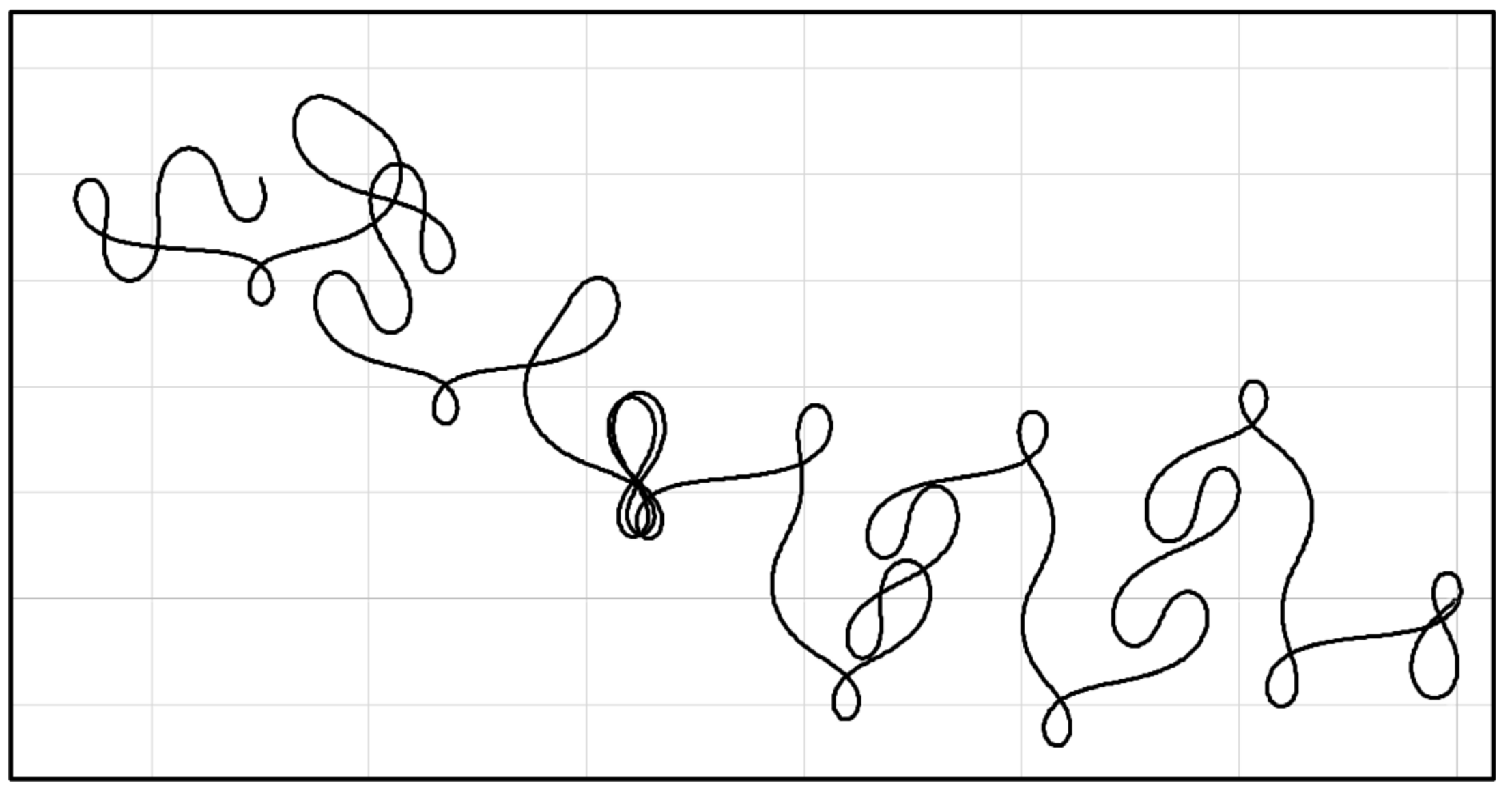}\\
(c) & (d)
\end{tabular}
\end{center}
\caption{(a), (b) Atomic force microscopy images of DNA \cite[a part of Fig.~4]{JMB17}, and open curves of genus five: (c) Model J, (d) Model K.
}\label{fg:dna1} 
\end{figure}

The curves of genus five in Figures \ref{fg:dna2}, \ref{fg:dna3} and \ref{fg:dna1} (Models E--K) are computed by the program in Subsection \ref{ssec:prog}; their parameters are listed in Table \ref{tb:dna}.
In Figure \ref{fg:dna3} (f), Model C in Subsection \ref{ssec:modelBC} is shown again for the comparison with the electron micrographs of DNA in (a).

Figure \ref{fg:dna2} (a) shows the supercoiled structures of DNA observed by AFM \cite[a part of Fig.~1(B)]{LS97}.
Model E in Figure \ref{fg:dna2} (b) is obtained as the curve $C_Z$, a snapshot of a solution of the FGMKdV equation, which has the characteristic features of the shapes in Figure \ref{fg:dna2} (a): the shape in which a wavy part (an accordion curtain, i.e., folding patterns) and loop solitons \cite{KIW81, Ish81} are combined is obtained stably.

The electron micrograph in Figure \ref{fg:dna3} (a) shows one of the typical supercoiled shapes of DNA.
Shapes corresponding to it are obtained as solutions of the FGMKdV equation.
At the level of genus $g=5$, the degree of complexity differs from that of Figure \ref{fg:dna3} (a); however, we consider it remarkable that there exist generalized elastica corresponding to closed solutions of the FGMKdV equation which keep some features of Figure \ref{fg:dna3} (a).

Open generalized elastica $C_Z$ as in Figure \ref{fg:dna1} (c) and (d) are also obtained, in which the so-called loop solitons \cite{KIW81, Ish81}, their anti-loop solitons and fold patterns are repeated.
This shows that the complicated modes of the nonlinear equation are mixed, as is typical of integrable equations \cite{AS81}.

Correspondingly, supercoiled shapes as in Figure \ref{fg:dna1} (a) and (b) are observed in AFM images, which is very interesting.

Further, the open curves Models J and K in Figure \ref{fg:dna1} (c) and (d) consist of loops and figure eights arranged along an axis, and we observed the following.
The curvature $\partial_s\psi_\rr$ repeats a pattern of sharp pulses almost periodically with the period about $29$ (Model J) and $28$ (Model K) in $s$, during which the curve advances about $8$ and $6$ along the axis, respectively.
The angles on the short arcs between the nearly degenerate branch points ($k_1\approx k_2$ and $k_3\approx k_4$), i.e., $\varphi_3$ and $\varphi_4$ for Model J and $\varphi_2$ and $\varphi_4$ for Model K, move within the ranges of about $0.09$, whereas the other angles move over the ranges of about $1$.
When $k_1-k_2$ and $k_3-k_4$ are halved, the elongated arrangement persists, whereas when they are multiplied by three, the curve becomes compact: the end-to-end distance divided by the length decreases from $0.28$ to $0.16$ for Model J and from $0.19$ to $0.07$ for Model K.
The value of $k_5-1$ changes the period slightly.

\begin{table}
\begin{center}
{\footnotesize
\begin{tabular}{c|cccc}
 &  Model E &  Model F &  Model G &  Model H\\ \hline
$k_{1}$ & $1.8654724744645$ & $2.3401699989824$ & $2.3401699989824$ & $2.2602601957255$\\
$k_{2}$ & $1.8652123286139$ & $2.3393293193832$ & $2.3393293193832$ & $2.2574278421105$\\
$k_{3}$ & $1.6208532284039$ & $1.8902327203422$ & $1.8845789833920$ & $1.9387413815288$\\
$k_{4}$ & $1.6171002064134$ & $1.8871344510694$ & $1.8814899811260$ & $1.9380889333386$\\
$k_{5}$ & $1.0009155704287$ & $1.0000011624190$ & $1.0000011624190$ & $1.0000062459889$\\ \hline
$\varphi_{1,0}$ & $-1.4194391667837$ & $-0.5595194163290$ & $-0.5605589422850$ & $-0.5647507806913$\\
$\varphi_{2,0}$ & $-0.5659044094416$ & $-0.4419253828354$ & $-0.4418246556364$ & $-0.5419363998439$\\
$\varphi_{3,0}$ & $-0.1160141862771$ & $0.4411561582974$ & $0.4403336354151$ & $0.2539079306432$\\
$\varphi_{4,0}$ & $0.5722393201569$ & $0.5174045342988$ & $0.4849718207864$ & $0.4946471517139$\\
$\varphi_{5,0}$ & $0.6667369794005$ & $1.5561044152644$ & $1.5656195549250$ & $0.9993888370864$\\ \hline
$\mathrm{sgn}\,K_{1,0}$ & $-$ & $+$ & $+$ & $+$\\
$\mathrm{sgn}\,K_{2,0}$ & $-$ & $+$ & $+$ & $+$\\
$\mathrm{sgn}\,K_{3,0}$ & $-$ & $-$ & $-$ & $+$\\
$\mathrm{sgn}\,K_{4,0}$ & $+$ & $+$ & $+$ & $+$\\
$\mathrm{sgn}\,K_{5,0}$ & $-$ & $+$ & $+$ & $-$\\ \hline
$\ell$ & $29.4253973670$ & $10.1231310212$ & $10.6948036240$ & $15.5827481028$\\
corner & $0$ & $16.3^\circ$ & $22.8^\circ$ & $-17.7^\circ$\\
crossings & 7 & 0 & 2 & 3\\
\end{tabular}
\\[3mm]
\begin{tabular}{c|ccc}
 &  Model I &  Model J & Model K\\ \hline
$k_{1}$ & $2.2599101885528$ & $2.2640792318502$ & $2.2572847960061$\\
$k_{2}$ & $2.2577597009361$ & $2.2598483301711$ & $2.2509204949263$\\
$k_{3}$ & $1.9378560814304$ & $1.9269651736046$ & $1.9395750463616$\\
$k_{4}$ & $1.9372985005947$ & $1.9264642933175$ & $1.9390473230746$\\
$k_{5}$ & $1.0000041455849$ & $1.0000113392343$ & $1.0000255283060$\\ \hline
$\varphi_{1,0}$ & $-1.5500064732063$ & $-1.4404145247801$ & $-1.4164128772530$\\
$\varphi_{2,0}$ & $-0.5407895104372$ & $-0.4523389518152$ & $-0.4787098393025$\\
$\varphi_{3,0}$ & $-0.4565182538880$ & $-0.4628712022801$ & $-0.4176824800497$\\
$\varphi_{4,0}$ & $0.4590625852286$ & $0.5189828676094$ & $0.5031203468724$\\
$\varphi_{5,0}$ & $0.5424076857153$ & $0.6257755883120$ & $0.5832904013066$\\ \hline
$\mathrm{sgn}\,K_{1,0}$ & $-$ & $-$ & $-$\\
$\mathrm{sgn}\,K_{2,0}$ & $-$ & $-$ & $-$\\
$\mathrm{sgn}\,K_{3,0}$ & $+$ & $+$ & $+$\\
$\mathrm{sgn}\,K_{4,0}$ & $-$ & $-$ & $-$\\
$\mathrm{sgn}\,K_{5,0}$ & $+$ & $+$ & $+$\\ \hline
$\ell$ & $26.5150387686$ & $150.0000000000$ & $150.0000000000$\\
corner & $-6.2^\circ$ & -- & --\\
crossings & 6 & 20 & 36\\
\end{tabular}
}
\end{center}
\caption{Parameters of Models E--K in Figures \ref{fg:dna2}, \ref{fg:dna3} and \ref{fg:dna1}; for Models J and K, $\ell$ is the length of the computed open curve; ``corner'' is the angle $\psi_\rr(\ell)-\psi_\rr(0)$ modulo $2\pi$ at the closing point.}\label{tb:dna}
\end{table}

\subsection*{Higher genus}

The shapes of DNA observed in the experiments are more complicated than the curves of genus five in Figures \ref{fg:dna2}, \ref{fg:dna3} and \ref{fg:dna1}, and curves of higher genus are needed to obtain more complicated shapes.
We emphasize that the method of this paper is simple and works for general genus.
In \cite{Ma26}, the real hyperelliptic solutions of the FGMKdV equation were given for the curves of general genus $g$, together with the explicit matrices which give the real coordinates $t$ and the WBD equation (\ref{eq:4.2}).
Since the CWBD equation (\ref{eq:WBaker}) is obtained from them by (\ref{eq:cW}) and (\ref{eq:dphidt}), the quadrature of this paper is applied to the curves of general genus as it stands.
As suggested by Figure \ref{fg:precision}, the curves of higher genus require computations of higher accuracy, and some problems have to be solved for the refinement.

\appendix
\section{Proofs for Section \ref{ssec:orbit}}\label{app:proofs}

\subsection{The columns of $\cW$.}
By (\ref{eq:cW}), $\cW_{j,k}=\epsg\tcV_{j,k}/\prod_{i\neq j}\sin(\varphi_j-\varphi_i)$ with $\epsg=\ii^{1-g}$, i.e., $\epsilon_3=-1$ and $\epsilon_5=1$.
For $g=3$, the $j$-th row of $\tcV$ is $(4\fs_a\fs_b,\ \sin(\varphi_a+\varphi_b),\ -\cos(\varphi_a+\varphi_b))$ with $\{a,b\}=\{1,2,3\}\setminus\{j\}$; this gives (\ref{eq:W}) and (\ref{eq:Wgm2}) for $g=3$.
For $g=5$, the last two columns of $\tcV$ are $\varepsilon_{j,4,\even}$ and $\varepsilon_{j,4,\odd}$ in (\ref{eq:varepsilon_eo5}).
By the addition formulae for the four angles $\varphi_i$ $(i\neq j)$,
$$
\cos\Bigl(\sum_{i\neq j}\varphi_i\Bigr)=\prod_{i\neq j}\fc_i-\frac14\fe_{j,2}+\frac1{16}\fe_{j,0}=\varepsilon_{j,4,\even},\qquad
\sin\Bigl(\sum_{i\neq j}\varphi_i\Bigr)=\frac12\fe_{j,3}-\frac18\fe_{j,1}=-\varepsilon_{j,4,\odd},
$$
since $\fe_{j,4}=\prod_{i\neq j}\fc_i$, which gives (\ref{eq:W}) for $g=5$.
The third column from the last is $\varepsilon_{j,2,\even}=\frac32\fe_{j,0}-\fe_{j,2}$.
By the first relation above, $\fe_{j,2}=4\prod_{i\neq j}\fc_i-4\cos(\sum_{i\neq j}\varphi_i)+\frac14\fe_{j,0}$, and $\fe_{j,0}=16\prod_{i\neq j}\fs_i$; hence
$$
\frac32\fe_{j,0}-\fe_{j,2}=4\Bigl(\cos\bigl(\sum_{i\neq j}\varphi_i\bigr)-\prod_{i\neq j}\fc_i+5\prod_{i\neq j}\fs_i\Bigr),
$$
which gives (\ref{eq:Wgm2}) for $g=5$.

\subsection{Proof of Lemma \ref{lm:WBaker}.}
The first equations of (\ref{eq:WBaker}) and (\ref{eq:WBaker_tf}) are (\ref{eq:dphidt}) for $k=g$, $g-1$ and $g-2$.
The second equations follow from $K_j^2=f_\mathrm{ang}(\varphi_j)$, i.e., $2K_j\,dK_j=f_\mathrm{ang}'(\varphi_j)\,d\varphi_j$.
The $s$-flow is also obtained directly from Lemma \ref{4lm:dudphig} as follows.

By (\ref{eq:dtdu}), the $s$-direction in the $u$-coordinates is $a:=\cS[\cI\cB]^{-1}{}^t(0,\ldots,0,1)={}^t(\frac12,-\frac12,\ldots,\frac12,-\frac12,1)$, and thus $\cS a={}^t(\frac12,\ldots,\frac12,1)$.
Hence the $j$-th entry of $\cE\cS a$ is
$\frac12(P_j(1)+\varepsilon_{j,g-1})$, where $P_j(\eta):=\sum_k\varepsilon_{j,k}\eta^k$.
Since $(\sin\varphi_i+\ii\cos\varphi_i)-2\sin\varphi_i=\ii\ee^{\ii\varphi_i}$ and $\sin\varphi_i+\ii\cos\varphi_i=\ii\ee^{-\ii\varphi_i}$, we have
$\frac12(P_j(1)+\varepsilon_{j,g-1})=\ii^{g-1}\cos(\sum_{i\neq j}\varphi_i)$.
By Lemma \ref{4lm:dudphig} and $\epsg\ii^{g-1}=1$, we obtain $\partial\varphi_j/\partial s=2K_j\cos(\sum_{i\neq j}\varphi_i)/\prod_{i\neq j}\sin(\varphi_j-\varphi_i)=2K_j\cW_{j,g}$.
The second equation follows from $K_j^2=f_\mathrm{ang}(\varphi_j)$.
\hfill$\square$

\section{Differences from the previous papers}\label{app:corr}

There are differences between results on this paper and the previous papers \cite{Ma24b, Ma25b, Ma26} due to the difference of the conventions, typos and the treatments of the turning and the meeting points.
In order to avoid the reader's confusions, we provide the lists of the differences.

\begin{enumerate}
\item Theorem \ref{4th:MKdVloop} (\cite[Theorem 2.3]{Ma26}): the second equation of (\ref{1eq:gaugedMKdV2}).
It is obtained from (\ref{4eq:loopMKdV2}) in the imaginary directions:
since $\psi$ is holomorphic, $\partial_{u_a}=-\ii\partial_{u_a\,\ri}$, and the first order terms and the cubic terms of (\ref{4eq:loopMKdV2}) acquire the factors $-\ii$ and $(-\ii)^3=\ii$, respectively.
We write it so that the cubic terms have the same signs as in the first equation; then both equations are of the focusing type, and the second one differs from the first only in the sign of the first order part, i.e., in the direction of $u_{g-1\,\ri}$.
The coefficient $A^-(u)$ comes from the real part $(\partial\psi_\rr)^3-3\partial\psi_\rr(\partial\psi_\ri)^2$ of $(\partial\psi)^3$ with $\partial=\partial_{u_g\,\ri}$, and $\partial_{u_g\,\ri}\psi_\ri=\partial_{u_g\,\rr}\psi_\rr$ by the Cauchy-Riemann relation.
\item Lemma \ref{4lm:dudphi}: $b_0=-1$, whereas $b_0=1$ in \cite[Lemma 3.7]{Ma26}; the factor $\frac12$ and the order $\varphi_j-\varphi_i$ in $\det(\cL)$.
\item (\ref{eq:dtdu}): the matrix $\cS$.
\item Lemma \ref{4lm:dudphig} (\cite[Lemma 3.21]{Ma26}): the factors $2\epsg$ and $\epsg$, $\cD^{-1}$ and $\cS$.
\item Theorem \ref{th:4.2} (\cite[Theorem 4.4]{Ma26}): $\ft=t_{g-1\rr}$, the factor $2\epsg$ and $\cV_{g-1}$ in (\ref{eq:4.2}), the sign of the second term of (\ref{eq:FGMKdV1i}), and the condition that $\partial_\ft\psi_\rr$ is constant as a function of $(s,\ft)$.
\item The cross terms $-3\partial_s\partial_\ft^2\psi_\rr$ and $-3\partial_s^2\partial_\ft\psi_\rr$ in (\ref{eq:FGMKdV1r}) and (\ref{eq:FGMKdV1i}), which were dropped in \cite[(30), (31)]{Ma26} and the corresponding equations of \cite{Ma25b}.
\item Theorem \ref{4th:reality_gga} and the quadrature in Remark \ref{rmk:lift}: the factor $2\epsg$.
\end{enumerate}
Since $\epsg^2=1$, the factor $\epsg$ does not appear in Theorem \ref{th:W}, which is written with $\cW$; the above 4, 5 and 7 concerning $2\epsg$ are absorbed in $\cW$.

For \cite{Ma24b}, the WBD equation \cite[(23)]{Ma24b} should contain $\cos(\varphi_k+\varphi_l)$ instead of $\cos(\varphi_k-\varphi_l)$ as in (\ref{eq:WB3}), and accordingly, up to the normalization of $s$, \cite[(33), (34), (35)]{Ma24b} read (\ref{eq:meet33}), (\ref{eq:meet34}) and (\ref{eq:meet35}).
In \cite[Lemma 6.7]{Ma24b}, the setting $K_1>0$, $K_2<0$ is stated, whereas \cite[(33)]{Ma24b} is of the form of the case (i) in Subsection \ref{ssec:meeting} ($K_1=K_2$ at the meeting point); the case (ii) does not occur (Remark \ref{rmk:opp}).

Besides the formulae above, the computations differ in the following points, which were found through the comparison with the present method.
\begin{enumerate}
\item[(i)] In the programs used for the computations in \cite{Ma25b, Ma26}, the turning at the branch points were not appropriately treated.
Hence the computed curves are piecewise solutions of the FGMKdV equation.
\item[(ii)] In \cite{Ma24b}, the meeting points were passed by the Ansatz which keeps each $\varphi_i$ real (Remark \ref{rmk:MPAG63}); hence the computed curves are piecewise solutions of the FGMKdV equation.
\end{enumerate}

\section*{Acknowledgments}
The author thanks the anonymous reviewer of \cite{CNSNS24} for suggesting the use of the Runge-Kutta method, and Roger Kornberg for the permission to reproduce Figure \ref{fg:dna3} (a).
Figure \ref{fg:hX} was drawn with Maple \cite{Maple}.
The author has been supported by the Grant-in-Aid for Scientific Research (C) of the Japan Society for the Promotion of Science, No.~21K03289 and No.~26K06824.
This work was partly supported by the MEXT Promotion of Distinctive Joint Research Center Program JPMXP0723833165 and the Osaka Metropolitan University Strategic Research Promotion Project (Development of International Research Hubs), through the workshops ``Geometry and Algebra in the Biological Sciences'' (September 11--12, 2025; No.~25-02) and ``Geometry and Algebra in the Bio-sciences II'' (August 25--26, 2026; No.~26-02).

\section*{Declaration of generative AI and AI-assisted technologies in the writing process}
During the preparation of this work the author used Claude (Anthropic) in order to check the derivations and the computations, to assist in preparing the script for the shooting method and the code for drawing figures, and to edit the language.
The programs of Subsections \ref{ssec:prog} and \ref{ssec:progC} were written by the author.
After using this tool, the author reviewed and edited the content as needed and takes full responsibility for the content of the publication.

\section*{Data availability}
The source code of the programs DNAg5s (version 1.2.2), including the input files of this paper, is openly available under the GNU General Public License (version 3 or later) at Zenodo, \url{https://doi.org/10.5281/zenodo.24966257}, and at GitHub, \url{https://github.com/sh-matsutani/DNAg5s}.

\bigskip

\noindent
Shigeki Matsutani\\
Electrical Engineering and Computer Science,\\
Graduate School of Natural Science \& Technology, \\
Kanazawa~University,\\
Kakuma Kanazawa, 920-1192, Japan\\
\texttt{ORCID:0000-0002-2981-0096}\\
\texttt{s-matsutani@se.kanazawa-u.ac.jp}

\end{document}

%% file: define.tex
\def\CC{{\mathbb C}}

\def\RR{{\mathbb R}}
\def\ZZ{{\mathbb Z}}

\def\SS{{\mathbb S}}

\def\ee{{\mathrm e}}

\def\ii{{\mathfrak i}}

\def\cA{{\mathcal A}}
\def\cB{{\mathcal B}}
\def\cC{{\mathcal C}}
\def\cD{{\mathcal D}}
\def\cE{{\mathcal E}}

\def\cI{{\mathcal I}}

\def\cK{{\mathcal K}}
\def\cL{{\mathcal L}}

\def\cO{{\mathcal O}}

\def\cS{{\mathcal S}}

\def\cV{{\mathcal V}}
\def\cW{{\mathcal W}}

\def\fa{{\mathfrak a}}
\def\fb{{\mathfrak b}}
\def\fc{{\mathfrak c}}

\def\fe{{\mathfrak e}}

\def\fh{{\mathfrak h}}

\def\fs{{\mathfrak s}}
\def\ft{{\mathfrak t}}

\def\rG{{\mathrm G}}

\def\ri{{\mathrm i}}
\def\rr{{\mathrm r}}

\def\tH{{\widetilde H}}

\def\tX{{\widetilde X}}

\def\tX{{\widetilde X}}

\def\tv{{\widetilde v}}

\def\tcV{{\widetilde{\mathcal V}}}
\def\tSS{{{\widetilde{\mathbb S}}}}

\def\hX{{\widehat X}}

\def\hkappa{{\widehat \kappa}}

\def\hvarpi{{\widehat \varpi}}

\def\Index{\mathrm{index}}

\def\even{\mathrm{even}}
\def\odd{\mathrm{odd}}

\def\al{{\mathrm {al}}}

\def\nuI#1{{\nu_{#1}}}

\def\paper#1{\textit{#1}, }
\def\jour#1{\rm{#1}, }
\def\yr#1{({\rm{#1}) }}
\def\vol#1{\textbf{#1}}

\def\page#1{\rm{#1}}